\documentclass[11pt]{amsart}
\usepackage[a4paper,margin=2.7cm]{geometry}
\usepackage[T1]{fontenc}
\usepackage[utf8]{inputenc}
\usepackage{lmodern}
\usepackage{amsmath,amssymb,amsthm,mathtools}
\usepackage{booktabs}
\usepackage{xcolor}
\usepackage{tikz}
\usepackage[numbers,sort&compress]{natbib}
\usepackage[linktoc=all,colorlinks,linkcolor=blue!50!black,citecolor=blue!50!black,urlcolor=blue!50!black]{hyperref}
\makeatletter
\AddToHook{env/figure/begin}{\renewcommand{\@captionfont}{\normalfont\small}}
\makeatother
\definecolor{rayblue}{RGB}{35,77,101}
\tikzset{wave ray/.style={rayblue,line width=1pt},
  varied ray/.style={rayblue,dashed,line width=.8pt},
  variation/.style={->,>=stealth,line width=.85pt}}

\numberwithin{equation}{section}
\theoremstyle{plain}
\newtheorem{theorem}{Theorem}[section]
\newtheorem{proposition}[theorem]{Proposition}
\newtheorem{lemma}[theorem]{Lemma}
\newtheorem{corollary}[theorem]{Corollary}
\newtheorem{maintheorem}{Theorem}
\newtheorem*{regularity}{Local regularity lemma}
\newtheorem*{raytransport}{Transport lemma}
\newtheorem*{vacuumlemma}{Vacuum cancellation lemma}
\newcommand{\disp}{\Xi}
\newcommand{\defect}{\mathfrak T}
\newcommand{\Yv}{\mathsf Y}
\newcommand{\Nv}{\mathsf N}
\newcommand{\supp}{\operatorname{supp}}
\theoremstyle{definition}

\theoremstyle{remark}
\newtheorem{remark}[theorem]{Remark}

\newcommand{\Lb}{\underline{L}}
\newcommand{\ab}{\underline{\alpha}}
\newcommand{\bb}{\underline{\beta}}
\newcommand{\pih}{\hat\pi}
\newcommand{\chih}{\hat\chi}
\newcommand{\Lie}{\mathcal{L}}
\newcommand{\Pc}{\mathcal{P}}
\newcommand{\tr}{\operatorname{tr}}
\newcommand{\Ric}{\operatorname{Ric}}
\newcommand{\dvg}{\operatorname{div}}
\newcommand{\R}{\mathbb{R}}
\newcommand{\Wt}{\widetilde W}

\begin{document}

\title[Approximate conformal symmetries and wave propagation]{Approximate conformal symmetries and the geometry of wave propagation in curved spacetimes}
\author{Alex Rose}
\address{Mathematical Sciences Institute, Australian National University, Canberra, Australia}
\email{alex.rose@anu.edu.au}

\begin{abstract}
We study the following question for the conformal wave equation on a four-dimensional globally hyperbolic spacetime: How does a wave signal change when the source and observer move together under the flow of the same vector field? We show that the answer is governed by the extent to which the vector field fails to be conformal Killing. More precisely, the weighted commutator of the forward wave propagator with the vector field is the first variation of the propagator with respect to the metric in the direction of the trace-free deformation tensor. Locally, the variation of the direct signal reflects both the displacement of the light cone and the change in the focusing of neighbouring null geodesics. The displacement is determined by the integral of the null--null component of the deformation tensor along the corresponding null geodesic.
\par
To understand the change in focusing, we study the transverse derivatives of the van Vleck determinant $\Delta$. For an arbitrary smooth metric, we show that even a transverse derivative of $\ln\Delta$ is determined by curvature components of nonnegative null signature and their first covariant derivatives tangent to the cone. In vacuum, we obtain a representation of the Hessian of $\ln\Delta$ which is affine in the incoming curvature data. The extreme incoming curvature component enters without derivatives, and its contribution is controlled by a shear-weighted integral along the null generator. In particular, this contribution vanishes along shear-free generators. We also obtain a pointwise commutator estimate in Minkowski space and show that, under vacuum perturbations of Minkowski space, the corrections to the flat-space formula arising from focusing and the tail vanish to first order.
\end{abstract}

\maketitle
\begingroup\small
\setcounter{tocdepth}{2}
\tableofcontents
\endgroup

\section{Introduction}

The relationship between the symmetries of spacetime and the propagation of
waves is a fundamental theme in mathematical relativity. For instance, an
isometry of spacetime \mbox{preserves} the wave equation: if both a source
and an observer are moved by the same time-orientation-preserving isometry,
the signal received by the observer remains unchanged. For the conformally
coupled wave equation, an analogous statement holds under conformal
transformations, provided that the source and the field are rescaled by
their respective conformal weights. A natural question is whether one can
quantify the extent to which these properties persist under approximate
symmetries.
\par
In this article, we study this question from the point of view of the geometry
of wave propagation. Suppose a point source emits a pulse at an event $z'$
and an observer takes a reading at an event $z$. We seek to address the
following question: \emph{how does the signal received by the
observer change when the emission and observation events move together
under the flow of the same vector field?}
\par
Let $(M,g)$ be a smooth, four-dimensional, time-oriented, globally hyperbolic
Lorentzian spacetime of signature $(+,-,-,-)$. We consider the field $Gf$
generated by a smooth, compactly supported source $f$, where $G$ is the
forward solution operator for the conformally coupled wave equation
\[
  \Pc_g u=f,\qquad \Pc_g=\Box_g-\tfrac16 R_g,
\]
with $R_g$ denoting the scalar curvature of $g$. Thus $\Pc_g(Gf)=f$ and
$\operatorname{supp}(Gf)\subseteq J^+(\operatorname{supp}f)$, where $J^+(A)$
denotes the causal future of a set $A$ \cite[Chs.~2--3]{BGP}.
On a vacuum spacetime with zero cosmological constant, the scalar curvature
vanishes. Thus on Schwarzschild and Kerr spacetimes, for instance, $\Pc_g$
coincides with the usual wave operator $\Box_g$. On a general spacetime,
the curvature term makes $\Pc_g$ conformally covariant. More precisely,
if $\widetilde g=e^{2\omega}g$, then
\[
  \Pc_{\widetilde g}(e^{-\omega}u)=e^{-3\omega}\Pc_g u.
\]
Thus the field and the source acquire the respective factors $e^{-\omega}$
and $e^{-3\omega}$. We use these same weights to measure the failure of the
propagator to commute with an approximate conformal symmetry.
\par
To understand how the observed signal changes, we first ask which source
events contribute to the reading at $z$. In four-dimensional Minkowski
spacetime, the massless wave equation satisfies \emph{Huygens' principle}.
The field at $z$ depends only on the values of the source on the past
light cone of $z$ \cite[Sec.~12]{PoissonReview}. On a curved spacetime,
Huygens' principle may fail. Curvature can scatter part of a pulse, so that
the observer continues to receive a signal from the same emission after
the direct wavefront has passed. This delayed response is called the
\emph{tail} \cite{Hadamard,FrSoTh}.
\par
\begin{figure}[!ht]
\centering
\begin{tikzpicture}[x=1cm,y=1cm,font=\footnotesize,>=stealth]
  \definecolor{coneedge}{HTML}{738E96}
  \definecolor{coneshell}{HTML}{BAD7DA}
  \definecolor{coneray}{HTML}{107377}
  \definecolor{coneink}{HTML}{243E4A}
  \tikzset{light ray/.style={coneray,line width=1.3pt},
    guide/.style={coneedge,line width=.4pt},
    on cone/.style={fill=coneray,draw=white,line width=.5pt},
    off cone/.style={fill=white,draw=coneink,line width=.7pt}}
  \pgfmathsetmacro{\rimangle}{asin(.42/2.8)}
  \tikzset{pics/light cone/.style={code={
    \coordinate (-left) at ({-1.88*cos(\rimangle)},{2.8-.42*sin(\rimangle)});
    \shade[left color=coneshell!85,right color=coneshell,middle color=coneshell!12]
      (0,0) -- (-left)
      arc[start angle=180+\rimangle,end angle=-\rimangle,x radius=1.88,y radius=.42]
      -- cycle;
    \foreach \angle in {247,294}
      \draw[coneedge!40,thin] (0,0) -- ({1.88*cos(\angle)},{2.8+.42*sin(\angle)});
    \draw[coneedge,line width=.6pt] (-left) -- (0,0) --
      ({1.88*cos(\rimangle)},{2.8-.42*sin(\rimangle)});
    \filldraw[fill=coneshell!24,draw=coneedge,line width=.6pt]
      (0,2.8) ellipse [x radius=1.88,y radius=.42];
    \begin{scope}[scale=.62]
      \fill[coneshell!32] (0,2.8) ellipse [x radius=1.88,y radius=.42];
      \draw[coneedge!85,densely dashed,thin] (1.88,2.8)
        arc[start angle=0,end angle=180,x radius=1.88,y radius=.42];
      \draw[coneedge,line width=.5pt] (-1.88,2.8)
        arc[start angle=180,end angle=360,x radius=1.88,y radius=.42];
    \end{scope}
  }}}
  \node at (0,3.79) {(a) One observation event};
  \begin{scope}[shift={(0,2.83)},yscale=-1]
    \pic[transform shape] (past) {light cone};
    \coordinate (boundary source) at ({-.62*1.88*.8},{.62*(2.8-.42*.6)});
    \coordinate (interior source) at (.23,{.62*2.8});
    \draw[light ray] (0,0) -- (boundary source) coordinate[pos=.48] (ray label point);
  \end{scope}
  \draw[guide] (boundary source) -- (-1.87,1.03)
    node[above,align=center,text=coneink] {source event\\on the rim};
  \draw[guide] (interior source) -- (1.63,1.53)
    node[above,align=center,text=coneink] {source event\\inside the disk};
  \draw[guide] (ray label point) -- (-1.11,2.57)
    node[left,align=center,text=coneray] {null\\geodesic};
  \filldraw[on cone] (boundary source) circle (2.6pt);
  \filldraw[off cone] (interior source) circle (2.2pt);
  \fill[coneink] (0,2.83) circle (2pt) node[above] {observer $z$};

  \begin{scope}[xshift=5.1cm]
    \node at (.52,3.79) {(b) One emission event};
    \pic (future) {light cone};
    \pgfmathsetmacro{\obsx}{.62*1.88*.8}
    \coordinate (arrival) at (\obsx,{.62*(2.8-.42*.6)});
    \draw[->,coneink,line width=.65pt] (\obsx,-.13) -- (\obsx,3.42);
    \draw[coneink,line width=1.55pt] (arrival) -- (\obsx,2.68);
    \draw[light ray] (0,0) -- (arrival);
    \fill[coneink] (0,0) circle (2pt) node[below left] {source event $S$};
    \node[below right,align=left] at (.76,-.11) {observer's\\worldline};
    \foreach \height/\reading in {.53/before arrival,2.28/possible tail}
      {
        \draw[guide] (\obsx,\height) -- (2.02,\height)
          node[right,text=coneink] {\reading};
        \filldraw[off cone] (\obsx,\height) circle (2.2pt);
      }
    \draw[guide] (arrival) -- (2.02,{.62*(2.8-.42*.6)})
      node[right,text=coneray] {direct arrival};
    \filldraw[on cone] (arrival) circle (2.6pt);
  \end{scope}
\end{tikzpicture}
\caption{Two schematic views of the light cone in spacetime, with time increasing
upwards. In each panel the cone surface is swept out by null geodesics through its
vertex. The highlighted ray is one such geodesic.
In (a) the reading is fixed at $z$. The two dots mark alternative source events
for a single impulse on an earlier time slice. A source event on the rim
contributes directly at $z$, while one inside the disk can contribute through the
tail. In (b) the source event $S$ is fixed. The observer first lies
outside its future cone, then receives the direct signal at the crossing.
Along the highlighted segment the observer is inside the cone, where the same
impulse can still contribute to successive readings through the tail.}
\label{fig:past-cone}
\end{figure}
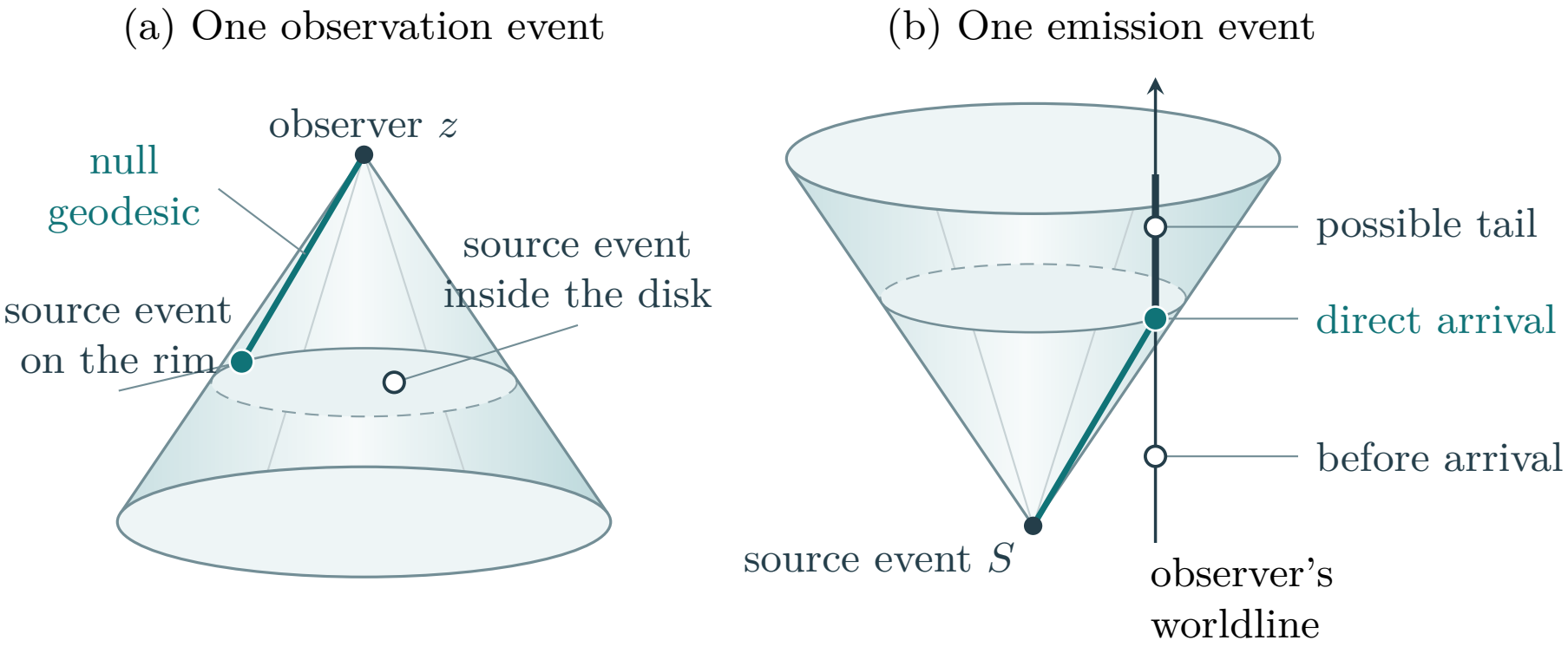

We work locally in a convex normal neighbourhood $\mathcal O$ which is also
causally convex. Thus any two events in $\mathcal O$ are joined by a unique
geodesic within $\mathcal O$, and every causal curve joining them remains
in $\mathcal O$. The null geodesics arriving at $z$ generate its past light
cone. With the observation event fixed, the direct signal comes from
source events on this cone, while the tail comes from its interior
(Figure~\ref{fig:past-cone}(a)). If instead we fix the emission event,
the observer receives the direct signal upon crossing its future light
cone and may continue to receive the tail thereafter
(Figure~\ref{fig:past-cone}(b)).
\par
The main geometric difficulty arises when the observer moves across
the light cone. How can we compute the change in the focusing of the
rays if we know the curvature only along the original cone?
In Theorem~\ref{thm:main-amplitude} we show that, to first order,
it suffices to know certain components of the curvature and their
tangential covariant derivatives along the ray joining $z'$ to $z$.
In vacuum we obtain a corresponding result at second order.
The extreme incoming curvature component then enters through the
shear of the rays, but its contribution drops out of the transport
equation determining the tail on the cone
(Corollary~\ref{cor:tail-trace}).

The amplitude of the direct signal depends on how neighbouring null
geodesics issuing from $z'$ spread apart or focus as they travel towards
$z$. This information is encoded in the van Vleck--Morette determinant
$\Delta(z,z')$. Write $\Gamma(z,z')$ for twice Synge's world function,
the signed squared geodesic interval. In a common local coordinate chart we have \cite[Eq.~(7.2)]{PoissonReview}
\[
  \Delta(z,z')
  =-\frac{\det\!\left[-\tfrac12\nabla_a\nabla_{b'}\Gamma(z,z')\right]}
  {\sqrt{|\det g(z)|}\,\sqrt{|\det g(z')|}},
\]
where the unprimed and primed indices denote differentiation with respect
to $z$ and $z'$, respectively. Geometrically, $\Delta(z,z')$ is the
reciprocal of the volume Jacobian of the exponential map $\exp_{z'}$
at $\exp_{z'}^{-1}(z)$. In Minkowski spacetime, under the natural
identification of each tangent space with $\mathbb R^{1+3}$, the
exponential map is simply the translation $w\mapsto z'+w$,
and consequently $\Delta\equiv1$.
\par
The Hadamard representation (Section~\ref{sec:prelim}) makes the dependence
of the direct signal on $\Delta$ explicit. The direct
amplitude is $U=\Delta^{1/2}$, and a smooth coefficient $V$ describes
the tail. In $\mathcal O$ the kernel of $G$ is
\[
G(z,z')=\frac{1}{2\pi}\big[U(z,z')\delta_+(\Gamma(z,z'))
    +V(z,z')\theta_+(\Gamma(z,z'))\big].
\]
Here $\delta$ and $\theta$ denote the Dirac delta distribution and the
Heaviside function, respectively, and the subscript $+$ selects the
causal future of $z'$. Thus the delta term samples source events on the cone, where $\Gamma=0$, and
the step function selects the interior, where $\Gamma>0$.
For a general source $f$, the observed field is
$Gf(z)=\int_M G(z,z')f(z')\,d\mu_g(z')$, where $d\mu_g$ is the metric volume
measure and the integral is understood in the sense of distributions.
\par
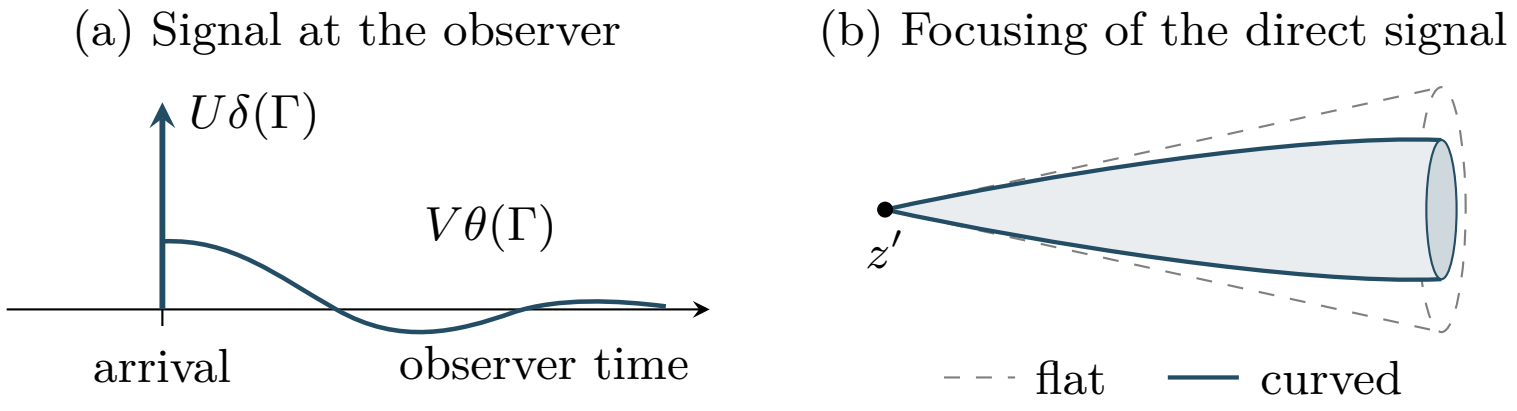
\begin{figure}[!ht]
\centering
\begin{tikzpicture}[x=1cm,y=1cm,font=\footnotesize,>=stealth]
  \begin{scope}
    \node at (2.25,2.44) {(a) Signal at the observer};
    \draw[->,thin] (0,.61) -- (4.65,.61);
    \node[anchor=east] at (4.65,.26) {observer time};
    \draw[->,rayblue,line width=1.1pt] (1.03,.61) -- (1.03,1.98);
    \node[anchor=west] at (1.07,1.89) {$U\delta(\Gamma)$};
    \draw[rayblue,line width=.85pt] (1.03,1.06)
      .. controls (1.49,1.08) and (1.79,.83) .. (2.18,.61)
      .. controls (2.60,.37) and (2.98,.46) .. (3.35,.59)
      .. controls (3.65,.69) and (4.04,.67) .. (4.36,.63);
    \node at (3.20,1.15) {$V\theta(\Gamma)$};
    \draw[thin] (1.03,.61) -- (1.03,.50);
    \node[below] at (1.03,.48) {arrival};
  \end{scope}
  \begin{scope}[xshift=5.65cm]
    \node at (2.0,2.44) {(b) Focusing of the direct signal};
    \draw[gray,dashed] (.16,1.27) -- (3.84,2.08);
    \draw[gray,dashed] (.16,1.27) -- (3.84,.46);
    \draw[gray,dashed] (3.84,1.27) ellipse [x radius=.16,y radius=.81];
    \fill[rayblue!10] (.16,1.27)
      .. controls (1.16,1.49) and (2.91,1.77) .. (3.84,1.73)
      -- (3.84,.81)
      .. controls (2.91,.77) and (1.16,1.05) .. cycle;
    \draw[rayblue,line width=.8pt] (.16,1.27)
      .. controls (1.16,1.49) and (2.91,1.77) .. (3.84,1.73);
    \draw[rayblue,line width=.8pt] (.16,1.27)
      .. controls (1.16,1.05) and (2.91,.77) .. (3.84,.81);
    \filldraw[fill=rayblue!22,draw=rayblue] (3.84,1.27) ellipse [x radius=.10,y radius=.46];
    \fill (.16,1.27) circle (1.5pt) node[below] {$z'$};
    \draw[gray,dashed] (.55,.16) -- (1.02,.16) node[right,text=black] {flat};
    \draw[rayblue,line width=.8pt] (2.03,.16) -- (2.50,.16) node[right,text=black] {curved};
  \end{scope}
\end{tikzpicture}
\caption{The direct arrival and the tail in \eqref{eq:hadamard}.
In (a) the arrow represents a delta impulse. The curve illustrates one possible
tail after arrival. Its sign and shape depend on the geometry.
In (b) two narrow bundles leave the source with the same solid angle.
At the same affine distance, with the same initial normalisation, the focused
bundle in this example has a smaller cross-sectional area and hence a larger
amplitude $U=\Delta^{1/2}$ than in flat spacetime.}
\label{fig:signal-focusing}
\end{figure}

Figure~\ref{fig:signal-focusing} illustrates the response to a point impulse and
the geometric meaning of its direct amplitude.

Moving the source and observer together can change the signal in three
ways. Two events initially joined by a null geodesic may cease to be
null separated, changing which source events contribute to the direct
signal. The motion may also change the focusing of neighbouring rays
and the contribution from the tail. We would like to understand how
each of these effects depends on the vector field generating the motion.
\par
Let $\Phi_s$ be the local flow of a smooth vector field $v$. For
sufficiently small $|s|$ the flow is defined near $z$ and on a
neighbourhood of $\supp f$. We transport the source by
$f\circ\Phi_{-s}$, extended by zero outside the image of this
neighbourhood under $\Phi_s$, and move the observation event to
$\Phi_s(z)$. The infinitesimal change in the reading is therefore
\[
\left.\frac{d}{ds}\right|_{s=0}
   \bigl[G(f\circ\Phi_{-s})\bigr](\Phi_s(z))
   = Z(Gf)(z)-G(Zf)(z),\qquad Z=v\cdot\nabla.
\]
For an isometric flow the reading is independent of $s$, so
$[Z,G]=0$. For a conformal flow the ordinary commutator need
no longer vanish, since the source and the field transform with different
weights. This leads us to the weighted commutator studied in this article.

\subsection{Conformal Killing fields and commutators}

We begin by describing the infinitesimal effect of a flow on the conformal
geometry of spacetime and on the propagation of waves. The former is measured
by the trace-free deformation tensor of the generating vector field, and the
latter, after accounting for the conformal weights, by a commutator with the
forward propagator.

\subsubsection{The trace-free deformation tensor}

Since the propagation of wavefronts is governed by the null geometry of
spacetime, it is natural to consider transformations which preserve the
light cones. Recall that a vector field $v$ is \emph{Killing} if its local
flow $\Phi_s$ preserves the metric, that is, $\Phi_s^*g=g$. A more general
class of symmetries is obtained by allowing the metric to be rescaled by
a positive function. We say that $v$ is a \emph{conformal Killing field} if
\[
  \Phi_s^*g=e^{2\omega_s}g
\]
for a smooth family of functions $\omega_s$. Since the condition $g(k,k)=0$
is invariant under such a rescaling, $d\Phi_s$ maps the cone of null
directions at each point to the cone of null directions at its image.
\par
Differentiating at $s=0$ gives $\Lie_v g=2\dot\omega_0 g$. Taking the
trace in four dimensions gives $2\dvg_g v=8\dot\omega_0$. Thus the
infinitesimal change in scale is determined by the divergence of $v$.
For an arbitrary smooth vector field $v$, put
\[
  \lambda:=\tfrac14\dvg_g v,\qquad
  \pih:=\Lie_v g-2\lambda g.
\]
The tensor $\pih$ is the trace-free part of $\Lie_v g$. It vanishes
precisely when $v$ is conformal Killing. Indeed, if $\pih=0$, then
$\frac{d}{ds}\Phi_s^*g=2(\lambda\circ\Phi_s)\Phi_s^*g$, so integration
along the flow gives $\omega_s=\int_0^s\lambda\circ\Phi_r\,dr$.
Thus the trace part of $\Lie_v g$ describes the infinitesimal rescaling
of the metric, while its trace-free part measures the infinitesimal
deformation of the light cones.

\subsubsection{Conformal covariance and the weighted commutator}\label{sec:weighted-flow}

Suppose for the moment that the conformal flow is defined globally.
Since it is connected to the identity, it preserves the time orientation.
Both $\Phi_s$ and its inverse therefore map future-directed causal curves
to future-directed causal curves. In particular,
$\Phi_s(J^\pm(p))=J^\pm(\Phi_s(p))$.
\par
To see how the forward propagator transforms, apply the conformal
covariance identity above to $u=G_g f$. For $\widetilde g=e^{2\omega}g$,
the field $e^{-\omega}G_g f$ solves the equation for $\widetilde g$ with
source $e^{-3\omega}f$ (Section~\ref{sec:curved}). The rescaling preserves
the causal future of the source, so forward uniqueness gives
$G_{\widetilde g}(e^{-3\omega}f)=e^{-\omega}G_g f$.
\par
We can now compute the propagator for $\Phi_s^*g$ in two ways.
Writing $T_sf=f\circ\Phi_s$, we obtain by change of variables and
conformal covariance, respectively (see also \cite[Lemma~2.2]{Pinamonti}),
\[
  G_{\Phi_s^*g}=T_sG_gT_s^{-1}=e^{-\omega_s}G_g e^{3\omega_s}.
\]
Since $\dot T_0=Z=v\cdot\nabla$ and $\dot\omega_0=\lambda$,
differentiation at $s=0$ gives $ZG-GZ=-\lambda G+3G\lambda$.
This leads us to define, for any smooth vector field $v$, the
\emph{weighted commutator}
\begin{equation}\label{eq:weighted-commutator}
  C_v:=(Z+\lambda)G-G(Z+3\lambda).
\end{equation}
For a global conformal flow we have just shown that $C_v=0$.
\par
The assumption of a global flow can be removed by working directly
with the differential operator. For a reading at $z$, it suffices
that $v$ be conformal Killing near $J^-(z)\cap J^+(\supp f)$
(Theorem~\ref{thm:commutator}). We seek to understand quantitatively
how $C_v$ depends on $\pih$ when the latter does not vanish.

\subsubsection{The case of Minkowski spacetime}\label{sec:flat-example}

We first examine this dependence in Minkowski spacetime, where the
displacement of the light cone can be studied in the absence of curvature.
Let $z=(t,x)$ and $z'=(t',x')$ be two events in Minkowski spacetime
$(\mathbb R^{1+3},\eta)$, where $\eta=dt^2-|dx|^2$. The scalar curvature
vanishes, the van Vleck--Morette determinant is identically one and there
is no tail. Thus the forward kernel reduces to
\[
  G(z,z')=\frac1{2\pi}\delta_+\big((t-t')^2-|x-x'|^2\big).
\]
Translations, spatial rotations and Lorentz boosts preserve the metric.
For each of their generators $Z$ we have $\lambda=0$, so that
$C_v=[Z,G]=0$.
\par
Consider now the dilation $\Phi_s(t,x)=(e^st,e^sx)$, generated by the
scaling vector field $S=t\partial_t+x\cdot\nabla_x$. Since
$\Phi_s^*\eta=e^{2s}\eta$, we have $\Lie_S\eta=2\eta$ and $\lambda=1$.
The vanishing of the weighted commutator therefore gives
\[
  (S+1)G-G(S+3)=0,\qquad\text{or equivalently}\qquad [S,G]=2G.
\]
The dilation preserves the null separation of the two events, even
though the ordinary commutator does not vanish.
\par
To see what changes for a general flow $\Phi_s$, suppose that $z'$ and
$z$ are joined by the null ray $\gamma(r)=z'+rw$, $0\leq r\leq1$, where
$w=z-z'$. As both endpoints move under the flow, their squared
interval $q\big(\Phi_s(z)-\Phi_s(z')\big)$, where $q(w)=\eta(w,w)$,
may cease to vanish. We call its derivative with respect to $s$ at
$s=0$ the \emph{first variation} of the squared interval and write
\[
 \disp(z,z'):=\left.\frac{d}{ds}\right|_{s=0}
 q\big(\Phi_s(z)-\Phi_s(z')\big)
 =2\eta\big(v(z)-v(z'),w\big).
\]
Along the original ray,
$2\frac{d}{dr}\eta(v(\gamma(r)),w)=(\Lie_v\eta)_{\gamma(r)}(w,w)$.
Since $\eta(w,w)=0$, the pure trace part of $\Lie_v\eta$ drops out.
Integrating along the ray therefore gives
\[
  \disp(z,z')=\int_0^1\pih_{\gamma(r)}(w,w)\,dr.
\]
Thus the displacement of the cone depends only on the component of
$\pih$ in the direction of the null ray. In Section~\ref{sec:flat} we
show how this integral enters the commutator as the coefficient of the
differentiated delta distribution, up to the factor $1/(2\pi)$.
On a curved spacetime the same ray integral governs the displacement,
but one must also account for changes in the focusing of neighbouring
rays and in the tail.

\subsection{Vector-field methods and null-cone representations}\label{sec:vector-fields}

The effect of a vector field on wave propagation can be studied by commuting
either the wave equation or its forward solution operator. The first approach
describes how the deformation of the metric enters the equation at each
point. The second allows us to follow its contribution along a light ray
from the source to the observer.

\subsubsection{Commuting the wave equation}

The basic observation underlying the vector-field method is that if a
differential operator $X$ commutes with the wave operator, then $Xu$ solves
the homogeneous wave equation whenever $u$ does. For instance, if $v$ is
a Killing field with flow $\Phi_s$, then
\[
  \Box_g(u\circ\Phi_s)=(\Box_g u)\circ\Phi_s.
\]
Differentiating at $s=0$ gives
\[
  [\Box_g,v\cdot\nabla]=0.
\]
In Minkowski spacetime one can therefore apply
energy estimates to successive derivatives of $u$ along the generators of
translations, rotations and Lorentz boosts. Combining such estimates with
suitable Sobolev inequalities yields pointwise decay estimates for the wave
and its derivatives. Klainerman's work on uniform decay
\cite{Klainerman1985} exploits precisely this Lorentz invariance.
\par
For nonlinear wave equations, pointwise decay helps control the accumulation
of nonlinear terms in time. This is important in the study of the lifespan
of solutions with small initial data, as in the work of Fritz John
\cite{John1976} and his subsequent work with Klainerman \cite{JohnKlainerman}.
On the other hand, a general curved spacetime may admit no nontrivial Killing fields.
One is then led to construct approximate symmetries and to control the error
terms arising from their failure to commute with the equations under
consideration. A prominent example is the proof of the global nonlinear
stability of Minkowski spacetime by Christodoulou and Klainerman~\cite{CK}.
In their work, geometric analogues of the Killing and conformal Killing
fields of Minkowski spacetime are constructed using the spacelike and null
foliations of the perturbed spacetime. The deformation tensors of these
vector fields and their derivatives enter the error terms arising from
commutation of the Bianchi equations and play an important role in the
curvature estimates.
\par
For the conformally coupled wave equation $\Pc_g u=f$, the two weights
in \eqref{eq:weighted-commutator} lead us to consider the differential operator
\[
  \mathcal D_v:=\Pc_g(Z+\lambda)-(Z+3\lambda)\Pc_g.
\]
The commuted field $(Z+\lambda)u$ then satisfies
\[
  \Pc_g\big((Z+\lambda)u\big)=(Z+3\lambda)f+\mathcal D_v u.
\]
Thus $\mathcal D_v u$ is the additional source produced by commuting the
equation. It vanishes for conformal Killing fields. For general $v$, the
terms involving second derivatives of $u$ in Minkowski spacetime are
$\pih^{ab}\partial_a\partial_b u$.

\subsubsection{Commuting the forward propagator}

We now return to the weighted commutator $C_v$ introduced in
\eqref{eq:weighted-commutator} to describe the change in the signal received
by the observer. Taking $u=Gf$ in the commuted equation gives
\[
  \Pc_g C_v f=\mathcal D_v Gf.
\]
Since $C_v f$ is supported in $J^+(\supp f)$, forward uniqueness gives
\[
  C_v f=G\mathcal D_v Gf,\qquad f\in C_c^\infty(M).
\]
Thus $C_v f$ is precisely the wave generated by the additional source
$\mathcal D_v Gf$ arising from commutation of the equation. This source
need not be compactly supported, but its support lies in the causal future
of the compact set $\supp f$. We therefore understand the outer $G$ as
the forward solution operator on past-compact sources.
\par
The kernel of $C_v$ reveals which components of the deformation
affect the arrival of the signal. In Minkowski spacetime the
coefficient of the transverse derivative of $f$ depends only on the
integral of $\pih(L,L)$ along the null ray with tangent $L$
(Proposition~\ref{prop:kirchhoff}).
\par
An important example of a representation adapted to the null geometry of
spacetime is the Kirchhoff--Sobolev parametrix of Klainerman and
Rodnianski~\cite{KRparametrix} for covariant wave equations. In their
construction, the leading amplitude is transported along the null generators,
and the remainder is expressed as an integral over the null cone involving
the solution itself. This allows one to obtain estimates in terms of
geometric quantities associated with the null hypersurface without
constructing the full interior tail of the Green function.
\par
In the present article, we are interested in distinguishing the effects of
a deformation of the metric on the direct signal and on the tail. For this
purpose, we use the Hadamard representation, which makes both contributions
explicit in terms of the source through the amplitudes $U$ and $V$.
Differentiating the singular factor
$\delta(\Gamma)$ gives $\dot\Gamma\,\delta'(\Gamma)$, where $\dot\Gamma$
records the first variation of the squared geodesic interval.
Differentiating $U=\Delta^{1/2}$ requires us to understand how the
focusing of neighbouring rays changes as the endpoints move. Even if
the original geodesic is null, the geodesic joining the varied endpoints
need no longer be null. We are thus led to study derivatives of the
van Vleck determinant transverse to the light cone.

\subsection{Overview of results}

We return to the question posed at the beginning of this article.
Suppose that the source and observer move together under the local
flow of a smooth vector field $v$. Our first theorem separates the
effect of the conformal weights from the change in the signal due
to deformation of the conformal geometry.

\subsubsection{A geometric representation of the commutator}

To compute the weighted response, we hold both events
fixed and vary the metric in the direction
$\pih=\Lie_v g-2\lambda g$, where $\lambda=\tfrac14\dvg_g v$.
For a smooth family of metrics $g_a$ with $g_0=g$ and $\dot g_0=h$, write
\[
 A_*[h]=\left.\frac{d}{da}\right|_{a=0}A_{g_a}.
\]
We use this notation for the forward propagator $G$, the direct
amplitude $U=\Delta^{1/2}$ and the tail coefficient $V$ in the Hadamard
representation \eqref{eq:hadamard}.

\begin{maintheorem}[Theorem~\ref{thm:commutator} and Proposition~\ref{prop:kernel}]\label{thm:main-kernel}
\begin{enumerate}
\item For $f\in C_c^\infty(M)$ and $v$ smooth near
$J^-(z)\cap J^+(\supp f)$, the weighted commutator
\eqref{eq:weighted-commutator} satisfies
\[
 C_v f(z)=(G_*[\pih]f)(z),
\]
with the metric variation localised as in Theorem~\ref{thm:commutator}.
\item In a causally convex normal neighbourhood where \eqref{eq:hadamard}
holds, let $\gamma\colon[0,1]\to M$ be the affinely parametrised geodesic
from $z'$ to $z$ and put
\[
 \disp(z,z')=\int_0^1\pih_{\gamma(s)}(\dot\gamma,\dot\gamma)\,ds.
\]
The kernel of $C_v$ is given by
\[
\begin{aligned}
 2\pi C_v(z,z')={}&U\disp\,\delta'_+(\Gamma)\\
 &+\big(U_*[\pih]+V\disp\big)\delta_+(\Gamma)\\
 &+V_*[\pih]\theta_+(\Gamma).
\end{aligned}
\]
Write $X_v=v(z)\oplus v(z')$ for the simultaneous action on the endpoints
and put
\[
 \defect=\int_0^1\lambda(\gamma(s))\,ds
       -\tfrac12\big(\lambda(z)+\lambda(z')\big).
\]
Then $U_*[\pih]=X_v U-2\defect U$ on the cone and
$V_*[\pih]=X_v V+(\lambda(z)+\lambda(z'))V$ in its interior.
\end{enumerate}
\end{maintheorem}

\noindent\emph{Interpretation in terms of the observed signal.}
For a smooth source transported by the flow, the infinitesimal change in
the reading is $[Z,G]f(z)$. Combining \eqref{eq:weighted-commutator}
with the first assertion of Theorem~\ref{thm:main-kernel} gives
\[
 \left.\frac{d}{ds}\right|_{s=0}
 \bigl[G(f\circ\Phi_{-s})\bigr](\Phi_s(z))
 =(G_*[\pih]f)(z)-\lambda(z)Gf(z)+3G(\lambda f)(z).
\]
For a Killing field all three terms vanish. For a conformal Killing field
only the two terms arising from the conformal weights remain. For a general
vector field the additional contribution depends on $v$ only through $\pih$.
\par
For the point pulse in our opening question, we keep the strength of
the impulse fixed as its location moves from $z'$ to $\Phi_s(z')$.
The response is then given by the kernel itself. In the sense of
distributions in the two endpoints,
\[
 \left.\frac{d}{ds}\right|_{s=0}G(\Phi_s(z),\Phi_s(z'))
 =C_v(z,z')-\bigl(\lambda(z)+\lambda(z')\bigr)G(z,z').
\]
Indeed, integrating the source derivative in \eqref{eq:weighted-commutator}
by parts against $d\mu_g(z')$ contributes the divergence
$\dvg_g v(z')=4\lambda(z')$. This accounts for the change in the source
weight when we pass from a transported scalar function to an impulse of
fixed strength.
\par
\noindent\emph{Displacement of the light cone.}
To see how the flow affects the direct signal, start with source and observation
events joined by a light ray, as in Figure~\ref{fig:endpoints}(a). Moving both
events can change their null separation. The coefficient $\disp$ measures this
change to first order and depends only on $\pih(L,L)$ along the original ray,
where $L=\dot\gamma$. In the kernel, this shift of the cone differentiates
$\delta(\Gamma)$ and produces the term $U\disp\delta'(\Gamma)$.
To interpret $\disp$ as a displacement, let $z_a$ lie on the cone of
the varied metric with vertex $z'$ and $z_0=z$. Differentiating
$\Gamma_a(z_a,z')=0$ gives $d_z\Gamma(\dot z_0)=-\disp(z,z')$.
Away from the vertex this determines the transverse motion in the
normalisation of $\Gamma$ used here. The restriction of the coefficient of
$\delta'$ to the smooth cone determines the term differentiating the
source. Its extension off the cone also affects the term of order zero,
since $\Gamma\delta'(\Gamma)=-\delta(\Gamma)$. We use the same geodesic
integral for nearby pairs.
\par
The representation in Theorem~\ref{thm:main-kernel} suggests two
complementary ways of studying the observed response. We may choose a
vector field adapted to the observation event so as to cancel the direct
signal with a suitable choice of weight. Alternatively, for a prescribed
vector field, we may estimate the response in terms of its departure
from conformal symmetry.
\par
\noindent\emph{Isolating the tail by a choice of vector field.}
The restriction of a Killing field to an affinely parametrised
geodesic is a Jacobi field. Indeed, its flow carries the geodesic
to a family of geodesics, and differentiating the geodesic equation
gives $D_t^2J+R(J,\dot\gamma)\dot\gamma=0$ for the variation
field $J$, where $D_t=\nabla_{\dot\gamma}$.
Following Harte~\cite{HarteAS}, we impose this property only along
the geodesics issuing from the observation event $z$.
\par
In a causally convex normal neighbourhood of $z$, prescribe $v(z)=v_0$ and $\nabla v|_z=\Omega+cI$, with $\Omega$
skew-adjoint and $c\in\R$, and extend these data by the Jacobi
equation. Proposition~\ref{prop:anchored} gives $X_v\Gamma=2c\Gamma$,
so the flow preserves null separation from $z$ to first order.
With source weight $\tfrac12\dvg_g v$, the response
\[
 Z(Gf)(z)-G\big((Z+\tfrac12\dvg_g v)f\big)(z)
\]
has only a tail contribution. Returning to $C_v f(z)$ adds
$-G((\lambda-\lambda(z))f)(z)$, which can have a direct contribution.
\par
\noindent\emph{Accumulation of the deformation along null rays.}
For a prescribed vector field, the displacement of the cone can
produce a transverse derivative of the source even in Minkowski
spacetime. Under the decay assumptions of Corollary~\ref{cor:flatbound},
for $z=(t,x)$ with $t\geq0$ and $f$ supported in $\{t'\geq0\}$,
\[
 |C_v f(z)|\leq\varepsilon\left(
 \tfrac94\,G|f|(z)+\tfrac14\ln(1+t)\,G|\Lb f|(z)\right).
\]
Here $\Lb=(1,-\omega)$ is evaluated separately on each generator
with tangent $L=(1,\omega)$. The logarithm comes from integrating
the bound $\varepsilon/(1+t')$ for $|\pih(L,L)|$ along that
generator. Remark~\ref{rem:flat-sharp} shows that this loss is sharp.

\subsubsection{Transverse derivatives of the van Vleck determinant}

Theorem~\ref{thm:main-kernel} expresses the displacement of the light cone
directly as an integral of $\pih$ along the original ray. To understand
how the direct signal changes, it remains to determine how the motion
of the endpoints affects the focusing of neighbouring rays. Since
$U=\Delta^{1/2}$, the amplitude identity in Theorem~\ref{thm:main-kernel}
gives, on the cone,
\[
 U_*[\pih]=U\left(\tfrac12 X_v\ln\Delta-2\defect\right).
\]
The term $\defect$ is determined by the values of $\lambda$ along the
ray. It is therefore the endpoint derivative $X_v\ln\Delta$ that we
must express in terms of curvature to understand the change in focusing.
The variation of the tail coefficient $V$ is governed by the characteristic
data induced by the Hadamard transport equations and the subsequent
propagation of these data in the interior of the light cone. We return to
this contribution in Sections~\ref{sec:weak} and~\ref{sec:vacuum}, where
we show, in particular, that the first variation of the tail vanishes
under vacuum perturbations of Minkowski spacetime.
\par
\begin{figure}[!ht]
\centering
\begin{tikzpicture}[x=1.14cm,y=1.14cm,font=\small]
  \begin{scope}
    \node at (1.35,2.75) {(a) Moving both endpoints};
    \draw[wave ray] (0,0) -- (2,2);
    \draw[varied ray] (.75,0) -- (2.35,2);
    \draw[variation] (.04,0) -- (.70,0);
    \draw[variation] (2.02,2) -- (2.31,2);
    \fill (0,0) circle (1.5pt) node[below left] {$z'$};
    \fill (2,2) circle (1.5pt) node[above left] {$z$};
    \filldraw[fill=white] (.75,0) circle (1.6pt) node[below right] {$\Phi_h z'$};
    \filldraw[fill=white] (2.35,2) circle (1.6pt) node[above right] {$\Phi_h z$};
  \end{scope}
  \begin{scope}[xshift=6.84cm]
    \node at (1.35,2.75) {(b) Fixing the source};
    \draw[wave ray] (0,0) -- (2,2);
    \draw[varied ray] (0,0) -- (2.95,2);
    \draw[variation] (2.02,2) -- (2.91,2) node[midway,above] {$W$};
    \draw[variation] (1,1) -- (1.45,1);
    \node[anchor=west] at (1.48,.98) {$\widetilde W(t)$};
    \fill (0,0) circle (1.5pt) node[below] {$z'$};
    \fill (2,2) circle (1.5pt) node[above left] {$z$};
    \filldraw[fill=white] (2.95,2) circle (1.6pt) node[below right] {$z_\varepsilon$};
  \end{scope}
\end{tikzpicture}
\caption{Two variations of a null geodesic from $z'$ to $z$ (solid).
The dashed lines are the geodesics joining the varied endpoints.
In (a) the rate of change of $\Gamma$ is $\disp$ on the original ray.
In (b) the endpoint follows $z_\varepsilon=\exp_z(\varepsilon W)$.
The resulting Jacobi field $\widetilde W$ vanishes at the source and
equals $W$ at the endpoint.}
\label{fig:endpoints}
\end{figure}
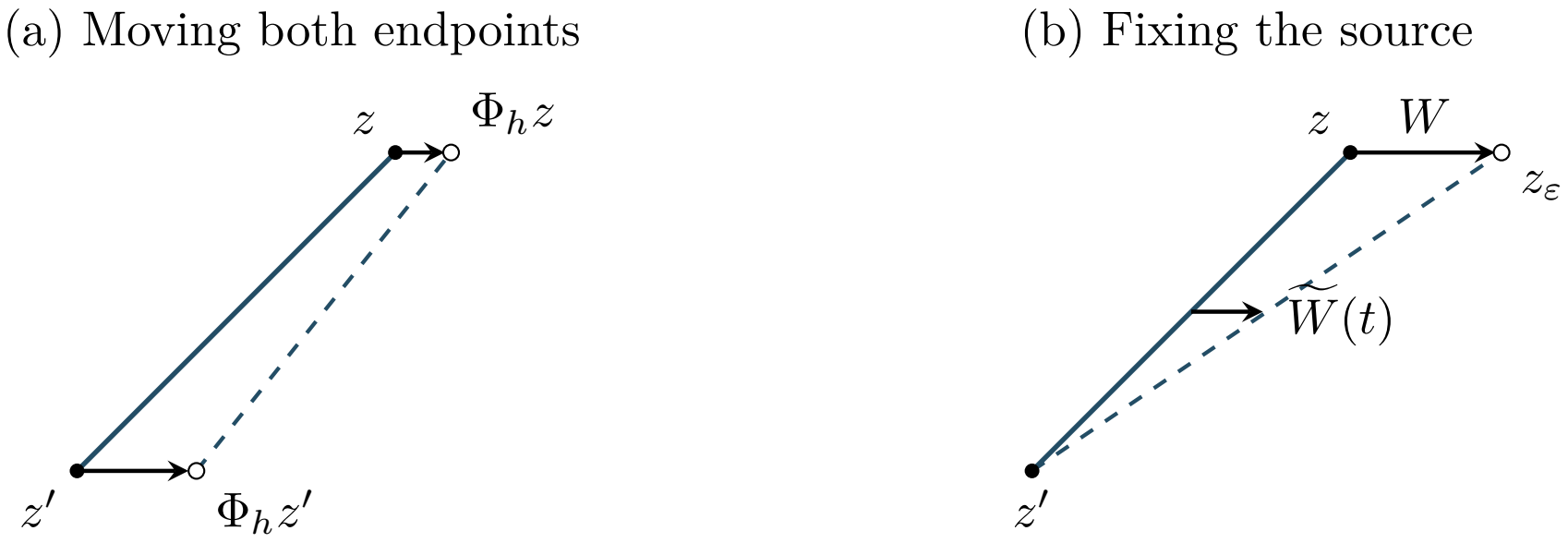

By symmetry of $\Delta$, the simultaneous derivative is the sum
of two derivatives in the first argument,
\[
 X_v\ln\Delta(z,z')
 =v(z)\cdot\nabla_1\ln\Delta(z,z')
 +v(z')\cdot\nabla_1\ln\Delta(z',z).
\]
It therefore suffices to fix the source and vary the observation event
as in Figure~\ref{fig:endpoints}(b). For the second term we reverse
the geodesic and use a null frame adapted to the reversed ray.
\par
Write $\gamma(t)=\exp_{z'}(tL)$ and vary the initial velocity $L$ in
the direction $Y\in T_{z'}M$. In a parallel frame the resulting Jacobi
field is $J_Y(t)=J(t)Y$, where $J(t)$ is a $4\times4$ matrix.
As we show in Section~\ref{sec:jacobi-determinant}, for $0<t\leq1$,
\[
 J''+R_{\dot\gamma}J=0,\qquad
 J(0)=0,\quad J'(0)=I,\qquad
 U(\gamma(t),z')=\det\!\left(\frac{J(t)}{t}\right)^{-1/2},
\]
where $R_{\dot\gamma}(Y)=R(Y,\dot\gamma)\dot\gamma$. Since
$J(t)/t\to I$ as $t\to0$, the amplitude extends smoothly to the
vertex with $U(z',z')=1$.
\par
Varying the observation event changes the geodesic along which we
evaluate the curvature. If $\widetilde W$ denotes the resulting
variation field, differentiating the Jacobi equation introduces a term
involving
\[
 (\nabla_{\widetilde W}R)(\,\cdot\,,\dot\gamma)\dot\gamma.
\]
When the observation event moves across the light cone, $\widetilde W$
may have a component transverse to the cone. One might therefore
expect that to determine the change in amplitude one needs to know
how the curvature varies away from the cone.
\par
This distinction is particularly important in the characteristic
initial value problem for the Einstein equations. From the restriction
of a scalar function to a null hypersurface one can compute its
tangential derivatives, whereas to determine a transverse derivative
one needs additional information, for instance from the equations.
Moreover, the different null components of the curvature tensor may
have different rates of decay. We are thus led to ask which components
of the curvature and which of their derivatives enter the variation
of the amplitude.

For the commutator in Theorem~\ref{thm:main-kernel} we need only the
first variation of $U$. Our second theorem shows that even for motion
across the cone this variation can be computed using only tangential
derivatives of curvature. This holds without imposing the Einstein
equations.
\par
A further motivation for studying higher variations comes from the
vector-field method discussed in Section~\ref{sec:vector-fields}.
In applications to nonlinear wave equations one typically commutes
the equation with several vector fields in succession. The corresponding iterated
commutators of the forward propagator involve second derivatives of $U$
in each endpoint separately as well as mixed derivatives. Here we fix the source and vary the observation event. We ask
whether tangential derivatives of curvature still suffice at second
order and how the incoming curvature components enter the variation.
\par
The second variation also has a direct geometric interpretation.
Suppose, for instance, that the observation event moves along the
geodesic $z_a=\exp_z(aW)$, where $W\in T_zM$, and that the amplitude
is stationary at $a=0$. The second variation then gives the quadratic
change in amplitude. More generally, since $U=\Delta^{1/2}$, the
relative rate of change of the amplitude and the variation of this
rate are given by
\[
 \left.\frac{d}{da}\right|_{a=0}\ln U(z_a,z')
   =\tfrac12 W\ln\Delta(z,z'),\qquad
 \left.\frac{d^2}{da^2}\right|_{a=0}\ln U(z_a,z')
   =\tfrac12\nabla_z^2\ln\Delta(W,W).
\]
Our expression for $W\ln\Delta$ in terms of tangential curvature data
is valid for null-separated endpoints. If $W$ points across the cone,
we cannot simply differentiate this expression in the direction $W$
to obtain the second variation. In vacuum we show that tangential
derivatives of curvature still suffice, although additional curvature
components now enter.
\par
Choose a parallel null frame $(L,e_1,e_2,\Lb)$ along the original ray
$\gamma$, with $L=\dot\gamma$ and $g(L,\Lb)=2$. The spacelike vectors
$e_1,e_2$ span the screen orthogonal to $L$ and $\Lb$, the two
spatial directions in which neighbouring rays can separate.
A derivative is tangential to the cone if each derivative slot lies in
$L^\perp=\operatorname{span}(L,e_1,e_2)$. In particular, tangential
derivatives include derivatives in the screen directions, which in
general cannot be recovered from curvature values on the ray alone.
\par
The \emph{null signature} of a component of $\nabla^jR$ is the number
of $L$ slots minus the number of $\Lb$ slots among the four curvature
slots. We count derivative slots separately. In vacuum the curvature
tensor coincides with the Weyl tensor. Its extreme null components
\[
 \alpha_{ab}=R(L,e_a,L,e_b),\qquad
 \ab_{ab}=R(\Lb,e_a,\Lb,e_b),\qquad a,b\in\{1,2\},
\]
are symmetric trace-free tensors on the screen. They describe the
tidal distortion of bundles of rays in the two null directions.
The components $\beta$ and $\bb$ are represented by
$R(\Lb,L,L,e_a)$ and $R(L,\Lb,\Lb,e_a)$, respectively.
The two components of signature zero, $\rho$ and $\sigma$, are
scalars. We call the components of negative signature,
$\bb$ and $\ab$, \emph{incoming}.
\par
Let $\chi$ be the endomorphism of the screen induced by
$Y\mapsto\nabla_Y L$ on the cone. Its trace is the expansion, the
relative rate of change of the cross-sectional area of a narrow
bundle of rays. Its trace-free part, the \emph{shear},
\[
 \chih=\chi-\tfrac12(\tr\chi)I,
\]
measures the distortion of the cross-section. For example, shear
alone can deform a circle into an ellipse while preserving its area
to first order.

\begin{samepage}
\begin{maintheorem}[Theorems~\ref{thm:A1} and \ref{thm:A2} and Corollary~\ref{cor:shear}]\label{thm:main-amplitude}
Let $z$ lie on the future light cone of $z'$ in a convex normal
neighbourhood, and let $\gamma$ be the generator joining them.
For any $W\in T_zM$ the following assertions hold.
\begin{enumerate}
\item For any smooth metric, $W\ln\Delta(z,z')$ is determined by the
curvature components of nonnegative null signature and their first
tangential covariant derivatives, evaluated along $\gamma$.
\item If $\Ric=0$ in the neighbourhood, the Bianchi identities yield a
representation of $\nabla_z^2\ln\Delta(W,W)$ which is affine in $\bb$,
its first tangential covariant derivatives and $\ab$. No derivative of
$\ab$ is needed. In the reduction of Theorem~\ref{thm:A2}, the contribution
of $\ab$ in the chosen frame vanishes if the shear vanishes along $\gamma$.
\end{enumerate}
\end{maintheorem}
\end{samepage}

Even when $W$ points across the cone, the first derivative requires no
transverse derivative of curvature. Table~\ref{tab:curvature-orders} summarises the
derivative counts for the Hessian in vacuum.
\par
\begin{table}[!ht]
\centering
\caption{Tangential curvature derivatives used to compute the Hessian
of $\ln\Delta$ in vacuum.}\label{tab:curvature-orders}
\begin{tabular}{@{}lcc@{}}
\toprule
Curvature component & Null signature & Highest order used \\
\midrule
$\alpha$ & $+2$ & 2 \\
$\beta$ & $+1$ & 2 \\
$\rho,\sigma$ & $0$ & 2 \\
$\bb$ & $-1$ & 1 \\
$\ab$ & $-2$ & 0 \\
\bottomrule
\end{tabular}
\end{table}
\noindent
The derivative count holds in every parallel null frame adapted
to the ray. The contribution attributed to $\ab$ depends on the
choice of $\Lb$, as the plane wave in Appendix~\ref{sec:frame-wave}
illustrates.

\subsubsection{Perturbations of Minkowski spacetime}

In Theorem~\ref{thm:main-amplitude} we varied the observation event
while keeping the metric fixed. We now vary the metric itself.
Suppose that we perturb Minkowski spacetime within a smooth family of
solutions of the vacuum Einstein equations. Which of the contributions
to the commutator in Theorem~\ref{thm:main-kernel} change to first order
in the perturbation?
\par
The null cones of Minkowski spacetime are shear-free. A vacuum
perturbation may produce shear at first order, but the shear enters
the Raychaudhuri equation quadratically. A bundle of rays can
therefore change shape to first order while its cross-sectional
area remains unchanged to that order. We show that the first
variation of the van Vleck determinant vanishes even off the cone.
This stronger cancellation is essential for the tail, since its
characteristic data involve $P_g U$ and hence derivatives of the
amplitude transverse to the cone.
\par
To compare the commutator with the Minkowski formula
\eqref{eq:kirchhoff}, we introduce normal coordinates centred at the
observation event. In these coordinates the light cone has the same
coordinate description as in Minkowski spacetime. The direct amplitude
$\Delta^{1/2}$ combines with the volume density $\Delta^{-1}$ to give
the weight $\Delta^{-1/2}$. The resulting decomposition is exact for
a general metric.

\begin{maintheorem}[Theorem~\ref{thm:vacuum}]\label{thm:main-vacuum}
Under the causal and normal-neighbourhood hypotheses of
Theorem~\ref{thm:vacuum}, the weighted commutator equals the flat formula
weighted by $\Delta^{-1/2}$ plus three correction terms involving,
respectively,
\[
 \Lb\Delta^{-1/2},\qquad X_v U+V\disp,\qquad
 X_v V+\big(\lambda(z)+\lambda(z')\big)V.
\]
For a smooth family of vacuum metrics through Minkowski spacetime,
assume that the Hadamard coefficients depend smoothly on the
parameter and the endpoints on the common region as in
Theorem~\ref{thm:vacuum}. Then the weight $\Delta^{-1/2}$ and each
of the three correction terms have zero first variation.
\end{maintheorem}

Thus, to first order in a vacuum perturbation of Minkowski spacetime,
the Minkowski formula \eqref{eq:kirchhoff} still gives the weighted
commutator, provided we compute the geometric quantities in that
formula using the perturbed metric in normal coordinates. On a fixed
common normal region the corrections due to focusing and the tail
are at least quadratic in the perturbation parameter. The commutator
itself can nevertheless have a nonzero first variation, since the
deformation tensor depends on the metric.
For a Minkowski Killing field or the scaling field, under a linearised
vacuum perturbation in transverse-traceless gauge the first-order kernel
reduces to a single $\delta'$ term (Proposition~\ref{prop:weak}).
\par
The first variation on a fixed region does not by itself give uniform
bounds as the length of the cone increases. The pointwise estimate in
Corollary~\ref{cor:vacuum} is conditional on additional bounds on the
deformation, focusing and tail terms. A uniform long-cone commutator
estimate remains open.

\subsection{Relation to prior work}

The question posed at the beginning of this article involves two ways
of varying a Green function. We may move the source and observer on a
fixed spacetime, or we may keep the two events fixed and vary the metric.
Pulling back the metric by the flow of $v$ relates the two variations.

\subsubsection{Variations of Green functions and approximate symmetries}

The closest comparison for the simultaneous motion of the source and
observer comes from Harte's work on extended bodies. In the self-force
problem a body generates a field which in turn affects its motion.
The two arguments of the Green function may then represent interacting
parts of the body. In taking a simultaneous Lie derivative in these
arguments, Harte computes the resulting variations of the world function
and the Hadamard coefficients \cite[Eqs.~(37), (51)--(53)]{Harte}.
\par
The displacement term can be identified explicitly in earlier work.
Harte \cite[Eqs.~(35), (38)]{HarteBrokenSymmetry} expresses the simultaneous
variation of the world function as a geodesic integral and relates
the variation of $\ln\Delta$ to the mixed endpoint derivatives of this
integral and the divergences of $v$ at the two endpoints. In our
normalisation the first identity reads
\[
 X_v\Gamma(z,z')=\int_0^1(\Lie_v g)_{\gamma(s)}
       (\dot\gamma(s),\dot\gamma(s))\,ds .
\]
On a null geodesic the trace part of $\Lie_v g$ drops out, leaving
precisely the coefficient $\disp$ of $U\delta'(\Gamma)$ in
Theorem~\ref{thm:main-kernel}. For perturbations of Minkowski spacetime,
Chu and Starkman \cite{ChuStarkman} give the corresponding line integral
of the metric perturbation along the unperturbed geodesic.
\par
The same integral appears in Strohmaier's description of the joint
dependence of Green kernels on the endpoints and on a smooth family of
metrics \cite[Eq.~(14) and Theorem~5]{Strohmaier}. With the same affine
parametrisation, the parameter covector in his wavefront relation
evaluates on $\pih$ to $\disp/2$. In the weighted commutator we also
compute the coefficients of $\delta(\Gamma)$ and $\theta(\Gamma)$.
\par
Harte's construction of generalised Killing fields \cite{HarteAS}
suggests taking the observation event as the base point for Jacobi
transport. His identities \cite[Eqs.~(A.3), (A.16)]{HarteAS} already
include the homothetic case. In Proposition~\ref{prop:anchored} we
combine these identities with integration by parts in the source
variable to determine the source weight for which the entire direct
contribution cancels at the base point.

\subsubsection{The van Vleck determinant and its derivatives}

Ottewill and Wardell \cite{OttewillWardell,OttewillWardellErratum}
derive transport equations for derivatives of the world function, the
van Vleck amplitude and the tail coefficient. We ask which components of curvature and which of
their derivatives suffice to compute the variation of the amplitude. In
particular, if the observation event moves across the light cone, can
one dispense with transverse derivatives of curvature?
\par
Theorem~\ref{thm:main-amplitude} gives an affirmative answer at first
order for an arbitrary smooth metric and at second order in vacuum.
At first order only components of nonnegative null signature and their
first tangential covariant derivatives are needed. At second order we
show how the incoming components enter and how the shear couples to
the term generated by $\ab$ along the ray.
\par
The choice of what to vary is important in comparing this result with
Clarkson's Hessian map \cite{Clarkson}. Clarkson varies the angular
separation of neighbouring light rays at the observer and computes
their separation to second order. Our Hessian measures the second
variation of the scalar $\ln\Delta$ as we displace one endpoint in an
arbitrary direction, including directions transverse to the cone.

\subsubsection{Perturbations of Minkowski spacetime}

Bird and Dixon \cite{BirdDixon} used a conformal transformation to
study scalar propagation in a slow-motion expansion. In the self-force
problem, Pfenning and Poisson \cite{PfenningPoisson} computed the Green
functions relating the field at a particle to its earlier history in a
weak gravitational field. The perturbative construction of Chu and
Starkman \cite{ChuStarkman} also addresses the propagation of radiation
over cosmological distances.
In their weak-field analysis, Thorne and Kovacs
\cite[p.~259]{ThorneKovacs} observed that the first-order scalar tail
originates only on rays that have passed through matter.
\par
The first variation of the van Vleck determinant about flat spacetime
is determined by the linearised Ricci tensor \cite{ChuStarkman,Visser}.
We use its vanishing in vacuum, both on and off the cone, to obtain
zero characteristic data for the linearised tail. In
Theorem~\ref{thm:main-vacuum} we show how these cancellations enter
the full weighted commutator, whose first variation still depends on
the variation of the deformation tensor.

\subsection{Main ideas of the proofs}

\noindent\emph{From commutators to metric variations.}
In Theorem~\ref{thm:main-kernel} we pull back the metric by the
flow of $v$ and keep both endpoints fixed. Conformal covariance
accounts for the trace part of $\Lie_vg$, leaving the variation
$\pih$. Stationarity of the energy with fixed endpoints
eliminates the variation of the connecting path. The metric
variation leaves the integral of $\pih$ along the original geodesic. The resulting displacement $\disp$
differentiates both distributions in the Hadamard formula,
\[
 \delta(\Gamma)\longmapsto\disp\,\delta'(\Gamma),\qquad
 \theta(\Gamma)\longmapsto\disp\,\delta(\Gamma).
\]
The second identity explains why moving the boundary of the tail
produces a contribution supported on the cone.
\par
\noindent\emph{Reduction of the curvature transport equations.}
To prove Theorem~\ref{thm:main-amplitude}, we use
$\Delta=\det(J(t)/t)^{-1}$ and introduce $H=tJ'J^{-1}$.
With $X=t\dot\gamma$, $D=\nabla_X$ and $R_X(Y)=R(Y,X)X$,
the Jacobi equation gives \cite{Visser,PoissonReview}
\[
 DH+H^2-H+R_X=0,\qquad D\ln\Delta=4-\tr H.
\]
Thus only the traces of the variations of $H$ are needed.
Along a null generator $H$ preserves the flag
$\operatorname{span}(L)\subset L^\perp\subset T_{\gamma(t)}M$.
Although its variation need not preserve this flag, the six blocks
on and below the block diagonal satisfy a closed system once the
corresponding source blocks are known (Figure~\ref{fig:flag}).
\par
At first order the differential Bianchi identity replaces the
transverse derivative of curvature in these blocks by tangential
derivatives. At second order products of first variations occur.
Two strictly block upper-triangular factors have a strictly block
upper-triangular product, so they cannot contribute together to
the retained blocks. This observation and the vacuum Bianchi
identities yield the affine dependence on incoming data.
\par
The two-dimensional screen enters twice. In vacuum the mixed
curvature block has zero symmetric trace-free part. Projecting
before commuting derivatives removes the apparent derivatives of
$\ab$. The symmetric product of two trace-free symmetric screen
matrices is scalar, which eliminates a further curvature product.
The remaining term involving $\ab$ forces a trace-free screen
block. Its effect is transported along the generator before being
paired with the shear in the trace equation.
\par
\noindent\emph{Recovery of the Minkowski formula.}
For Theorem~\ref{thm:main-vacuum} we use normal coordinates centred
at the observer. The squared interval is exactly quadratic, so the
flat calculation applies to the weighted source $\Delta^{-1/2}f$.
The first variation of $\ln\Delta$ at the flat metric is a weighted
integral of linearised Ricci curvature. Its vanishing in vacuum
also gives zero characteristic data for the linearised tail.

\par
\noindent\emph{Organisation of the article.}
In Section~\ref{sec:prelim} we introduce our geometric conventions and
recall the local Hadamard representation. Section~\ref{sec:flat} treats
the Minkowski case. In Section~\ref{sec:curved} we derive the geometric
representation of the commutator, and in Section~\ref{sec:vanvleck} we
study transverse derivatives of the van Vleck determinant.
Sections~\ref{sec:weak} and~\ref{sec:vacuum} treat weak vacuum fields
and the exact decomposition in normal coordinates, respectively.
In Section~\ref{sec:decay} we prove uniform estimates for focusing
and distortion in a linearised model on long null cones and discuss
the remaining open problems. Appendix~\ref{app:transport}
gives an estimate for the first endpoint derivative.
Appendix~\ref{app:examples} contains the local expansions and
plane-wave calculations, and Appendix~\ref{app:checks} collects
the analytic and numerical checks.

\section{Preliminaries}\label{sec:prelim}

We collect the geometric conventions and distributional identities used
throughout the article. Two points require particular care. In the kernel
of Theorem~\ref{thm:main-kernel} we must interpret the differentiated
delta distribution at the vertex of the cone. In the proof of
Theorem~\ref{thm:main-amplitude} we use the null geometry of the cone
to determine which entries of a matrix variation are needed to
compute its trace.

\subsection{Geometric conventions}

Throughout this article $(M,g)$ is a smooth, four-dimensional,
time-oriented, globally hyperbolic Lorentzian spacetime of signature
$(+,-,-,-)$. We denote by $\nabla$ the Levi-Civita connection of $g$
and write
\[
 \Box_g u=g^{ab}\nabla_a\nabla_b u,\qquad
 \dvg_g v=\nabla_a v^a,\qquad
 d\mu_g=\sqrt{|\det(g_{ab})|}\,d^4x
\]
for the wave operator on scalar functions, the divergence of a vector
field and the metric volume measure in local coordinates, respectively.
We omit the subscript $g$ when the metric is clear.
\par
Our convention for the curvature tensor is
\[
 R(A,B)C=\nabla_A\nabla_B C-\nabla_B\nabla_A C-\nabla_{[A,B]}C,
 \qquad R(A,B,C,D)=g(R(A,B)C,D).
\]
The Ricci tensor and scalar curvature are given by
\[
 \Ric(B,C)=\tr\big(A\mapsto R(A,B)C\big),\qquad R_g=\tr_g\Ric.
\]
With this convention a Jacobi field $J$ along an affinely parametrised
geodesic $\gamma$ satisfies
\[
 D_t^2J+R(J,\dot\gamma)\dot\gamma=0,\qquad D_t=\nabla_{\dot\gamma}.
\]
Let $z'$ and $z$ lie in a convex normal neighbourhood and let
$\gamma\colon[0,1]\to M$ be the unique affinely parametrised geodesic
in this neighbourhood from $z'$ to $z$. Since $g(\dot\gamma,\dot\gamma)$
is constant along $\gamma$, twice Synge's world function is given by
\[
 \Gamma(z,z')=g_{z'}(\dot\gamma(0),\dot\gamma(0))
             =\int_0^1g(\dot\gamma,\dot\gamma)\,ds .
\]
If the endpoints vary with velocities $W'$ and $W$, respectively,
the first variation of the energy gives
\[
 d\Gamma(W,W')=2g_z(\dot\gamma(1),W)-2g_{z'}(\dot\gamma(0),W').
\]
Indeed, for the variation field $J$ the integrand varies by
$2g(D_sJ,\dot\gamma)$. Integration by parts leaves only the endpoint
terms since $D_s\dot\gamma=0$. Thus
\begin{equation}\label{eq:interval-gradients}
 \nabla_z\Gamma=2\dot\gamma(1),\qquad
 \nabla_{z'}\Gamma=-2\dot\gamma(0).
\end{equation}
The interval $\Gamma$ is positive for timelike separation, negative for spacelike
separation and zero on the local null cone. In Minkowski spacetime we
write $q(w)=\eta(w,w)$, so that
$\Gamma(z,z')=q(z-z')=(t-t')^2-|x-x'|^2$.
The van Vleck--Morette determinant $\Delta(z,z')$ is the reciprocal
volume Jacobian of $\exp_{z'}$ at $\exp_{z'}^{-1}(z)$. In particular,
$\Delta(z',z')=1$.

\subsection{The forward fundamental solution}

On a causally convex normal neighbourhood where the local Hadamard
representation holds, the forward kernel of $\Pc_g=\Box_g-\tfrac16 R_g$
relative to $d\mu_g(z')$ is
\begin{equation}\label{eq:hadamard}
 G(z,z')=\frac1{2\pi}\big[U\delta_+(\Gamma)+V\theta_+(\Gamma)\big],
 \qquad U=\Delta^{1/2}.
\end{equation}
Here $V$ is smooth and $\theta_+(\Gamma)$ is the characteristic function
of the chronological future of $z'$ up to a set of measure zero. We take
$\theta(0)=\tfrac12$ and omit the subscript $+$ when the forward branch
is understood.
\par
By \eqref{eq:interval-gradients}, $d_z\Gamma\ne0$ away from the vertex of the cone. We can therefore
pull back $\delta$ and $\delta'$ by $\Gamma$ near the future sheet
and extend the resulting distributions by zero off that sheet. The
prime denotes differentiation in the scalar argument before pullback.
At the vertex $d_z\Gamma=0$, so this argument no longer applies.
The cone measure $\delta_+(\Gamma)$ is locally finite there. For the
differentiated distribution we use the vanishing of its coefficient.
Indeed, in normal coordinates $z=\exp_{z'}Y$ the integral defining
$\disp$ contains two factors of the geodesic velocity, so
$U\disp=O(|Y|^2)$ for any fixed Euclidean norm in these coordinates.

\begin{lemma}[Extension across the vertex]\label{lem:vertex}
Let $A(z,z')$ be smooth and vanish to second order along the diagonal,
that is, $A(z',z')=0$ and $d_z A(z',z')=0$. Write $z=\exp_{z'}Y$
in normal coordinates associated with a local orthonormal frame.
For any $\psi\in C_c^\infty(\mathbb R^4)$ equal to one near the origin,
the limit
\[
 \lim_{r\downarrow0}\big(1-\psi(Y/r)\big)A\delta'_+(\Gamma)
\]
exists in the sense of distributions and is independent of both
$\psi$ and the choice of frame.
We denote this extension by $A\delta'_+(\Gamma)$.
\end{lemma}

\begin{proof}
Choose an orthonormal frame at $z'$ so that $\Gamma=q(Y)$.
On an annulus of radius $r$ set $Y=ry$. The factor $r^4$ from the
coordinate volume cancels the factor $r^{-4}$ from
$\delta'_+(r^2q(y))$. On the resulting fixed annulus the cone is
smooth, so the action of $\delta'_+(q)$ is bounded by a constant
times the $C^1$ norm of the test function. The rescaled coefficient
$A(\exp_{z'}(ry),z')$ and its first derivatives in $y$ are $O(r^2)$.
The rescaled test function and volume density have bounded $C^1$
norms. These estimates are uniform for $z'$ in a compact coordinate
patch with a smoothly chosen frame.
\par
Denote the cut-off distribution by $T_r$. The difference of the
cut-offs at radii $r$ and $r/2$ is supported on such an annulus and
has bounded $C^1$ norm after rescaling. For test functions $\varphi$
supported in a fixed compact subset of the patch we therefore have
\[
 |\langle T_r-T_{r/2},\varphi\rangle|
 \leq Cr^2\|\varphi\|_{C^1}.
\]
Summing at radii $2^{-j}r$ bounds the sum of the absolute differences
by $\tfrac43Cr^2\|\varphi\|_{C^1}$. The same estimate compares two
comparable radii or two different cut-offs. A change of orthonormal
frame acts on $Y$ by a linear map depending smoothly on $z'$. On
compact sets this map and its inverse are uniformly bounded, so the
difference of the two cut-offs again satisfies the same annular estimate.
This proves the assertion.
\end{proof}

\begin{corollary}\label{cor:vertex-delta}
With the convention of Lemma~\ref{lem:vertex},
\[
 \Gamma\delta'_+(\Gamma)=-\delta_+(\Gamma)
\]
holds across the vertex.
\end{corollary}

\begin{proof}
Away from the vertex this follows by pulling back $x\delta'(x)=-\delta(x)$.
Multiply both sides by $1-\psi(Y/r)$ and let $r\downarrow0$.
The left-hand side converges by Lemma~\ref{lem:vertex} since $\Gamma$
vanishes quadratically. The cone measure on the right is locally finite
and assigns zero mass to the vertex.
\end{proof}

\begin{remark}[Normalisation]
Poisson, Pound and Vega \cite[Eqs.~(14.3)--(14.4)]{PoissonReview}
use the opposite metric signature, so $\sigma_{\rm PPV}=-\Gamma/2$.
Consequently
\[
 \delta(\sigma_{\rm PPV})=2\delta(\Gamma),\qquad
 \theta(-\sigma_{\rm PPV})=\theta(\Gamma).
\]
For the conformal coupling $\xi=1/6$, their wave operator is
$-\Pc_g$ and their Green function has source $-4\pi$ times the
invariant Dirac distribution. Thus
\[
 G=\frac{G_{\rm PPV}}{4\pi}
 =\frac1{4\pi}\big[2U_{\rm PPV}\delta_+(\Gamma)
                 +V_{\rm PPV}\theta_+(\Gamma)\big].
\]
Comparison with \eqref{eq:hadamard} gives $U=U_{\rm PPV}$ and
$V=V_{\rm PPV}/2$.
\end{remark}

In Minkowski spacetime $U=1$ and $V=0$. Writing
$z'=(t-\tau,x-\rho\omega)$ and integrating $\delta(\tau^2-\rho^2)$
at the positive root gives the factor $1/(2\rho)$. Thus, with
$L=(1,\omega)$, we recover the Kirchhoff formula
\[
 Gf(z)=\frac1{4\pi}\int_{S^2}\int_0^\infty f(z-\rho L)\,\rho\,d\rho\,d\omega .
\]
We use the convention of Lemma~\ref{lem:vertex} for the differentiated
cone distribution in these coordinates as well.

\subsection{Deformation tensors and conformal Killing fields}

For a smooth vector field $v$ we write
\[
 \pi_{ab}=(\Lie_v g)_{ab}=\nabla_a v_b+\nabla_b v_a,\qquad
 \lambda=\tfrac14\dvg_g v,\qquad
 \pih_{ab}=\pi_{ab}-2\lambda g_{ab}.
\]
Since $\tr_g\pi=2\dvg_g v$, the tensor $\pih$ is trace-free.
The field $v$ is Killing if and only if $\pi=0$, and conformal Killing
if and only if $\pih=0$.
\par
Along an affinely parametrised null geodesic $\gamma$ the trace part
of $\pi$ drops out. The geodesic equation gives
\[
 \pih(\dot\gamma,\dot\gamma)=2g(\nabla_{\dot\gamma}v,\dot\gamma)
 =2\frac{d}{ds}g(v,\dot\gamma).
\]
Integrating along the ray from $z'$ to $z$ and using
\eqref{eq:interval-gradients}, we obtain
\[
 \disp(z,z')=2g_z(v(z),\dot\gamma(1))
             -2g_{z'}(v(z'),\dot\gamma(0))=X_v\Gamma(z,z').
\]
In particular, $g(v,\dot\gamma)$ is conserved along every affinely
parametrised null geodesic when $v$ is conformal Killing.

\subsection{Null frames and curvature components}

Along an affinely parametrised null geodesic $\gamma$ choose a frame $(L,e_1,e_2,\Lb)$ parallel transported along $\gamma$, with $L$ a constant multiple of $\dot\gamma$
and Gram matrix
\[
 (g_{ij})=\begin{pmatrix}
 0&0&0&2\\
 0&-1&0&0\\
 0&0&-1&0\\
 2&0&0&0
 \end{pmatrix}.
\]
Equivalently, the inverse metric is
\[
 g^{-1}=\tfrac12(L\otimes\Lb+\Lb\otimes L)
           -\sum_{a=1}^2 e_a\otimes e_a .
\]
The coefficient of either null vector in the expansion of $W$ is
obtained by pairing $W$ with the other null vector,
\[
 W=W^+L+W^-\Lb+\sum_{a=1}^2 W^a e_a,\qquad
 W^+=\tfrac12g(W,\Lb),\quad W^-=\tfrac12g(W,L),\quad
 W^a=-g(W,e_a).
\]
At a smooth point of the cone, $d_z\Gamma$ is a nonzero multiple of
$g(L,\cdot)$. Thus $L^\perp$ is the tangent space to the cone, and
$W$ is tangent precisely when $W^-=0$. The vectors $e_1,e_2$ span
the screen, a complement of the generator in $L^\perp$. On the screen
we use the positive-definite inner product induced by $-g$.
\par
For a component of $\nabla^mR$ we define its \emph{null signature}
to be the number of occurrences of $L$ minus the number of occurrences
of $\Lb$ in the four curvature slots. We record the derivative slots
separately. A derivative is tangential if all its derivative slots lie
in $L^\perp$. We evaluate the covariant derivative of the tensor
before taking its components in the parallel frame.
\par
In vacuum $R$ coincides with the Weyl tensor. Orient the screen by
the ordered pair $(e_1,e_2)$. Table~\ref{tab:null-frame} fixes our
normalisations. Reversing the screen orientation changes the sign of
$\sigma$. Here $\rho$ and $\sigma$ denote curvature scalars.
\begin{table}[!ht]
\centering
\caption{Null components of the Weyl tensor in four dimensions.
The last column counts independent real components.}\label{tab:null-frame}
\begin{tabular}{@{}llcc@{}}
\toprule
Component & Definition & Signature & Number \\
\midrule
$\alpha_{ab}$ & $R(L,e_a,L,e_b)$ & $+2$ & 2\\
$\beta_a$ & $\tfrac12 R(\Lb,L,L,e_a)$ & $+1$ & 2\\
$\rho$ & $\tfrac14 R(\Lb,L,\Lb,L)$ & $0$ & 1\\
$\sigma$ & $\tfrac12 R(e_1,e_2,L,\Lb)$ & $0$ & 1\\
$\bb_a$ & $\tfrac12 R(L,\Lb,\Lb,e_a)$ & $-1$ & 2\\
$\ab_{ab}$ & $R(\Lb,e_a,\Lb,e_b)$ & $-2$ & 2\\
\bottomrule
\end{tabular}
\end{table}
\par
The extreme components are symmetric by the interchange symmetry of
the curvature pairs. To see that they are trace-free, contract the
first and last slots using the inverse metric above. Antisymmetry
eliminates the null terms, giving
\[
 \Ric(L,L)=-\sum_{a=1}^2 R(e_a,L,L,e_a)
           =\sum_{a=1}^2\alpha_{aa}=0.
\]
The same argument with $\Lb$ gives $\tr\ab=0$.
\par
We call a component \emph{incoming} if its signature is negative and
\emph{outgoing} otherwise. This terminology refers to the algebraic
classification in the chosen frame. A nonzero component with at least
one $L$ in a curvature slot has signature at least $-1$, since three
occurrences of $\Lb$ would force two into an antisymmetric pair.

\subsection{The null flag and the associated matrix decomposition}

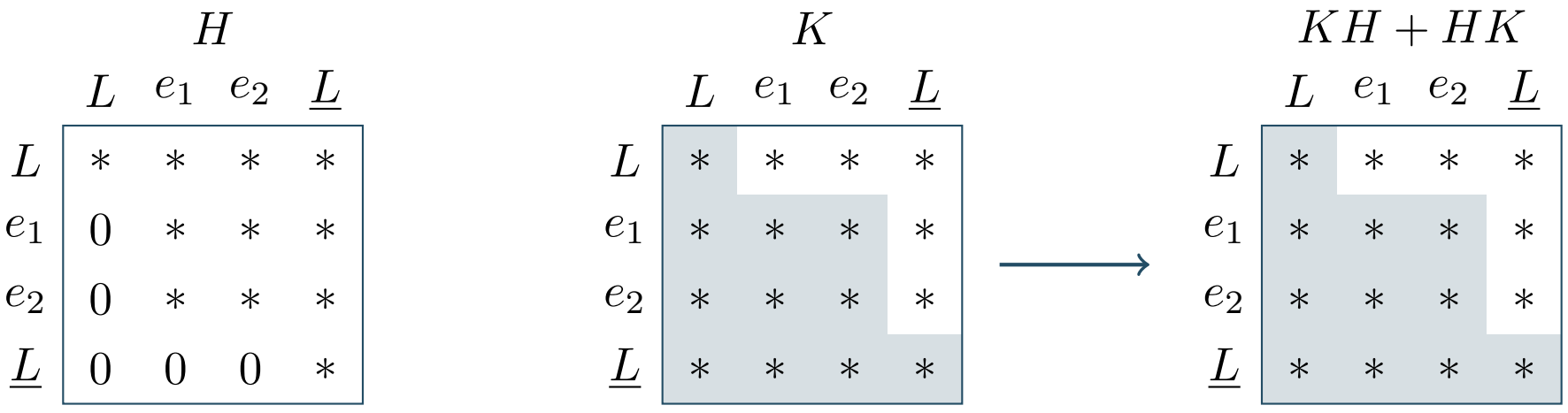
\begin{figure}[htbp]
\centering
\begin{tikzpicture}[x=.56cm,y=.52cm,font=\small]
\foreach \off/\lab in {0/H,8/K,16/{KH+HK}}{
\begin{scope}[xshift=\off*.56cm]
\node at (1.5,1.9) {$\lab$};
\foreach \j/\v in {0/L,1/e_1,2/e_2,3/\Lb}{
\node at (-1,-\j) {$\v$}; \node at (\j,1) {$\v$};
\foreach \i in {0,...,3}{
\pgfmathtruncatemacro{\keep}{(\j>=\i)||(\j==1&&\i==2)}
\pgfmathtruncatemacro{\zero}{(\j>\i)&&((\j!=2)||(\i!=1))}
\ifnum\off>0\ifnum\keep=1\fill[rayblue!18] (\i-.5,-\j-.5) rectangle (\i+.5,-\j+.5);\fi\fi
\node at (\i,-\j) {\ifnum\off=0\ifnum\zero=1 $0$\else $*$\fi\else $*$\fi};
}}
\draw[rayblue] (-.5,.5) rectangle (3.5,-3.5);
\end{scope}}
\draw[->,rayblue,thick] (12,-1.5)--(14,-1.5);
\end{tikzpicture}
\caption{The null flag in the ordered basis $L,e_1,e_2,\Lb$. Rows are output components. The zeros of $H$ follow from flag preservation. The shaded blocks of $KH+HK$ depend only on the shaded blocks of $K$, including the full screen block.}\label{fig:flag}
\end{figure}

Since $L$ is null, the line it spans lies in its own orthogonal
complement. We thus have a nested sequence of subspaces, the
\emph{null flag},
\[
 \operatorname{span}(L)\subset L^\perp\subset T_{\gamma(t)}M.
\]
In the proof of Theorem~\ref{thm:main-amplitude} the radial endomorphism
$H$ preserves this flag. Its variation $K$ need not do so. To compute
$\tr K$ we retain the six blocks indicated in Figure~\ref{fig:flag}.
\par
Assign level $1$ to $L$, level $2$ to both screen vectors and level
$3$ to $\Lb$. Writing $b_i$ for the frame vectors, let $E_{ji}$
denote the coefficient of $b_j$ in $E(b_i)$. We call this entry
$i\to j$ \emph{upward} if the output level is at least the input
level and \emph{downward} otherwise. Thus the word \emph{upward}
refers to the level. With output indices labelling rows, the upward
entries lie on or below the block diagonal and include the entire
$2\times2$ screen block.
\par
An endomorphism preserves the flag precisely when its matrix is block
upper-triangular. The following lemma explains why we can discard the
strictly upper blocks of a variation when computing its trace from the
transport equations.

\begin{lemma}[Closure of the upward blocks]\label{lem:closure}
Suppose $H$ preserves the null flag. The upward entries of $KH$ and
$HK$ depend only on the upward entries of $K$. The same holds for
$KH+HK$ and $[K,H]$. In particular the retained blocks determine the
traces of these products.
\end{lemma}

\begin{proof}
Fix an upward entry $i\to j$. In $(KH)_{ji}=\sum_k K_{jk}H_{ki}$
each nonzero summand satisfies
\[
 \mathrm{level}(k)\leq\mathrm{level}(i)\leq\mathrm{level}(j),
\]
so $K_{jk}$ is upward. Similarly, in $(HK)_{ji}=\sum_k H_{jk}K_{ki}$
each nonzero summand satisfies
\[
 \mathrm{level}(i)\leq\mathrm{level}(j)\leq\mathrm{level}(k),
\]
so $K_{ki}$ is upward. The assertions for the sum and commutator
follow by linearity, and all diagonal entries are retained.
\end{proof}

\section{Minkowski space: an exact commutator formula}\label{sec:flat}

We begin with Minkowski spacetime, where the forward fundamental
solution is supported entirely on the light cone. We express the
weighted commutator $C_v$ in terms of two integrals along null
segments. The first describes the displacement of the cone. The
second admits an interpretation in terms of the first variation of
the direct amplitude.
\par
To see how these two effects enter the received signal, we derive
a Kirchhoff representation of $C_v f$. We find that only the integral
of $\pih(L,L)$ along the generator with tangent $L$ multiplies the
transverse derivative of the source. This observation leads to a
pointwise estimate for the commutator. We shall use the same
representation in normal coordinates in Section~\ref{sec:vacuum}.

\subsection{The distributional kernel of the commutator}

Let $v$ be a smooth vector field on $\mathbb R^{1+3}$ and
$f\in C_c^\infty(\mathbb R^{1+3})$. Recall that
\[
 C_v=(Z+\lambda)G-G(Z+3\lambda),\qquad
 Z=v^a\partial_a,\qquad \lambda=\tfrac14\dvg_\eta v .
\]
Since the forward propagator commutes with translations, it acts by spacetime convolution with
\[
 K_\eta(w)=\frac1{2\pi}\delta_+(q(w)),\qquad q(w)=\eta(w,w).
\]
Write $w=z-z'$ and $\gamma(s)=z'+sw$ for $0\leq s\leq1$.
Recall that the displacement of the light cone is given by
\[
 \disp(z,z')=\int_0^1\pih_{\gamma(s)}(w,w)\,ds .
\]
The values of $\disp$ on the cone alone do not determine the
distribution $\disp\,\delta'_+(q)$. Indeed, replacing $\disp$ by
$\disp+qA$ for a smooth function $A$ leaves these values unchanged
but adds $-A\delta_+(q)$ to the distribution. We therefore use the
same segment integral to define $\disp$ off the cone.
\par
A second quantity arises from the conformal weights. It is the error
in the trapezoidal rule for the integral of $\lambda$ along the segment,
with the convention
\[
 \defect(z,z')=\int_0^1\lambda(\gamma(s))\,ds
       -\tfrac12\big(\lambda(z)+\lambda(z')\big).
\]
Writing $F(s)=\lambda(\gamma(s))$ and integrating by parts twice gives
\[
 \int_0^1s(1-s)F''(s)\,ds=F(0)+F(1)-2\int_0^1F(s)\,ds .
\]
Thus, with $\partial_w=w^a\partial_a$ acting in the fixed direction $w$,
\[
 \defect(z,z')=-\tfrac12\int_0^1s(1-s)\,
                  \partial_w^2\lambda(\gamma(s))\,ds .
\]

In particular, $\defect$ vanishes whenever $\lambda$ is affine along
the connecting segment.

\begin{proposition}[The kernel of the weighted commutator]\label{prop:flat}
For every smooth $v$ and $f\in C_c^\infty(\mathbb R^{1+3})$,
\[
 C_v f(z)=\frac1{2\pi}\int_{\mathbb R^{1+3}}\!\!
 \Big[\disp(z,z')\,\delta'_+(q(w))-2\defect(z,z')\,\delta_+(q(w))\Big]f(z')\,dz' .
\]
\end{proposition}

\begin{proof}
Let $X_v=v(z)\cdot\nabla_z+v(z')\cdot\nabla_{z'}$ and put
$\Lambda=\int_0^1\lambda(\gamma(s))\,ds$. By the fundamental theorem
of calculus and the decomposition $\pi=\pih+2\lambda\eta$,
\[
 X_v q=2\eta(w,v(z)-v(z'))=\int_0^1\pi_{\gamma(s)}(w,w)\,ds
       =\disp+2q\Lambda .
\]
Differentiating the forward kernel and using
$q\delta'_+(q)=-\delta_+(q)$ from Corollary~\ref{cor:vertex-delta}
therefore gives
\[
 2\pi X_v G=\disp\,\delta'_+(q)-2\Lambda\,\delta_+(q).
\]
To justify differentiation at the vertex, insert the cut-off of
Lemma~\ref{lem:vertex}. Its derivative in $w$ is $O(r^{-1})$ on the
annulus of radius $r$, while $X_v w=v(z)-v(z')=O(r)$. The cone
measure of this annulus is $O(r^2)$, so the term in which $X_v$
differentiates the cut-off tends to zero.
\par
It remains to account for the weights. Integration by parts in the
source variable gives
\[
 -G(Zf)(z)=\int_{\mathbb R^{1+3}}\!
 \big[v(z')\cdot\nabla_{z'}G(z,z')+4\lambda(z')G(z,z')\big]f(z')\,dz',
\]
since $\dvg v=4\lambda$. Thus the kernel of
$C_v=(Z+\lambda)G-G(Z+3\lambda)$ is
\[
 C_v(z,z')=X_vG(z,z')+\big(\lambda(z)+\lambda(z')\big)G(z,z').
\]
The coefficient of $\delta_+(q)$ in $2\pi C_v$ is therefore
$-2\Lambda+\lambda(z)+\lambda(z')=-2\defect$.
\end{proof}

\subsection{Dependence on the trace-free deformation tensor}

The displacement $\disp$ in Proposition~\ref{prop:flat} is given
directly in terms of $\pih$, whereas the trapezoidal error
$\defect$ involves the trace through $\lambda$. To recover the
second derivatives of $\lambda$ from $\pih$ we use the linearised
Ricci tensor at the Minkowski metric, denoted by $\delta\!\Ric$.

\begin{lemma}[Recovery of the Hessian of the conformal factor]\label{lem:lambda}
For every smooth vector field $v$ and every constant null vector $L$,
\[
\begin{aligned}
 \delta\!\Ric_{ac}[\pih]&=2\partial_a\partial_c\lambda+\eta_{ac}\Box\lambda,\\
 \partial_L^2\lambda&=\tfrac12\partial_L(\dvg\pih)(L)-\tfrac14\Box\pih(L,L).
\end{aligned}
\]
Here $(\dvg h)_c=\partial^a h_{ac}$.
\end{lemma}

\begin{proof}
By naturality, $\delta\!\Ric[\Lie_v\eta]=\Lie_v\Ric(\eta)=0$.
Since $\Lie_v\eta=\pih+2\lambda\eta$, it follows that
$\delta\!\Ric[\pih]=-\delta\!\Ric[2\lambda\eta]$. The flat
linearisation formula is
\[
 2\delta\!\Ric_{ac}[h]=\partial_a(\dvg h)_c+\partial_c(\dvg h)_a
 -\Box h_{ac}-\partial_a\partial_c\tr_\eta h.
\]
Substituting $h=2\lambda\eta$ gives the first identity. For $h=\pih$
the trace term vanishes. Contracting with $L^aL^c$ and using
$\eta(L,L)=0$ gives the second identity.
\end{proof}

For a conformal Killing field $\pih=0$. Tracing the first identity
gives $6\Box\lambda=0$ and hence $\partial_a\partial_c\lambda=0$.
Thus $\lambda$ is affine and both coefficients in
Proposition~\ref{prop:flat} vanish.
\par
On a null segment, evaluating the first identity on two copies of
the tangent $w$ gives $\delta\!\Ric[\pih](w,w)=2\partial_w^2\lambda$.
Substituting in the trapezoidal error formula and using the Jacobi
field calculation in Remark~\ref{rem:flat}, we obtain
\begin{equation}\label{eq:flat-focusing-ray}
 -2\defect(z,z')=\frac12\int_0^1s(1-s)\,
 \delta\!\Ric[\pih]_{\gamma(s)}(w,w)\,ds=U_*[\pih](z,z').
\end{equation}
Thus the coefficient of $\delta_+(q)$ in $2\pi C_v$ admits three
descriptions. It is $-2$ times the error in the trapezoidal rule for
$\lambda$, a weighted light ray transform of the linearised Ricci
tensor and the first variation of the direct amplitude. The weight
$s(1-s)$ vanishes at both endpoints and is largest at the midpoint.
\par
How can the direct amplitude vary when $U=1$ in Minkowski spacetime?
Moving the endpoints while keeping the metric fixed gives $X_vU=0$.
In \eqref{eq:flat-focusing-ray} we instead hold the endpoints fixed
and vary the metric in the direction $\pih$. The resulting change in
focusing is determined by a scalar integral along a single null ray.
In Section~\ref{sec:vanvleck} we examine how background curvature
modifies this description.

\subsection{A Kirchhoff representation of the commutator}

We now determine which part of the deformation multiplies the
transverse derivative of the source. Fix $z=(t,x)$ and, for
$\omega\in S^2$, put $L=(1,\omega)$ and $\Lb=(1,-\omega)$. On the
past cone write $z'=z-\rho L$ and introduce the Kirchhoff measure
\[
 d\nu_z=\frac{\rho}{4\pi}\,d\rho\,d\omega,\qquad
 Gf(z)=\int_{S^2}\int_0^\infty f(z-\rho L)\,d\nu_z .
\]
When we evaluate the term containing $\delta'_+(q)$, the transverse
derivative may fall on the source, the displacement or the polar
Jacobian. To keep track of these contributions and the variation of
the direct amplitude, we introduce the following averages along
$\gamma(s)=z-(1-s)\rho L$,
\[
\begin{aligned}
 \bar p&=\int_0^1\pih(L,L)\,ds,&
 \bar m&=\int_0^1\pih(L,\Lb)\,ds,\\
 \bar n&=\int_0^1(1-s)(\partial_{\Lb}\pih)(L,L)\,ds,&
 \bar d&=\int_0^1s(1-s)\,\partial_L^2\lambda\,ds .
\end{aligned}
\]
All integrands are evaluated at $\gamma(s)$ with the directions $L$
and $\Lb$ held fixed. In particular, $\disp=\rho^2\bar p$ and
$\defect=-\rho^2\bar d/2$.

\begin{proposition}[Kirchhoff representation of the weighted commutator]\label{prop:kirchhoff}
For $v$ smooth and $f\in C_c^\infty(\mathbb R^{1+3})$,
\[
 C_v f(z)=\int_{S^2}\int_0^\infty
 \big[\mathcal A_v f(z-\rho L)+\mathcal B_v\,\Lb f(z-\rho L)\big]\,d\nu_z ,
\]
where $\Lb f$ denotes the directional derivative in the source variable and
\[
 \mathcal A_v=\tfrac12(\bar p-\bar m)+\tfrac{\rho}{4}\bar n+\rho^2\bar d,
 \qquad
 \mathcal B_v=\tfrac{\rho}{4}\bar p
             =\frac{\disp(z,z-\rho L)}{4\rho}\quad(\rho>0).
\]
Equivalently, with $f$ and $\Lb f$ evaluated at $z-\rho L$,
\begin{equation}\label{eq:kirchhoff}
 C_v f(z)=\frac1{8\pi}\int_{S^2}\!\int_0^\infty
 \Big[\rho(\bar p-\bar m)f+\frac{\rho^2}{2}
 \big(\bar n f+\bar p\,\Lb f\big)+2\rho^3\bar d f\Big]\,d\rho\,d\omega .
\end{equation}
\end{proposition}

\begin{proof}
We use null coordinates to separate differentiation across the cone
from integration along its generators. Write $w=aL+b\Lb$, so that
$t-t'=a+b$ and $x-x'=(a-b)\omega$, with $a-b>0$. Then
\[
 q(w)=4ab,\qquad dz'=2(a-b)^2\,da\,db\,d\omega .
\]
The past cone away from the vertex is given by $a=\rho>0$ and $b=0$.
For fixed $a>0$ we have
\[
 \delta(4ab)=\frac{\delta(b)}{4a},\qquad
 \delta'(4ab)=\frac{\delta'(b)}{(4a)^2}.
\]
The differentiated delta in Proposition~\ref{prop:flat} therefore
takes the negative $b$-derivative of the product of the polar factor,
the displacement and the source at $b=0$.
\par
To compute the derivative of the displacement, write
\[
 \disp(z,z-w)=\int_0^1\pih_{z-(1-s)w}(w,w)\,ds .
\]
Differentiating the two copies of $w$ gives $2a\bar m$, while
differentiating the evaluation point contributes $-a^2\bar n$.
Since $\partial_b f(z-w)=-\Lb f(z-w)$, the full contribution at
fixed $a$ and $\omega$ is
\[
 -\left.\frac{\partial_b\big((a-b)^2\disp f\big)}{16\pi a^2}\right|_{b=0}
 =\frac1{16\pi}\big[2a\bar p f-(2a\bar m-a^2\bar n)f
                         +a^2\bar p\,\Lb f\big].
\]
The first term comes from differentiating the polar factor. The
undifferentiated delta contributes $-2\defect f\,d\nu_z
=\rho^2\bar d f\,d\nu_z$. Setting $a=\rho$ and collecting terms
gives \eqref{eq:kirchhoff}. All terms are locally integrable at
$\rho=0$, and Lemma~\ref{lem:vertex} justifies removal of the
vertex cut-off.
\end{proof}

The coefficient $\mathcal A_v$ contains contributions from the
variation of the direct amplitude and from differentiating the
displacement and the polar Jacobian. On the other hand, the
coefficient of $\Lb f$ is determined entirely by the displacement
of the cone. By the endpoint formula in Section~\ref{sec:flat-example},
\[
 \mathcal B_v(z,\rho,\omega)
 =\frac{\disp(z,z-\rho L)}{4\rho}
 =\frac14\int_0^\rho \pih_{z-rL}(L,L)\,dr
 =\frac12\eta\big(v(z)-v(z-\rho L),L\big).
\]
Thus only the pairing of the relative velocity of the source and
observer with the null tangent $L$ enters the coefficient of $\Lb f$.
No derivatives of $\pih$ occur in this coefficient.

\subsection{A pointwise estimate}

The different decay assumptions below reflect the powers of $\rho$
in Proposition~\ref{prop:kirchhoff}. In $\mathcal A_v$ the weights in
$\bar n$ and $\bar d$ help compensate for the factors $\rho$ and
$\rho^2$, respectively. In $\mathcal B_v$ we integrate $\pih(L,L)$
along the ray without a weight. Decay at the rate $(1+t')^{-1}$
therefore leads to a logarithm.

\begin{corollary}[A pointwise estimate for the weighted commutator]\label{cor:flatbound}
Let $z=(t,x)$ with $t\geq0$ and let $f\in C_c^\infty(\mathbb R^{1+3})$
be supported in $\{t'\geq0\}$. On the truncated past cone
$z'=z-\rho L$, $0\leq\rho\leq t$, assume that, with $t'=t-\rho$,
\[
\begin{aligned}
 |\pih(L,L)|,\ |\pih(L,\Lb)|&\leq\varepsilon(1+t')^{-1},\\
 |(\partial_{\Lb}\pih)(L,L)|&\leq\varepsilon(1+t')^{-2},\\
 |\partial_L^2\lambda|&\leq\varepsilon(1+t')^{-3}.
\end{aligned}
\]
Then
\[
 |C_v f(z)|\leq\varepsilon\left(\tfrac94 G|f|(z)
            +\tfrac14\ln(1+t)\,G|\Lb f|(z)\right).
\]
Here $G|\Lb f|$ denotes the Kirchhoff integral with the absolute
directional derivative evaluated separately on each generator.
\end{corollary}

\begin{proof}
Only $0\leq\rho\leq t$ contributes. Put $\tau=1+t$ and set
$r=(1-s)\rho$ in the segment integrals. Then $\tau-\rho\geq1$,
$|\bar p-\bar m|\leq2\varepsilon$ and
\begin{align*}
 \rho|\bar n|&\leq\varepsilon\int_0^\rho
      \frac{r}{\rho}\frac{dr}{(\tau-r)^2}\leq\varepsilon,\\
 \rho^2|\bar d|&\leq\varepsilon\int_0^\rho
      \frac{r}{\rho}\frac{\rho-r}{(\tau-r)^3}\,dr\leq\varepsilon .
\end{align*}
Indeed, $r/\rho\leq1$, $\rho-r\leq\tau-r$ and
$\int_0^\rho(\tau-r)^{-2}\,dr\leq1$. It follows that
\[
 |\mathcal A_v|\leq\varepsilon+\tfrac14\varepsilon+\varepsilon
                  =\tfrac94\varepsilon,\qquad
 |\mathcal B_v|\leq\frac{\varepsilon}{4}\int_0^\rho\frac{dr}{\tau-r}
 =\frac{\varepsilon}{4}\ln\frac{1+t}{1+t-\rho}.
\]
Since $1+t-\rho\geq1$, integration against $d\nu_z$ gives the result.
\end{proof}

The coefficient of the undifferentiated source is bounded by
$9\varepsilon/4$ independently of the length of the cone. Only the
coefficient of the transverse derivative incurs a logarithmic loss.
This loss arises entirely from the accumulation of $\pih(L,L)$
along the generator. It therefore suffices to improve the decay of
this one component to obtain a uniform bound.

\begin{remark}[Faster decay along the generators]
If we strengthen the bound on $|\pih(L,L)|$ to
$\varepsilon(1+t')^{-1-\delta}$ for some $\delta>0$, keeping the
other hypotheses of Corollary~\ref{cor:flatbound}, then
\[
 |\mathcal B_v|\leq\frac{\varepsilon}{4}
       \int_{t-\rho}^{t}(1+s)^{-1-\delta}\,ds
       \leq\frac{\varepsilon}{4\delta}.
\]
Thus the coefficients in the estimate are uniform in the length of
the cone,
\[
 |C_v f(z)|\leq\varepsilon\left(\tfrac94 G|f|(z)
                       +\frac1{4\delta}G|\Lb f|(z)\right).
\]
\end{remark}

\begin{remark}[Sharpness of the logarithmic loss]\label{rem:flat-sharp}
Consider the vector field
\[
 v=a(t)\partial_t,\qquad a(t)=\tfrac{\varepsilon}{2}\ln(1+t)
 \quad(t\geq0),
\]
extended smoothly to negative times. Then $\lambda=a'/4$ and
$\pih=2a'\,dt\otimes dt-\tfrac12a'\eta$. At time $t'\geq0$ we have
\[
\begin{aligned}
 \pih(L,L)&=\frac{\varepsilon}{1+t'},&
 \pih(L,\Lb)&=\frac{\varepsilon}{2(1+t')},\\
 (\partial_{\Lb}\pih)(L,L)&=-\frac{\varepsilon}{(1+t')^2},&
 \partial_L^2\lambda&=\frac{\varepsilon}{4(1+t')^3}.
\end{aligned}
\]
All the hypotheses on $v$ in Corollary~\ref{cor:flatbound} hold and
\[
 \mathcal B_v(z,\rho,\omega)
 =\frac{\varepsilon}{4}\ln\frac{1+t}{1+t-\rho}.
\]
In particular, the bound on $\mathcal B_v$ is attained at $\rho=t$.
\par
To see that the logarithm is also necessary in the estimate for
$C_v f$, fix $z=(t,x)$ with $t>2$. Choose a nonnegative
$\chi\in C_c^\infty(\{1<t'<2\})$ which is positive on a patch of
the past cone of $z$, and put $f(z')=-q(z-z')\chi(z')$. On the cone
we have $f=0$ and $\Lb f=4\rho\chi$, since $\eta(L,\Lb)=2$.
Thus $G|f|(z)=0$ and Proposition~\ref{prop:kirchhoff} gives
\[
 |C_v f(z)|\geq
 \frac{\varepsilon}{4}\ln\frac{1+t}{3}\,G|\Lb f|(z),
 \qquad G|\Lb f|(z)>0.
\]
Letting $t$ tend to infinity shows that the logarithm cannot be
replaced by $o(\ln t)$ uniformly over the admissible sources.
\end{remark}

\begin{remark}
Commuting the differential equation gives a second-order term involving
the full trace-free deformation. Indeed, in Cartesian coordinates,
\begin{align*}
 \Box(Z+\lambda)\phi-(Z+3\lambda)\Box\phi
 &=\pih^{ab}\partial_a\partial_b\phi
   +(\Box v^b+2\partial^b\lambda)\partial_b\phi
   \\ &\quad+(\Box\lambda)\phi .
\end{align*}
In \eqref{eq:kirchhoff} only the null--null deformation integrated along
the generator multiplies the transverse derivative of the source.
On a curved spacetime the same differentiation across the cone can
also act on the nonconstant amplitude. We return to this calculation
in Section~\ref{sec:vacuum}.
\end{remark}

\section{Curved spacetimes: the commutator as linear response}\label{sec:curved}

In Section~\ref{sec:flat} we expressed the weighted commutator in
Minkowski spacetime in terms of two integrals along null segments.
The first measures the displacement of the light cone and the second
gives the first variation of the direct amplitude. On a curved
spacetime the direct amplitude depends on the focusing of neighbouring
null geodesics. Moreover, curvature scattering may give rise to a
signal in the interior of the cone.
\par
To determine how each of these contributions changes as the source
and observer move, we hold the emission and observation events fixed
and vary the metric in the direction
\[
 \pih=\Lie_v g-2\lambda g,\qquad \lambda=\tfrac14\dvg_g v .
\]
We show that the resulting first variation of the forward propagator
is precisely $C_v$. We can therefore compute the weighted response
by differentiating the Hadamard representation with respect to the
metric. Theorem~\ref{thm:commutator} and Proposition~\ref{prop:kernel}
together prove Theorem~\ref{thm:main-kernel} of the introduction.

\subsection{Conformal covariance and metric variation}

Let $\Pc_g=\Box_g-\tfrac16R_g$, with $R_g=\tr_g\Ric$ in the convention of
Lemma~\ref{lem:lambda}. In four dimensions, setting $\widetilde g=e^{2\omega}g$
gives the transformation laws
\begin{align*}
\Box_{\widetilde g}\phi
  &=e^{-2\omega}\bigl(\Box_g\phi+2g(d\omega,d\phi)\bigr),\\
R_{\widetilde g}
  &=e^{-2\omega}\bigl(R_g-6\Box_g\omega-6g(d\omega,d\omega)\bigr),
\end{align*}
where $g$ contracts covectors using the inverse metric. Substitution into
$\Pc_{\widetilde g}$ and the product rule give
\[
\Pc_{\widetilde g}\phi
  =e^{-2\omega}\bigl(\Pc_g\phi+2g(d\omega,d\phi)
     +(\Box_g\omega+g(d\omega,d\omega))\phi\bigr)
  =e^{-3\omega}\Pc_g(e^\omega\phi).
\]
By forward uniqueness $G_{\widetilde g}=e^{-\omega}G_ge^{3\omega}$.
For compactly supported $v$ the pullback identity of Section~\ref{sec:weighted-flow}
and this rescaling law give, formally,
\[
 G_*[\pih]=G_*[\Lie_vg]-G_*[2\lambda g]
 =[Z,G]+\lambda G-3G\lambda=C_v .
\]
Here $\lambda$ acts by multiplication. To justify the subtraction
we need to know that the derivative of the forward solution depends
linearly on the variation of the metric.

\subsection{Differentiability of the forward propagator}

The formula for the derivative is suggested by the equation
$P_aG_{g_a}f=f$, where $P_a=\Pc_{g_a}$. If $\dot g_0=h$, formal
differentiation at $a=0$ gives
\[
 P_0G_*[h]f=-\Pc_*[h]Gf.
\]
The source $f$ is fixed and the solutions have zero past data.
We therefore expect the derivative to be the forward solution
with source $-\Pc_*[h]Gf$.

\begin{theorem}[The weighted commutator as a metric variation]\label{thm:commutator}
For smooth $v$ and $f\in C_c^\infty(M)$,
\[
 C_v f=-G\Pc_*[\pih]Gf.
\]
Let $g_a$ be a smooth family of globally hyperbolic metrics through
$g$ with a common spacelike Cauchy surface to the past of $\supp f$,
and put $h=\dot g_0$. Then the derivative
\[
 G_*[h]f=\left.\frac{d}{da}\right|_{a=0}G_{g_a}f
       =-G\Pc_*[h]Gf
\]
exists in $C^\infty_{\rm loc}(M)$. In particular, if $h=\pih$ near
$J^-(z)\cap J^+(\supp f)$, then $(G_*[h]f)(z)=C_vf(z)$.
\end{theorem}

\begin{proof}
\emph{Commutation of the differential operator.}
Naturality and conformal covariance give
\[
 \Pc_*[\Lie_v g]=[Z,\Pc],\qquad
 \Pc_*[2\lambda g]=\Pc\lambda-3\lambda\Pc .
\]
Subtracting, we obtain
\[
 \Pc_*[\pih]=(Z+3\lambda)\Pc-\Pc(Z+\lambda)=-\mathcal D_v .
\]
This identifies the commutation error of
Section~\ref{sec:vector-fields} with the negative of the metric
derivative of $\Pc$. Applying the identity to $Gf$ gives $\Pc C_v f=-\Pc_*[\pih]Gf$.
The first assertion follows by forward uniqueness. Here the outer
$G$ acts on past-compact sources by solving with zero past data.
\par
\emph{The difference quotient equation.}
Put $u_a=G_{g_a}f$ and $w=-G\Pc_*[h]u_0$. The error $e_a=(u_a-u_0)/a-w$ has zero Cauchy data and satisfies
\[
 P_a e_a=-\big((P_a-P_0)/a-\Pc_*[h]\big)u_0-(P_a-P_0)w .
\]
\emph{Uniform energy estimates.}
We first localise the problem. For a compact observation set above the common slice, the past domains down to the slice stay in a fixed compact set for small $a$. Otherwise parametrise escaping causal curves by arclength for a complete auxiliary metric. A diagonal limit gives a past-inextendible $g$-causal curve above the slice, contradicting the Cauchy property.
\par
On this compact set the right side tends to zero in all Sobolev norms. For clarity, the uniformity needed in the energy estimate follows
from the proof of \cite[Thm.~8]{Energy}. Choose a Cauchy temporal
function for $g$ with the common slice as a level. On a compact
neighbourhood of the domains just obtained its differential remains
uniformly timelike for $g_a$ when $|a|$ is small. The slice metrics
are uniformly equivalent there and the lapse is bounded above and
away from zero. At each fixed integer Sobolev order the commuted
energy inequality involves only finitely many derivatives of the
coefficients, uniformly bounded on this neighbourhood. One can apply
the estimate on the domains of dependence, or extend the metrics by
interpolating back to $g$ outside these domains within the neighbourhood.
For small $|a|$ the latter metrics are uniformly close to $g$ on the
compact interpolation region and agree with $g$ elsewhere. Localising
the right side there leaves the solution on the observation set
unchanged by finite propagation. The initial energy is zero and
the Gr\"onwall constant can thus be chosen independently of $a$. 
\par
Sobolev embedding and the equation give $e_a\to0$ in
$C^\infty_{\rm loc}$. The estimates on fixed compact sets of source
and observation points are uniform on bounded sets of test functions.
Thus we may also differentiate the distributional kernel with respect
to fixed densities.
\par
\emph{Localisation of the metric variation.}
Finally, the two occurrences of $G$ in $w=-G\Pc_*[h]Gf$ restrict
the region in which the perturbation can affect the observation.
Forward support shows that $w(z)$ uses $h$ only near the stated diamond. We may cut off $\pih$ outside a compact neighbourhood and use $g+ah$, whose cones lie inside a fixed globally hyperbolic widening \cite[Thm.~2.6]{MinguzziStability} for small $|a|$. The widening has a spacelike Cauchy slice below the support. A field defined only near the diamond can likewise be extended by a cut-off.
\end{proof}

In passing from the operator to its kernel we must account for the
variation of the volume element. Write $K_a$ for the scalar kernel
of $G_{g_a}$ relative to $d\mu_{g_a}$. Differentiating
\[
 G_{g_a}f(z)=\int_M K_a(z,z')f(z')\,d\mu_{g_a}(z')
\]
gives, in the sense of distributions,
\[
 (G_*[h]f)(z)=\int_M
 \big(\dot K_0(z,z')+\tfrac12 K_0(z,z')\tr_g h(z')\big)
 f(z')\,d\mu_g(z').
\]
Since $\tr_g\pih=0$, only the variation of the scalar kernel
contributes to $C_v$. This allows us to differentiate the Hadamard
formula directly once we establish regularity of its coefficients.

\subsection{Regularity of the Hadamard coefficients}

Smooth dependence of the squared interval and the direct amplitude
on the metric parameter follows from the geodesic equation. For the
tail there is a further difficulty. Its characteristic data are
prescribed on the light cone, which itself varies with the metric.
\par
We approximate the tail coefficient by a finite sum
\[
 V_{N,a}(z,y)=\sum_{j=0}^N v_{j,a}(z,y)\Gamma_a(z,y)^j.
\]
Transport equations along the geodesics issuing from $y$ determine
the coefficients successively. Each additional term improves the
regularity of the residual across the cone by one order. Thus we
can arrange that the wave equation for the correction has a source
of any prescribed finite regularity. No convergence of the infinite
Hadamard series is required.

\begin{regularity}[Smooth dependence of the Hadamard coefficients]
Let $P_a=\Pc_{g_a}$ for a smooth family of metrics through $g$. On sufficiently small common causally convex normal regions, $\Gamma_a$ and $U_a$ depend smoothly on the parameter and both endpoints. The same holds for $V_a$ up to the forward cone from its interior, locally in smoothly varying normal coordinates.
\end{regularity}
\begin{proof}
\emph{The interval and the direct amplitude.}
The geodesic equation with parameters and the inverse function theorem
give smooth dependence of the initial velocity of the connecting
geodesic on $(a,z,y)$. Both $\Gamma_a$ and the Jacobian of the
exponential map depend smoothly on these data. The Jacobian is
nonzero in the normal region, so $U_a=\Delta_a^{1/2}$ is smooth there.
\par
\emph{The finite Hadamard expansion.}
Following \cite[Ch.~2]{BGP}, fix a differentiability order $k$ and
apply $P_a$ in the field variable $z$ to
\[
 U_a\delta_+(\Gamma_a)+\theta_+(\Gamma_a)V_{N,a},
\]
suppressing the factor $1/(2\pi)$. Write
$D_a=\tfrac12\nabla\Gamma_a\cdot\nabla$, with the gradient and
contraction taken with respect to $g_a$. Cancelling the coefficient
of $\delta_+(\Gamma_a)$ away from the vertex and then successive
powers of $\Gamma_a$ in the interior gives
\begin{align*}
 (4D_a+\Box_{g_a}\Gamma_a-4)v_{0,a}&=-P_a U_a,\\
 j(4D_a+\Box_{g_a}\Gamma_a+4(j-1))v_{j,a}&=-P_a v_{j-1,a}\quad(j\ge1).
\end{align*}
Here we have used $g_a(\nabla\Gamma_a,\nabla\Gamma_a)=4\Gamma_a$
and $(4D_a+\Box_{g_a}\Gamma_a-8)U_a=0$. Dividing out $U_a$ reduces
each equation to $4(D_a+j+1)u=F$, where $u=v_{j,a}/U_a$ and
\[
 F=-\frac{P_aU_a}{U_a}\quad(j=0),\qquad
 F=-\frac{P_av_{j-1,a}}{jU_a}\quad(j\geq1).
\]
Along $\gamma_a(s)=\exp_y^{g_a}(sY)$ we have
$\nabla_z\Gamma_a(\gamma_a(s),y)=2s\dot\gamma_a(s)$. Thus $D_a$
acts as $s\,d/ds$ along the geodesic. Multiplying the equation
by $s^j$ gives
\[
 4\frac{d}{ds}\big(s^{j+1}u(\gamma_a(s),y)\big)
     =s^j F(\gamma_a(s),y).
\]
For the solution regular at the vertex we therefore have
\[
 u(\gamma_a(1),y)=\frac14\int_0^1 s^j F(\gamma_a(s),y)\,ds .
\]
Induction on $j$ gives smooth dependence of every coefficient on
$(a,z,y)$.
\par
\emph{Regularity of the remainder.}
After removal of the point mass the residual is
\[
 R_{N,a}=\theta_+(\Gamma_a)\Gamma_a^N P_a v_{N,a}.
\]
For $N\geq1$, the function $r\mapsto(\max\{r,0\})^N$ is $C^{N-1}$.
This gives the asserted gain across the regular part of the cone.
At the vertex, in normal coordinates $Y$ based on a smoothly varying
orthonormal frame, the factor $\theta_+(\Gamma_a)\Gamma_a^N$ is
homogeneous of degree $2N$ under positive dilations. Its derivatives
of order $m\leq N-1$ are $O(|Y|^{2N-m})$ away from the origin
and extend continuously by zero there. Thus $R_{N,a}$ is jointly
$C^{N-1}$ in $(a,z,y)$.
\par
Shrink the region so that the relevant causal diamonds lie in the
original chart. Let $\chi$ be a smooth cut-off supported in the chart
and equal to one on these diamonds. By finite propagation and
uniqueness the forward solution $w_a$ with source
$r_a=-\chi R_{N,a}$ corrects the approximation on the smaller region.
Differentiating $P_aw_a=r_a$ formally gives
\[
 P_a\partial_a^m w_a
 =\partial_a^m r_a-\sum_{\ell=1}^m\binom m\ell
    (\partial_a^\ell P_a)\,\partial_a^{m-\ell}w_a .
\]
We justify this identity by induction on $m$ using the difference
quotient argument of Theorem~\ref{thm:commutator} with zero past
data. Derivatives in the vertex $y$ commute with $P_a$ and fall on
the source. Each parameter differentiation may require two extra
spacetime derivatives of a lower-order solution, since
$\partial_a^\ell P_a$ has order at most two. For fixed $k$ we choose
$N$ large enough to allow for these losses, the derivatives in $y$
and the Sobolev orders needed for embedding. The energy estimates
then give a jointly $C^k$ correction. In the interior of the cone
$V_a=V_{N,a}+w_a$. This supplies a $C^k$ extension up to the cone
for each $k$ and proves the assertion.
\end{proof}

\subsection{The geometric decomposition of the commutator}

We now compute the same kernel in two ways. First we fix the
endpoints and differentiate the Hadamard representation with
respect to the metric. We then fix the metric and move both
endpoints, taking account of the conformal weights. Comparing the
two expressions will give the variations of $U$ and $V$.

\begin{proposition}[Geometric decomposition of the weighted commutator]\label{prop:kernel}
In a common causally convex normal neighbourhood where
\eqref{eq:hadamard} holds, let $\gamma\colon[0,1]\to M$ be the
affinely parametrised geodesic from $z'$ to $z$. Put
\[
 \disp=\int_0^1\pih_{\gamma(s)}(\dot\gamma,\dot\gamma)\,ds,\qquad
 \defect=\int_0^1\lambda(\gamma(s))\,ds
             -\tfrac12\big(\lambda(z)+\lambda(z')\big).
\]
The kernel of $C_v=G_*[\pih]$ is given by
\begin{equation}\label{eq:curved-response}
\begin{aligned}
 2\pi C_v(z,z')={}&U\disp\,\delta'_+(\Gamma)\\
 &+\big(U_*[\pih]+V\disp\big)\delta_+(\Gamma)\\
 &+V_*[\pih]\,\theta_+(\Gamma).
\end{aligned}
\end{equation}
With $X_v=v(z)\cdot\nabla_z+v(z')\cdot\nabla_{z'}$, we have
\[
\begin{aligned}
 U_*[\pih]&=X_vU-2\defect U &&\text{on the cone},\\
 V_*[\pih]&=X_vV+\big(\lambda(z)+\lambda(z')\big)V
     &&\text{in its interior}.
\end{aligned}
\]
The second identity extends to the cone by continuity.
\end{proposition}

\begin{proof}
\emph{Varying the metric.}
Choose a metric variation with $\dot g_0=\pih$ on the
region under consideration, as in Theorem~\ref{thm:commutator}.
For the connecting geodesic $\gamma_a$ with fixed endpoints, stationarity of the energy gives
\[
 \partial_a\Gamma_a|_0=\left.\partial_a\right|_0\int_0^1 g_a(\dot\gamma_a,\dot\gamma_a)\,ds
 =\int_0^1\pih(\dot\gamma,\dot\gamma)\,ds=\disp .
\]
This identity holds off the cone as well. The preceding lemma and $\tr_g\pih=0$ allow us to differentiate \eqref{eq:hadamard} directly. The derivatives of the two distributions are
\[
 \left.\partial_a\delta_+(\Gamma_a)\right|_{0}
   =\disp\,\delta'_+(\Gamma),\qquad
 \left.\partial_a\theta_+(\Gamma_a)\right|_{0}
   =\disp\,\delta_+(\Gamma).
\]
The product rule now gives \eqref{eq:curved-response}.
We interpret the differentiated delta by Lemma~\ref{lem:vertex}.
No vertex mass appears. In varying normal coordinates the cone measure tested against a cut-off at radius $r$ is $O(r^2)$, also after variation since the coordinate variation is $O(r)$ at the fixed vertex. The smooth interior contribution has mass $O(r^4)$.
\par
\emph{Moving the endpoints.}
Set $\Lambda=\int_0^1\lambda(\gamma(s))\,ds$ and
$\Lambda_\partial=\lambda(z)+\lambda(z')$. Applying the same
energy variation to $\Lie_vg=\pih+2\lambda g$ and using the
constant speed of $\gamma$ gives
\[
 X_v\Gamma=\disp+2\Lambda\Gamma .
\]
Integration by parts in $z'$ gives $C_v=(X_v+\Lambda_\partial)G$
at the level of kernels, since $\dvg_g v=4\lambda$. Using
$\Gamma\delta'_+(\Gamma)=-\delta_+(\Gamma)$ and
$\Gamma\delta_+(\Gamma)=0$, we obtain
\[
\begin{aligned}
 2\pi C_v(z,z')={}&U\disp\,\delta'_+(\Gamma)\\
 &+\big[X_v U+(\Lambda_\partial-2\Lambda)U
                  +V\disp\big]\delta_+(\Gamma)\\
 &+(X_v V+\Lambda_\partial V)\theta_+(\Gamma).
\end{aligned}
\]
The coefficients of $\delta'_+(\Gamma)$ in this expression and
\eqref{eq:curved-response} agree even off the cone. We may therefore
subtract the entire differentiated term. Comparing the remaining
terms first in the interior and then on the cone gives the two
identities, since $\Lambda_\partial-2\Lambda=-2\defect$. The tail
identity extends to the cone by the local regularity lemma.
\end{proof}

The displacement $\disp$ occurs twice in \eqref{eq:curved-response}.
Moving the direct wavefront differentiates the delta distribution.
Moving the boundary of the region occupied by the tail gives the
term $V\disp\,\delta_+(\Gamma)$. Thus part of the response of the
tail is supported on the cone itself. The two remaining terms
measure the change in focusing through $U_*[\pih]$ and the change
in the tail coefficient in the interior through $V_*[\pih]$.
Although the endpoint formulas involve $v$, both variations depend
only on $\pih$. In particular, adding a conformal Killing field to
$v$ leaves $\disp$, $U_*[\pih]$ and $V_*[\pih]$ unchanged.
Estimates for the amplitude variations may nevertheless require
derivatives of $\pih$.

\begin{remark}[The first variation of the direct amplitude in Minkowski spacetime]\label{rem:flat}
In Minkowski space $U=1$ and $V=0$, and $V_*[\pih]=0$. To compute the first variation of the amplitude for a general
metric perturbation $h$, use the Jacobi matrix in a parallel frame
along the connecting geodesic, with $J(0)=0$ and $J'(0)=I$.
At the flat metric $J(s)=sI$. The background curvature vanishes,
so variations of the ray and frame make no contribution to the
linearised curvature endomorphism. Varying the Jacobi equation gives
\[
 J_*''(s)=-s\,\delta R_w[h](z'+sw),\qquad
 J_*(0)=J_*'(0)=0,
\]
where $\delta R_w[h]$ is the variation of $Y\mapsto R(Y,w)w$.
The factor $s$ comes from the unperturbed Jacobi matrix $J(s)=sI$.
A second factor $1-s$ arises when we integrate twice to recover
$J_*(1)=\int_0^1(1-s)J_*''(s)\,ds$. The trace of $Y\mapsto R(Y,w)w$ is $\Ric(w,w)$. At the flat
background its variation is therefore $\delta\!\Ric[h](w,w)$.
Since $U=(\det J(1))^{-1/2}$,
we obtain
\[
 U_*[h]=-\tfrac12\tr J_*(1)
 =\tfrac12\int_0^1s(1-s)\,\delta\!\Ric[h]_{z'+sw}(w,w)\,ds .
\]
This formula holds for nearby pairs of arbitrary separation type.
For $h=\pih$ on a null segment this is the weighted light ray
transform in \eqref{eq:flat-focusing-ray}, with
$U_*[\pih]=-2\defect$. Proposition~\ref{prop:kernel} therefore reduces to Proposition~\ref{prop:flat}.
\end{remark}

The simplification in Remark~\ref{rem:flat} relies on the vanishing
of the background curvature. In curved spacetime, varying the
connecting geodesic also changes the points at which its curvature
is evaluated. The resulting derivatives of curvature may involve
directions transverse to the cone. In Section~\ref{sec:vanvleck} we
study which of these derivatives are needed to recover the variation
of the determinant.

\subsection{Vector fields anchored at the observation point}

We now fix the observation event $z$ and seek a vector field for
which the direct contribution cancels there. The first step is to
preserve the light cone of $z$ to first order. This eliminates the
derivative of the delta distribution, but a multiple of the delta
distribution itself may remain. We shall see that a suitable choice
of the source weight cancels this remaining term as well.
\par
We prescribe infinitesimal symmetry data at $z$ and extend them
along each geodesic issuing from $z$ by solving the Jacobi equation.
Choose $v_0\in T_zM$ and $B_z=\Omega+cI$, where $\Omega$ is
skew-adjoint with respect to $g_z$ and $c\in\R$. For
$z'=\exp_z(Y)$ in a causally convex normal neighbourhood $\mathcal U$
of $z$, let $\mathcal J_Y$ be the Jacobi field along
$\gamma(t)=\exp_z(tY)$ with
\[
 \mathcal J_Y(0)=v_0,\qquad D_t\mathcal J_Y(0)=B_zY,
\]
and set $v(z')=\mathcal J_Y(1)$. These are Harte's Killing-type and
homothetic-type Jacobi fields~\cite{HarteAS}. The initial data give
$v(z)=v_0$ and $\nabla v|_z=B_z$. Put $d=\dvg_g v$, so $d(z)=4c$.

\begin{proposition}[Cancellation of the direct contribution at a fixed observation event]\label{prop:anchored}
With $X_v=v(z)\cdot\nabla_z+v(z')\cdot\nabla_{z'}$, for all $z'\in\mathcal U$
\[
X_v\Gamma(z,z')=2c\,\Gamma(z,z'),\qquad X_v\ln\Delta(z,z')=d(z)-d(z').
\]
Consequently, if \eqref{eq:hadamard} holds on $\mathcal U$ and
$f\in C_c^\infty(\mathcal U)$, then
\[
\begin{aligned}
 &\big(v_0\cdot\nabla Gf\big)(z)-G\big((Z+\tfrac12d)f\big)(z)\\
 &\qquad=\frac1{2\pi}\int_{J^-(z)\cap\mathcal U}
 \big(X_v V+\tfrac12d(z')\,V\big)f(z')\,d\mu_g(z').
\end{aligned}
\]
With the weights of Theorem~\ref{thm:commutator}, since $d=4\lambda$,
\[
\begin{aligned}
 C_vf(z)={}&-G\big((\lambda-\lambda(z))f\big)(z)\\
 &+\frac1{2\pi}\int_{J^-(z)\cap\mathcal U}
 \big(X_v V+2\lambda(z')V\big)f(z')\,d\mu_g(z').
\end{aligned}
\]
\end{proposition}

\begin{proof}
The two geometric identities are due to Harte
\cite[eqs.~(A.3) and (A.16)]{HarteAS}. We recall their derivation
to explain how they lead to the cancellation in the weighted response.
 Let $z_\epsilon$ be the geodesic
through $z$ with velocity $v_0$, $\mathcal B_\epsilon=P_\epsilon e^{\epsilon B_z}$ with $P_\epsilon$ parallel transport, and
$\Phi_\epsilon(z')=\exp_{z_\epsilon}(\mathcal B_\epsilon\exp_z^{-1}z')$. Differentiating this family at $\epsilon=0$ gives $v$, since the
variation through geodesics has initial data $v_0$ and $B_zY$. Since
$\Gamma(z,\exp_zY)=g_z(Y,Y)$, we have $\Gamma(z_\epsilon,\Phi_\epsilon z')=e^{2\epsilon c}\Gamma(z,z')$. Since
$d\mu_g=\Delta(z,\cdot)^{-1}d^4Y$ in normal coordinates and $\mathcal B_\epsilon$ scales $d^4Y$ by $e^{4\epsilon c}$,
$\Phi_\epsilon^*d\mu_g=e^{4\epsilon c}\Delta(z,z')\Delta(z_\epsilon,\Phi_\epsilon z')^{-1}d\mu_g$. Differentiating at
$\epsilon=0$ gives both identities.

For the commutator, first let $f$ vanish near $z$. Integrating by
parts in $z'$ gives
\[
 G(Zf)(z)=-\int\big(v(z')\cdot\nabla_{z'}G+d(z')G\big)f(z')\,d\mu_g(z').
\]
The kernel to be evaluated is therefore $X_v G+\tfrac12d(z')G$.
Since $X_v\Gamma=2c\Gamma$, differentiation of the direct term gives
\[
\begin{aligned}
 X_v\big(U\delta_+(\Gamma)\big)
 &=\big(\tfrac12(d(z)-d(z'))-2c\big)U\delta_+(\Gamma)\\
 &=-\tfrac12d(z')U\delta_+(\Gamma),
\end{aligned}
\]
where we used $U=\Delta^{1/2}$ and $d(z)=4c$. This explains the
choice of source weight. The term $\tfrac12d(z')G$ cancels the
entire direct contribution. Moreover, $V(X_v\Gamma)\delta_+(\Gamma)=0$,
so only the interior term remains.
\par
For general $f$, replace $f$ by $(1-\chi_\delta)f$ with $\chi_\delta$ a cut-off of radius $\delta$ at
$z$. In normal coordinates the direct kernel on this cut-off is $O(\delta^2)$ and its first endpoint derivative is $O(\delta)$ by rescaling. A derivative of the cut-off costs $O(\delta^{-1})$ against the same cone measure. The bounded tail also gives a vanishing error. The last formula follows by adding $\lambda(z)Gf-G(\lambda f)$.
\end{proof}

\begin{remark}[Tangency to the null relation and the remaining tail]
Along a geodesic issuing from $z$, the function $g(\mathcal J_Y,\dot\gamma)$
is affine with slope $g(B_zY,Y)=c\,g(Y,Y)$. Accordingly,
\[
 \disp=2\left(c-\int_0^1\lambda(\gamma(t))\,dt\right)\Gamma .
\]
Thus in Proposition~\ref{prop:kernel} the differentiated delta term
reduces to a multiple of $\delta_+(\Gamma)$.
\par
There is a related simplification for the boundary values of the
tail. Away from the diagonal consider the null relation
\[
 \mathcal N=\{(x,y)\in\mathcal U\times\mathcal U:
                         x\ne y,\ \Gamma(x,y)=0\}.
\]
At each pair $(z,z')\in\mathcal N$ with first endpoint the prescribed
event $z$, we have $X_v\Gamma=2c\Gamma=0$. Thus $(v(z),v(z'))$ is
tangent to $\mathcal N$, even though the individual endpoint
directions need not be tangent to the corresponding cones with the
other endpoint fixed. For $z'$ on the past cone of $z$ we may
therefore compute $X_vV$ at $(z,z')$ by differentiating the
restriction of $V$ to the forward null relation. The integral in
Proposition~\ref{prop:anchored} still requires control of the tail
in the interior.
\end{remark}

At the prescribed observation event, Jacobi transport thus allows us
to isolate the contribution of curvature scattering to the
infinitesimal response, even on a spacetime with no nontrivial
Killing fields. In Minkowski spacetime $V=0$ and the response with
source weight $\tfrac12d$ vanishes. Returning to the conformal
weights adds $-G((\lambda-\lambda(z))f)(z)$, which can have a direct
contribution. If we change the observation event while keeping the
same vector field, even the differentiated delta term may reappear.

\section{Transverse structure of the van Vleck amplitude}\label{sec:vanvleck}

In Proposition~\ref{prop:kernel} we showed that the first variation
of the direct amplitude satisfies
\[
 U_*[\pih]=U\left(\tfrac12 X_v\ln\Delta-2\defect\right)
\]
on the light cone. The values of $\lambda$ along the connecting null
geodesic determine $\defect$. To understand the change in focusing,
it therefore remains to determine how the van Vleck determinant varies
as the endpoints of this geodesic move.
\par
By symmetry of $\Delta$, we may treat the two endpoints separately,
reversing the geodesic for the derivative in the second argument.
Accordingly, fix a source event $z'$ and an observation event $z$ on
its future light cone in a convex normal neighbourhood. Given
$W\in T_zM$, we seek to express $W\ln\Delta(z,z')$ in terms of
curvature along the null geodesic joining $z'$ to $z$.
\par
The difficulty is that $W$ need not be tangent to the cone.
As the observation event moves, the geodesics joining it to $z'$
may leave the cone altogether (Figure~\ref{fig:endpoints}(b)).
Since their curvature determines the spreading of neighbouring rays,
one might expect the variation of $\Delta$ to involve derivatives
of curvature transverse to the cone.
\par
We shall see that at first order the differential Bianchi identity
and the structure of the Jacobi equation along a null geodesic allow
us to eliminate all such derivatives. At second order we obtain a
similar reduction under the vacuum Einstein equations. In this case
we also identify how the shear of the null congruence enters the
contribution of the incoming curvature component $\ab$.

\subsection{The Jacobi equation and the van Vleck determinant}\label{sec:jacobi-determinant}

In Minkowski spacetime the separation vector of two geodesics
issuing from the same point grows linearly in the affine parameter.
In curved spacetime the Jacobi equation governs their infinitesimal
separation. Comparing this spreading with the linear spreading in
Minkowski spacetime gives a representation of the van Vleck determinant.
\par
Write $\gamma(t)=\exp_{z'}(tL)$, $0\leq t\leq1$, where $L$ is null
and $\gamma(1)=z$. To compute the volume Jacobian of $\exp_{z'}$,
we vary the initial velocity while keeping $z'$ fixed. For
$Y\in T_{z'}M$ the resulting Jacobi field is
\[
 J_Y(t)=\left.\frac{\partial}{\partial s}\right|_{s=0}
 \exp_{z'}\big(t(L+sY)\big),\qquad
 J_Y(0)=0,\quad D_tJ_Y(0)=Y.
\]
In a parallel frame write $J_Y(t)=J(t)Y$. The Jacobi equation gives
\[
 J''(t)+R_{\dot\gamma}(t)J(t)=0,\qquad J(0)=0,\quad J'(0)=I,
 \qquad R_{\dot\gamma}(Y)=R(Y,\dot\gamma)\dot\gamma.
\]
At time $t$ the variation of the argument of the exponential map is
$tY$. Thus the chain rule gives
\[
 J(t)Y=(d\exp_{z'})_{tL}(tY)=t\,(d\exp_{z'})_{tL}(Y).
\]
Since parallel transport preserves the metric volume density and the
Jacobian is positive in the normal neighbourhood, taking determinants
gives, for $t>0$,
\[
 \Delta(\gamma(t),z')^{-1}
 =\operatorname{Jac}(\exp_{z'})(tL)
 =\det\!\left(\frac{J(t)}{t}\right).
\]
In Minkowski spacetime $J(t)=tI$. Dividing by $t$ removes this linear
spreading and leaves the distortion due to curvature. At the vertex
$J(t)/t\to I$, in agreement with $\Delta(z',z')=1$.
\par
\noindent\emph{The Riccati equation and transport along the geodesic.}
Since we are interested in the determinant of $J(t)/t$, it is
natural to study its logarithmic derivative. For $t>0$ the matrix
$J(t)$ is invertible in the normal neighbourhood, and we have
\[
 t\frac{d}{dt}\ln\Delta(\gamma(t),z')
 =4-t\tr\big(J'(t)J(t)^{-1}\big).
\]
The factor $4$ comes from the four powers of $t$ in the determinant.
We now identify the endomorphism whose trace occurs on the right.
\par
With $z'$ fixed, put $X=\tfrac12\nabla_z\Gamma$ and $H(Y)=\nabla_Y X$.
Along $\gamma$ we have $X=t\dot\gamma$. In the variation of the
initial velocity above, the point $\gamma(t)$ varies with velocity
$J(t)Y$. Since the connection is torsion-free, we may interchange
the covariant derivatives of the variation map in the two parameter
directions. Thus the radial vector $t\dot\gamma$ varies by $tJ'(t)Y$,
and hence
\[
 HJ=tJ',\qquad H=tJ'J^{-1}.
\]
In a parallel frame, differentiating this last identity and using
the Jacobi equation gives
\[
 tH'=H+t^2J''J^{-1}-H^2=H-R_X-H^2,
 \qquad R_X(Y)=R(Y,X)X.
\]
Writing $D=\nabla_X=t\nabla_{\dot\gamma}$ along the ray, we obtain
the Riccati equation for $H$ and the transport equation for $\ln\Delta$,
\begin{equation}\label{eq:riccati}
 DH+H^2-H+R_X=0,\qquad D\ln\Delta=4-\tr H.
\end{equation}
The initial conditions in the Jacobi equation give
$J(t)=tI+O(t^3)$ and $J'(t)=I+O(t^2)$, so $H=I+O(t^2)$ at the vertex.
\par
\noindent\emph{Expansion along the null cone.}
Write $L=\dot\gamma$ along the generator. Since $\nabla_L L=0$,
we have $HL=\nabla_L(tL)=L$. Moreover, $H$ is self-adjoint with
respect to $g$, being the Hessian of $\Gamma/2$ with one index raised.
Thus $g(HY,L)=g(Y,L)$ for every $Y$. It follows that $H$ preserves
$L^\perp$ and induces the identity on $T_{\gamma(t)}M/L^\perp$.
The curvature symmetries give $R_XL=0$ and $g(R_XY,L)=0$, so $R_X$
also preserves the null flag.
\par
On the screen $L^\perp/\operatorname{span}(L)$, the term $Y(t)L$
in $\nabla_Y(tL)$ drops out. The induced endomorphism is therefore
$t\chi$, where $\chi$ is induced by $Y\mapsto\nabla_Y L$ for the
affinely parametrised generators of the cone. The three diagonal
blocks of $H$ are consequently $1,t\chi,1$. Substituting
$\tr H=2+t\tr\chi$ in \eqref{eq:riccati} gives
\[
 \frac{d}{dt}\ln\Delta(\gamma(t),z')=\frac2t-\tr\chi.
\]
Thus the rate of change of $\ln\Delta$ measures the difference
between the expansion $2/t$ of the Minkowski light cone and the
expansion $\tr\chi$ of the actual cone.
\par
This last identity determines $\Delta$ along the generator. To
differentiate $\Delta$ across the cone we return to
\eqref{eq:riccati}, which holds along neighbouring geodesics as well.
Although the varied endomorphism need not preserve the original null
flag, the unperturbed $H$ does. Lemma~\ref{lem:closure} will allow
us to retain only the blocks needed to recover the variation of
the trace.

The first and second endpoint variations lead to the same linear transport
equation. We record its regular form at the vertex. In the
parallel frame let $\Pi$ retain the upward entries of
Figure~\ref{fig:flag}, put $B=H-I$ and use the Euclidean Frobenius
norm, with its induced norm on maps. For $0\leq s\leq t\leq1$ put
\[
 E(s,t)=\exp\left(2\int_s^t\|B(r)\|\,\frac{dr}{r}\right),
 \qquad E=E(0,1).
\]

\begin{raytransport}
Suppose $DK+KH+HK-K=-S$ along the generator, with $K$ bounded
at the vertex and $S$ continuous. Then $Q=t\Pi K$ is the unique
solution of
\begin{equation}\label{eq:raytransport}
 Q'+\mathcal A(t)Q=-\Pi S,\qquad Q(0)=0,\qquad
 \mathcal A(t)Q=t^{-1}\Pi(BQ+QB).
\end{equation}
The evolution $\mathcal U(t,s)$ of the homogeneous equation satisfies
\[
 Q(t)=-\int_0^t\mathcal U(t,s)\Pi S(s)\,ds,\qquad
 \|\mathcal U(t,s)\|\leq E(s,t).
\]
The same assertions hold with $\Pi$ replaced by the identity.
\end{raytransport}

\begin{proof}
Since $D=t\,d/dt$ in the parallel frame, substituting $H=I+B$
and applying Lemma~\ref{lem:closure} gives \eqref{eq:raytransport}.
The coefficient extends continuously by zero at the vertex since
$B=O(t^2)$. The result follows by variation of constants and
Gr\"onwall's inequality, using $\|\mathcal A(t)\|\leq2\|B(t)\|/t$.
\end{proof}

For the variations $K_j$ with sources $S_j$ below, we use \eqref{eq:raytransport} with
$Q_j=t\Pi K_j$ and $F_j=\Pi S_j$.

\subsection{The first transverse derivative}

Suppose we move the observation event $z$ across the future light
cone of $z'$. Differentiating the Riccati equation in
\eqref{eq:riccati} then introduces a derivative of $R$ transverse to
the cone. The second equation in \eqref{eq:riccati} suggests a way
to proceed. To recover the variation of $\ln\Delta$ we need only
the trace of the variation of $H$. In the blocks that determine this
trace, the differential Bianchi identity allows us to replace every
transverse derivative of curvature by tangential derivatives.
\par
This distinction is useful in characteristic estimates. For
instance, the energy flux of a scalar wave through an outgoing null
cone controls derivatives along the generators and the spacelike
sections of the cone. A derivative across the cone requires further
information. Here the curvature components are those of the ambient
spacetime. The point is that all the differentiations of curvature
needed below are in directions tangent to the cone.

\begin{theorem}[First transverse derivative]\label{thm:A1}
Let $g$ be a smooth Lorentzian metric and let $z$ lie on the future
light cone of $z'$ in a convex normal neighbourhood. Write $\gamma$
for the null generator from $z'$ to $z$. For any $W\in T_zM$,
$W\ln\Delta(z,z')$ is determined by the curvature components of
nonnegative null signature along $\gamma$ and their first covariant
derivatives with derivative slot tangent to the cone. No vacuum
assumption is required.
\end{theorem}

\begin{proof}
\emph{Variation of the transport equations.}
Let $\gamma_\varepsilon$ be the affinely parametrised geodesic on
$[0,1]$ from $z'$ to $\exp_z(\varepsilon W)$. Its variation field
$\Wt$ along $\gamma$ is the Jacobi field with $\Wt(0)=0$ and
$\Wt(1)=W$. Since $X=t\partial_t\gamma_\varepsilon$ along each
geodesic, the derivatives in the $X$ and $\Wt$ directions commute
on scalars. Put
\[
 K_1=\nabla_{\Wt}H,\qquad
 \Yv=\nabla_{\Wt}X=\nabla_X\Wt=H\Wt,\qquad
 \mathcal Q=R(\Wt,X).
\]
Differentiating the second equation in \eqref{eq:riccati} gives
$D(\Wt\ln\Delta)=-\tr K_1$. The initial endpoint is fixed, so
integration along $\gamma$ gives
\[
 W\ln\Delta(z,z')=-\int_0^1\tr K_1(t)\,\frac{dt}{t}.
\]
On endomorphisms, commuting the two covariant derivatives contributes
$[\mathcal Q,H]$. Differentiating the first equation in
\eqref{eq:riccati} therefore gives
\begin{align*}
 DK_1+K_1H+HK_1-K_1&=-S_1,\qquad K_1(0)=0,\\
 S_1&=(\nabla_{\Wt}R)(\cdot,X)X
       +R(\cdot,\Yv)X+R(\cdot,X)\Yv+[\mathcal Q,H].
\end{align*}
The two terms containing $\Yv$ arise from differentiating the two
copies of $X$ in $R_X$.
\par
\emph{Which curvature components enter the trace?}
By the transport lemma, $F_1=\Pi S_1$ and $H$ determine
$\Pi K_1$, which contains the entire diagonal of $K_1$.
We identify the curvature data needed for these two inputs.
\par
Since the endpoints are nonconjugate, the Jacobi equation determines
$H$, $\Wt$ and $\Yv$ from
$R(\cdot,L)L$ along $\gamma$, where $L=\dot\gamma$. Its two copies
of $L$ ensure that every curvature component involved has
nonnegative signature. For the remaining terms, recall that the
entry $i\to j$ of $Y\mapsto R(Y,P)Q$ is a constant multiple of
\[
 R(b_i,P,Q,\hat b_j),\qquad
 \hat b_L=\Lb,\quad \hat b_{\Lb}=L,\quad \hat b_a=e_a .
\]
The two free slots $b_i,\hat b_j$ contribute
$\mathrm{level}(j)-\mathrm{level}(i)$ to the signature, which is
nonnegative for an upward entry. In each term containing $\Yv$,
the copy of $X=tL$ offsets even a component of $\Yv$ in the $\Lb$
direction. The same count applies to the upward entries of
$\mathcal Q$, which suffice to compute $\Pi[\mathcal Q,H]$ by
Lemma~\ref{lem:closure}.
\par
\emph{Elimination of the transverse derivative.}
Consider now $(\nabla_{\Wt}R)(\cdot,X)X$. Either free slot occupied
by $L$ gives zero by antisymmetry. If one free slot is occupied by
$\Lb$ and neither by $L$, the entry is downward. Thus only the
screen block survives the projection. Decomposing $\Wt$ in the
parallel null frame, we see that the only transverse derivative
still to be determined is
$(\nabla_{\Lb}R)(L,e_a,L,e_b)$. The differential Bianchi identity
gives
\[
\begin{aligned}
 (\nabla_{\Lb}R)(L,e_a,L,e_b)
 & =-(\nabla_L R)(e_a,\Lb,L,e_b)\\
 &\quad-(\nabla_{e_a}R)(\Lb,L,L,e_b).
\end{aligned}
\]
Both derivative directions on the right lie in $L^\perp$. The
curvature slots have signatures zero and one, respectively. This
is the only step in which we exchange a transverse derivative for
tangential derivatives.
\par
\emph{Recovery of the trace.}
Since $X,\Wt,\Yv=O(t)$, we have $S_1=O(t^2)$. The transport
lemma gives $Q_1=O(t^3)$, so the integral of $\tr Q_1/t^2$
converges and determines $W\ln\Delta(z,z')$.
Proposition~\ref{prop:first-bound} gives the corresponding estimate.
\end{proof}

\begin{remark}[Tangential derivatives in a parallel frame]\label{rem:parallel}
The derivative slots in Theorem~\ref{thm:A1} refer to the tensor
$\nabla R$ evaluated in a frame parallel along $\gamma$. This
distinction matters when one differentiates the components of $R$
in a frame adapted to a foliation by spheres. Derivatives
of the frame then give additional connection terms, for instance
$\chi$ times a curvature component containing a factor of $\Lb$.
\end{remark}

\subsection{The second transverse derivative in vacuum}
We now move the observation event along $z_\varepsilon=\exp_z(\varepsilon W)$
and consider
\[
 \left.\frac{d^2}{d\varepsilon^2}\right|_{\varepsilon=0}
 \ln\Delta(z_\varepsilon,z')=\nabla_z^2\ln\Delta(W,W).
\]
If $W$ is transverse to the cone, the pairs $(z_\varepsilon,z')$
cease to be null-separated for small nonzero $\varepsilon$. We
therefore cannot obtain this Hessian by differentiating the
reduced formula of Theorem~\ref{thm:A1}. Instead we return to the
Riccati equation and differentiate it twice before restricting to
the original generator.
\par
Two difficulties arise. First, if $K_1$ denotes the first variation
of $H$, the second variation of $H^2$ contains $2K_1^2$. Even a
diagonal block of $K_1^2$ can involve entries discarded at first
order. For example, its screen block contains $K_{1,eL}K_{1,Le}$.
Secondly, the curvature Hessian can have two transverse derivative
slots. Interchanging covariant derivatives in the reduction now
introduces products of curvature tensors.
\par
We shall see that in vacuum the extreme incoming component $\ab$
enters the reduced equation only through a trace-free source in
the screen block. The following lemma explains how such a source
can affect the trace through the shear
$\chih=\chi-\tfrac12(\tr\chi)I$, which measures the departure
of the expansion from isotropic spreading in the two screen
directions.

\begin{lemma}[Coupling of the screen trace to the shear]\label{lem:coupling}
Suppose $DK+KH+HK-K=-S$. Among the upward blocks, the equation
for $K_{ee}$ involves only $K_{ee}$, $K_{eL}$ and $K_{\Lb e}$.
The equations for the other upward blocks are independent of $K_{ee}$.
Writing $\hat K_{ee}=K_{ee}-\tfrac12(\tr K_{ee})I$, we have
\[
\begin{aligned}
 D\,\tr K_{ee}+(t\tr\chi-1)\tr K_{ee}
 &=-\tr S_{ee}-2t\langle\hat K_{ee},\chih\rangle\\
 &\quad-\tr(K_{eL}H_{Le}+H_{e\Lb}K_{\Lb e}).
\end{aligned}
\]
Here the pairing is the Frobenius inner product on screen matrices.
\end{lemma}

\begin{proof}
Since $H$ is block upper-triangular, $K_{ee}$ can occur in $KH$
only in the screen row and in $HK$ only in the screen column.
In either product the only upward block in which it occurs is the
screen block itself. There we have
\[
 (KH+HK)_{ee}=K_{ee}H_{ee}+H_{ee}K_{ee}
                +K_{eL}H_{Le}+H_{e\Lb}K_{\Lb e}.
\]
Using $H_{ee}=t\chi$ and taking the trace of the first two terms gives
\[
 2t\tr(K_{ee}\chi)
 =t(\tr K_{ee})(\tr\chi)+2t\langle\hat K_{ee},\chih\rangle .
\]
Indeed, both mixed terms in the trace and trace-free decomposition
vanish, and only the symmetric part of $\hat K_{ee}$ pairs with
$\chih$. Taking the trace of the screen equation proves the lemma.
\end{proof}

Consider the response to a source supported entirely in the
trace-free screen block, with zero initial variation. The other
upward blocks remain zero. If the shear vanishes along the generator,
the screen trace then satisfies a homogeneous equation and remains
zero as well. Thus the trace-free part of the screen block may
change even when this source contributes nothing to the variation
of $\ln\Delta$. The next theorem identifies the source arising
from $\ab$.

\begin{theorem}[Second transverse derivative in vacuum]\label{thm:A2}
Under the hypotheses of Theorem~\ref{thm:A1}, assume $\Ric=0$ in the
normal neighbourhood. Parametrise $\gamma$ affinely on $[0,1]$ with
$\gamma(0)=z'$ and $\gamma(1)=z$. Use a parallel null frame along
$\gamma$ with $L=\dot\gamma$ and $g(L,\Lb)=2$. Let $\mathcal R_+$ consist of the components
of $\nabla^jR$ of nonnegative curvature-slot signature for $0\le j\le2$.
Let $\mathcal R_-$ consist of the components of signature $-1$ for
$0\le j\le1$ and the undifferentiated component $\ab$. All derivative
slots lie in $L^\perp$, and all components are evaluated along $\gamma$.
For fixed initial ray and endpoint components of $W$ there is a representation
\[
  \nabla_z^2\ln\Delta(W,W)
    =\mathcal F(\mathcal R_+)+\mathcal L_{\mathcal R_+}(\mathcal R_-),
\]
where $\mathcal L_{\mathcal R_+}$ is linear. More precisely, put
$W^-=\tfrac12g(W,L)$ at $z$. In the reduced second variation equation
with right hand side $-\Pi S_2$, the part $F_\alpha$ of $\Pi S_2$
containing $\ab$ is supported in the screen block and equals
\begin{equation}\label{eq:extreme-source}
 (F_\alpha)_{ee}(t)=2t^2(W^-)^2\ab(t).
\end{equation}
Here $\Pi$ retains the upward entries, and screen matrices use the
Euclidean metric $\delta_{ab}$. This source affects the trace only
through the shear coupling of Lemma~\ref{lem:coupling}. The representation
is for data arising from the metric. No independence of the two arrays
is assumed.
\end{theorem}

\begin{proof}
\emph{The second variation equation.}
As in the proof of Theorem~\ref{thm:A1}, let $\Wt$ be the variation
field of the geodesics from $z'$ to $z_\varepsilon$. Put
\[
 K_1=\nabla_{\Wt}H,\qquad K_2=\nabla_{\Wt}K_1,\qquad
 A=\nabla_{\Wt}\Wt .
\]
The endpoint curve is a geodesic, so $A(1)=0$, although $A$ need
not vanish along the connecting ray. Since $X$ and $\Wt$ commute
on scalars, differentiating $D\ln\Delta=4-\tr H$ twice gives
\[
 D(\Wt\Wt\ln\Delta)=-\tr K_2,\qquad
 \nabla_z^2\ln\Delta(W,W)=-\int_0^1\tr K_2(t)\,\frac{dt}{t}.
\]
The endpoint condition $A(1)=0$ is what identifies the second
derivative here with the Hessian.
\par
Recall that $\mathcal Q=R(\Wt,X)$ and $\Yv=\nabla_{\Wt}X=H\Wt$.
Their variations are
\begin{align*}
 \nabla_{\Wt}\mathcal Q
   &=(\nabla_{\Wt}R)(\Wt,X)+R(A,X)+R(\Wt,\Yv),\\
 \Nv:=\nabla_{\Wt}\Yv&=K_1\Wt+HA .
\end{align*}
Using $[\nabla_{\Wt},\nabla_X]E=[\mathcal Q,E]$ on endomorphisms,
we differentiate the equation for $K_1$ to obtain
\[
 DK_2+K_2H+HK_2-K_2=-S_2,
\]
where
\begin{align*}
 S_2&=2K_1^2+2[\mathcal Q,K_1]+[\nabla_{\Wt}\mathcal Q,H]\\
 &\quad+(\nabla^2_{\Wt\Wt}R+\nabla_AR)(\cdot,X)X\\
 &\quad+2(\nabla_{\Wt}R)(\cdot,\Yv)X+2(\nabla_{\Wt}R)(\cdot,X)\Yv\\
 &\quad+2R(\cdot,\Yv)\Yv+R(\cdot,\Nv)X+R(\cdot,X)\Nv .
\end{align*}
The transport operator is the same as at first order. Thus
Lemma~\ref{lem:closure} again reduces the problem to determining
$\Pi S_2$. We first identify the curvature components needed to
compute the fields in this source and then eliminate the transverse
derivatives of curvature.

\emph{Two identities for transverse derivatives.}
We write $+$ for $L$, $-$ for $\Lb$ and use lower-case Latin
indices $a,b,c$ for screen directions. In counting signatures we
include only the four curvature slots. We refer to $\mathcal R_+$
and $\mathcal R_-$ in the statement as the outgoing and incoming
data, respectively.
\par
A transverse derivative of a curvature component with an $L$ slot
can be eliminated in two ways, according to the other member of
the antisymmetric pair. For a pair $(+,a)$ the differential Bianchi
identity gives
\[
 \nabla_-R_{+aCD}=-\nabla_+R_{a-CD}-\nabla_aR_{-+CD}.
\]
For a pair $(+,-)$ we use the vacuum equation. The contracted
Bianchi identity gives $\nabla^pR_{p-CD}=0$, whence
\[
 \tfrac12\nabla_-R_{+-CD}+\tfrac12\nabla_+R_{--CD}
       -\sum_c\nabla_cR_{c-CD}=0,\qquad
 \nabla_-R_{+-CD}=2\sum_c\nabla_cR_{c-CD}.
\]
The middle term in the first equality vanishes by antisymmetry.
Pair symmetry allows us to apply either identity to the second
pair as well. These are identities for covariant tensor slots.
We may therefore differentiate them before evaluating in the
parallel frame. When we interchange two derivative slots we must
also account for the curvature products in the Ricci identity.
\par
\emph{The full first variation.}
The fields $H$, $\Wt$ and $\Yv=t\Wt'$ are determined by the Jacobi
equation with curvature endomorphism $R_X$, hence by outgoing data.
By Theorem~\ref{thm:A1} and its proof the same holds for $\Pi K_1$.
To handle $K_1^2$ we also need the downward entries of $K_1$.
\par
Every algebraic curvature term in $S_1$ has at least one $L$ slot,
so its signature is at least $-1$. The differentiated curvature
has two $L$ slots, one in each pair. Applying either identity above
to the first pair leaves an $L$ in the second pair. Thus even in
the downward entries we need at most signature $-1$ curvature and
its first tangential derivatives. The transport equation for $K_1$
is linear with coefficients determined by $H$. Consequently only
the downward entries can depend on $\bb$, this dependence is at
most linear, and no entry depends on $\ab$.
\par
\emph{The second variation field.}
Commuting covariant derivatives on the vector field $\Wt$ gives
\[
 DA=\Nv-\mathcal Q\Wt=HA+K_1\Wt-\mathcal Q\Wt,\qquad A(1)=0 .
\]
Solving backwards on $[t,1]$ shows that $A$ and $\Nv$ are at most
linear in the incoming data and independent of $\ab$. In fact their
$\Lb$ components depend only on outgoing data. The last row of $H$
has only its diagonal entry, and the last rows of $K_1$ and
$\mathcal Q$ consist entirely of upward entries.
\par
\emph{Products in the projected equation.}
For an upward entry $i\to j$ the free curvature slots
$(b_i,\hat b_j)$ have nonnegative total signature. Up to the choice
of screen indices they are
\[
 (a,b),\quad (+,-),\quad (-,+),\quad (+,a),\quad (a,+),\quad (+,+).
\]
The copy of $X=tL$ in $R(\cdot,\Nv)X+R(\cdot,X)\Nv$ therefore
ensures that the curvature coefficient of every component of $\Nv$
has nonnegative signature. The same argument applies to $R(A,X)$
in $[\nabla_{\Wt}\mathcal Q,H]$. In $(\nabla_A R)(\cdot,X)X$
only the screen block survives projection, and the first-order
Bianchi reduction applies.
\par
It remains to check that $K_1^2$ and $[\mathcal Q,K_1]$ cannot
introduce products of incoming data. In both $K_1$ and $\mathcal Q$
the terms involving incoming data lie strictly above the block
diagonal. The product of two strictly block upper-triangular
matrices is again strictly block upper-triangular, so $\Pi$ removes
every such quadratic term.
\par
\emph{A two-dimensional screen identity.}
The signature count alone still allows a transverse derivative
to introduce a derivative of $\ab$. To exclude this possibility
we use the dimension of the screen. Denote symmetric trace-free
projection in $a,b$
by $\mathsf P$, so
$\mathsf P M=(M+M^{\mathsf T})/2-\tfrac12\tr(M)I$.
For $M_{ab}=R_{a-+b}$ we have
\begin{equation}\label{eq:mixed-screen}
 \mathsf P M=0 .
\end{equation}
Indeed, contracting the first and last slots of $R$ gives
\[
 0=\Ric_{ab}=\tfrac12(M_{ab}+M_{ba})-\sum_c R_{cabc}.
\]
The last contraction is a multiple of $\delta_{ab}$, since a curvature
tensor on a two-dimensional space has only one independent component.
The same proof applies with any fixed derivative slots prefixed to $R$,
using $\nabla^j\Ric=0$. Thus we may project the curvature slots of
covariant derivatives directly, without differentiating a choice of
screen frame off the ray.
\par
\emph{Locating the extreme incoming component.}
We now show that only one term of $\Pi S_2$ contains $\ab$.
We first compute this term and then rule out the other possible
contributions, ending with the curvature Hessian.
\begin{enumerate}
\item \emph{The algebraic terms.} In $R(\Wt,\Yv)$ the two contracted slots are antisymmetric,
so their total signature is at least $-1$. In $2R(\cdot,\Yv)\Yv$
signature $-2$ requires both contracted slots to be $-$ and both
free slots to be screen directions. Indeed, for the other free pairs
of total signature zero a repeated $-$ in one antisymmetric pair
gives zero. The screen entry from $e_a$ to $e_b$ is then
\[
 -2(\Yv^-)^2 R_{a--b}=2(\Yv^-)^2\ab_{ab}.
\]
Since $HL=L$ and $H$ is self-adjoint, $(H\Wt)^-=\Wt^-$.
Also $\Yv=H\Wt=t\Wt'$ in the parallel frame. Hence
$t(\Wt^-)'=\Wt^-$ and $\Wt^-(1)=W^-$, giving
$\Yv^-=tW^-$. This proves \eqref{eq:extreme-source} for this insertion.
\item \emph{The derivative of $\mathcal Q$.}
In $(\nabla_{\Wt}R)(\Wt,X)$ the free pair $C,D$ has
nonnegative signature. If the derivative is transverse, apply the divergence
identity to the pair $(+,-)$ or the cyclic identity to $(+,a)$.
The resulting first pair has signature at least $-1$ in either case.
Lemma~\ref{lem:closure} therefore excludes $\ab$ from this bracket.
\item \emph{The mixed terms.} Consider together the two mixed terms with one $\Yv$ and one $X$
in the curvature slots of $\nabla_{\Wt}R$. Their initial curvature
signature is nonnegative. The cyclic rule lowers it by at most two
and the divergence rule by one. Thus only initial signature zero
with a transverse derivative needs attention. This requires
$\Yv$ in the $-$ direction and a free pair of total signature zero.
For the null diagonal entries the nonzero terms reduce, up to sign, to
\[
 \nabla_- R_{+-+-}=2\sum_c\nabla_cR_{c-+-}.
\]
For the screen entries the two terms occur with the same coefficient.
Their sum involves
$\nabla_-R_{a-+b}+\nabla_-R_{a+-b}$, the symmetric combination
in \eqref{eq:mixed-screen} by pair symmetry. Its trace-free part
vanishes. Its trace is determined by the null diagonal entries,
since the full trace is a derivative of Ricci. Thus taking the two terms together avoids introducing $\nabla_+\ab$.
\item \emph{The curvature Hessian.}
For the Hessian insertion a free $L$ gives zero by antisymmetry
with $X$, and a free $\Lb$ in any remaining entry makes it downward.
The screen block is symmetric and trace-free by pair symmetry and
$\nabla^2\Ric=0$. We work with $R_{+a+b}=-R_{a++b}$.
Write $T_{ij;\mathcal I}=(\nabla^2R)_{ij\mathcal I}$ with outer derivative $i$,
and $C_{ij;\mathcal I}=T_{ij;\mathcal I}-T_{ji;\mathcal I}$.
The order of the next two operations matters. We first project
the screen indices to remove the mixed curvature component, and
only then commute the remaining derivatives. Differentiating the
cyclic identity and applying \eqref{eq:mixed-screen}
before exchanging derivatives gives
\[
 T_{i-;+a+b}
 =-\mathsf P\big(T_{i+;a-+b}+T_{ia;-++b}\big)
 =-\mathsf P T_{ia;-++b}.
\]
If $i$ is tangent, the right side involves only tangential
derivatives of signature $1$ curvature. This also treats the opposite
order, since $T_{-i;+a+b}=T_{i-;+a+b}+C_{-i;+a+b}$.
\par
For two transverse derivatives, first write
\[
 T_{--;+a+b}=-\mathsf P\big(T_{a-;-++b}+C_{-a;-++b}\big).
\]
The remaining transverse derivative now acts on a component with
a null pair $(-,+)$. We can therefore use
$\nabla^pR_{p-+b}=0$. More explicitly,
\[
 0=\tfrac12 T_{a-;+-+b}+\tfrac12 T_{a+;--+b}
       -\sum_c T_{ac;c-+b}.
\]
The middle term vanishes by antisymmetry. We obtain
\begin{equation}\label{eq:projected-hessian}
 T_{--;+a+b}
 =\mathsf P\left(2\sum_c T_{ac;c-+b}-C_{-a;-++b}\right).
\end{equation}
The differentiated curvature on the right has signature zero.
\par
We must still check that the commutators introduced in these
exchanges do not contribute another term involving $\ab$. For $\mathcal I=(a_1,\ldots,a_4)$ let
$\mathcal I_\ell(q)$ denote the list with its $\ell$th slot replaced by $q$. The Ricci identity gives
\[
 C_{ij;\mathcal I}=-\sum_{\ell=1}^4\sum_{p,q}g^{pq}R_{ij a_\ell p}R_{\mathcal I_\ell(q)} .
\]
Since contracted slots have opposite weights, the two signatures
sum to $1+w(i)\ge1$ in $C_{-i;+a+b}$ for $i$ tangent, where
$w(+)=1$ and $w(c)=0$. Neither factor can have signature $-2$,
since its partner would have signature at least $3$.
In $C_{-a;-++b}$ the sum is zero, so at most one factor is incoming.
The slots $-$ and $a$ in the first factor exclude signature $2$.
If the last slot $b$ is replaced, the first factor can have signature
$-2$ for $p=-$, but then $q=+$ and the second factor is $R_{-+++}=0$.
Among nonvanishing products, signature $-2$ in the first factor
therefore requires replacement of the initial $-$ and contraction
over screen directions. The resulting term is
\[
 \sum_c R_{-a-c}R_{c++b}=-(\ab\,\alpha)_{ab}.
\]
For symmetric trace-free $2\times2$ matrices $A,B$,
$AB+BA=\tr(AB)I$, by polarising $A^2=\tfrac12\tr(A^2)I$.
Thus $\mathsf P(\ab\,\alpha)=0$. This removes the last possible
extreme component from \eqref{eq:projected-hessian}.
\end{enumerate}
In particular, every second curvature derivative retained above has
nonnegative curvature-slot signature. Signature $-1$ data require at
most one tangential derivative, and \eqref{eq:extreme-source} is the
only remaining forcing of signature $-2$.
\par
\emph{Regular transport and the trace.}
Apply the transport lemma of Section~\ref{sec:jacobi-determinant} to $K_2$. The evolution
$\mathcal U(t,s)$ depends only on $H$ and hence on outgoing data.
The unprojected equation gives $K_1=O(t^2)$ since $S_1=O(t^2)$.
Smooth dependence of the radial family and the fixed initial
point give $\Wt,A=O(t)$.
Each term of $S_2$ is $O(t^2)$ since $X,\Wt,\Yv,A,\Nv=O(t)$ and $K_1=O(t^2)$. Thus $Q_2=O(t^3)$ and $\tr Q_2/t^2$ is integrable.
\par
We have obtained the decomposition
\[
 F_2=F_0+F_\beta+F_\alpha,
\]
where $F_0$ depends only on outgoing data, $F_\beta$ is linear in
the signature $-1$ data and $F_\alpha$ is given by
\eqref{eq:extreme-source}. Since the evolution depends only on
outgoing data, the same decomposition passes through the transport
equation and the trace integral $-\int_0^1\tr Q_2(t)\,dt/t^2$.
The source $F_\alpha$ is confined to the trace-free screen block.
By Lemma~\ref{lem:coupling} its contribution to the trace must
therefore pass through the shear.
\par
The dimension of the screen enters twice in this reduction. First,
the mixed curvature block has vanishing symmetric trace-free part
by \eqref{eq:mixed-screen}. Applying this identity before commuting
derivatives removes the apparent derivatives of $\ab$. Secondly,
the symmetric product of two trace-free symmetric screen matrices
is a multiple of the identity. This eliminates the remaining
$\ab\,\alpha$ product from \eqref{eq:projected-hessian}.
\end{proof}

\begin{remark}[Locality and frames]\label{rem:frames}
In the parallel frame the source \eqref{eq:extreme-source} is pointwise
in $\ab$. Its contribution to the trace is nonlocal. At time $t$ the
screen equation has transported the forcing from the interval $[0,t]$,
and the resulting trace-free block is paired with $\chih(t)$.
The derivative counts refer to covariant tensor slots as in
Section~\ref{sec:prelim}. Converting them to ordinary derivatives of
components in a frame adapted to a sphere foliation introduces connection
terms (Remark~\ref{rem:parallel}).
\par
Even within the class of parallel frames, the decomposition depends on
the choice of complementary null direction. A null rotation fixing $L$
changes the representatives of the screen directions and can change
$\ab$. For the same ray and the same geometric vector $W$, the
contribution of \eqref{eq:extreme-source} can consequently change.
The sum of all contributions is the scalar $\nabla_z^2\ln\Delta(W,W)$
in every such frame. Appendix~\ref{sec:frame-wave} computes both quantities.
\end{remark}

The distinction between $\bb$ and $\ab$ is relevant to estimates
on outgoing null hypersurfaces. The curvature flux used by
Klainerman and Rodnianski~\cite{KRflux} controls the $L^2$ norms
of $\alpha,\beta,\rho,\sigma$ and $\bb$ on such a hypersurface.
It gives no corresponding bound for $\ab$. Theorem~\ref{thm:A2}
isolates the contribution of this last component in a fixed parallel
frame. It occurs without derivatives and only through its coupling
to the shear. The flux alone does not supply the tangential
derivatives in the theorem or control the restriction of curvature
to a single generator. 

\begin{corollary}[A shear-weighted endpoint estimate]\label{cor:shear}
Under the hypotheses of Theorem~\ref{thm:A2}, fix the parallel frame
with $L=\dot\gamma$ on $[0,1]$. Let $Q$ be the part of $Q_2$ driven
by the source $F_\alpha$ in \eqref{eq:extreme-source}, so that
\[
 Q'+\mathcal A(t)Q=-F_\alpha,\qquad Q(0)=0.
\]
The contribution of $\ab$ to the Hessian in this frame and reduction is
\[
 D_\alpha=-\int_0^1\frac{\tr Q(t)}{t^2}\,dt .
\]
With $E$ as in the transport lemma of Section~\ref{sec:jacobi-determinant} and $|\cdot|$
denoting the Frobenius norm on screen tensors, we have
\begin{align*}
 |D_\alpha|
 &\le 4E|W^-|^2\int_0^1(t^{-1}-1)\,|\chih(t)|
             \left(\int_0^t s^2|\ab(s)|\,ds\right)dt,\\
 |\nabla_z^2\ln\Delta(W,W)-D_\alpha|
 &\le 2E\int_0^1(s^{-1}-1)\|F_0(s)+F_\beta(s)\|\,ds .
\end{align*}
In particular, $D_\alpha=0$ if the generator is shear-free or if
$W$ is tangent to the cone at $z$.
\end{corollary}

\begin{proof}
\emph{Transport of the screen block.}
By \eqref{eq:extreme-source}, $F_\alpha$ is supported in the
trace-free part of the screen block. Lemma~\ref{lem:coupling}
therefore implies that all other blocks of $Q$ remain zero.
Applying the transport lemma on each interval $[s,t]$ gives
\[
 \|Q(t)\|\leq\int_0^t E(s,t)\|F_\alpha(s)\|\,ds
 =2|W^-|^2\int_0^t E(s,t)s^2|\ab(s)|\,ds.
\]
\emph{Transport of the trace.}
Put $h=\tr Q$ and $\widehat Q=Q_{ee}-\tfrac12hI$.
Since $\tr F_\alpha=0$, the screen equation gives
\[
 h'+t^{-1}\tr(B_{ee})h=-2\langle\chih,\widehat Q\rangle,
 \qquad h(0)=0 .
\]
The coefficient of $h$ has a geometric interpretation.
Writing $\Delta(t)=\Delta(\gamma(t),z')$ and using $B_{ee}=t\chi-I$,
we obtain from Section~\ref{sec:jacobi-determinant}
\[
 t^{-1}\tr B_{ee}=\tr\chi-\frac2t
       =-\frac{d}{dt}\ln\Delta(t).
\]
Multiplying the trace equation by $1/\Delta(t)$ and integrating gives
\[
 h(r)=-2\int_0^r\frac{\Delta(r)}{\Delta(t)}
              \langle\chih(t),\widehat Q(t)\rangle\,dt .
\]
The source at $s$ is transported to $t$ before being paired with
the shear. The trace is then transported from $t$ to $r$. Since
$|\tr B_{ee}|\leq 2\|B\|$, the two transport factors satisfy
\[
 \frac{\Delta(r)}{\Delta(t)}\,E(s,t)
 \leq E(t,r)E(s,t)=E(s,r)\leq E
 \qquad(0\leq s\leq t\leq r\leq1).
\]
Using $|\widehat Q(t)|\leq\|Q(t)\|$ in the trace formula now gives
\[
 |h(r)|\le4E|W^-|^2\int_0^r|\chih(t)|
        \left(\int_0^t s^2|\ab(s)|\,ds\right)dt .
\]
\emph{Integration along the generator.}
Integrating this bound against $dr/r^2$ and reversing the order
of integration produces the weight
\[
 \int_t^1\frac{dr}{r^2}=\frac1t-1.
\]
This proves the first estimate. For the remaining contribution we
apply the matrix estimate directly to $Q_2-Q$, whose source is
$F_0+F_\beta$. The bound $|\tr(Q_2-Q)|\le2\|Q_2-Q\|$ and the
same change of order give the second estimate. At the vertex
$\chih=O(t)$ and the sources are $O(t^2)$, so both integrals converge.
\end{proof}

For example, suppose that $|\chih(t)|\le\delta t$ and
$|\ab(t)|\le A_*$ along the generator. The inner integral in the
first estimate is at most $A_*t^3/3$. Hence
\[
 |D_\alpha|\le\frac43 E|W^-|^2\delta A_*
                 \int_0^1(1-t)t^3\,dt
             =\frac1{15}E|W^-|^2\delta A_* .
\]
In particular, if $\delta$ and $A_*$ are both $O(\varepsilon)$
while $E$ and $|W^-|$ remain bounded, this contribution is
$O(\varepsilon^2)$. The estimate concerns the term assigned to
$\ab$ in the chosen frame and gives no uniformity in the affine
length of the ray.

The tail gives a second reason to consider the Hessian of
$\ln\Delta$. The transport equation for the restriction of $V$ to
the cone involves the Lorentzian trace of this Hessian. What becomes
of $D_\alpha$ when we take the trace?

\begin{corollary}[Characteristic data for the tail]\label{cor:tail-trace}
Under the hypotheses of Theorem~\ref{thm:A2}, the term assigned to
$\ab$ in that theorem makes no contribution to $\Box_g U$ on the
cone, even when the shear is nonzero. In particular, in the local
Hadamard representation the restriction of $V$ to the cone can be
computed from $\mathcal R_+$, $\bb$ and its first tangential
covariant derivatives along the generators.
\end{corollary}
\begin{proof}
Fix $z'$ and differentiate in $z$. Since $U=\Delta^{1/2}$, we have
\[
 \frac{\Box_g U}{U}
 =\tfrac12\tr_g\nabla^2\ln\Delta
  +\tfrac14 g^{-1}(d\ln\Delta,d\ln\Delta).
\]
Theorem~\ref{thm:A1} applies to the last term. For the first, observe
that the only dependence of the source in \eqref{eq:extreme-source}
on $W$ is through $(W^-)^2$. The transport equation for $Q$ in
Corollary~\ref{cor:shear} is linear and its coefficients are
independent of $W$. Hence for some scalar $c$ independent of $W$,
\[
 D_\alpha(W)=c(W^-)^2=\tfrac14 c\,g(W,L)^2 .
\]
By polarisation the corresponding term in the Hessian is
$\tfrac14 c\,L^\flat\otimes L^\flat$. Its trace vanishes since
$g(L,L)=0$.
\par
In vacuum $\Pc_g U=\Box_g U$. Writing $D=\tfrac12\nabla\Gamma\cdot\nabla$
as in Section~\ref{sec:curved}, the transport equation for $v_0$
on the cone reduces, on division by $U$, to
\[
 4(D+1)(v_0/U)=-\frac{\Box_g U}{U}.
\]
Regularity at the vertex determines $v_0/U$ along each generator.
Since $U$ itself is determined by the Jacobi equation and $V=v_0$
on the cone, the result follows.
\end{proof}

\subsection{Geometric interpretation and examples}\label{sec:examples}

We illustrate the role of the shear and the dependence of
$D_\alpha$ on the parallel frame using the vacuum plane waves
of \cite{HarteDrivas,HarteTails},
\begin{equation}\label{eq:plane-metric}
 g=2\,du\,dv-dx_1^2-dx_2^2+A_{ij}(u)x^ix^j\,du^2,
 \qquad A^{\mathsf T}=A,\qquad \tr A=0 .
\end{equation}
Consider first the generator tangent to $L=\partial_v$ on
$x_1=x_2=0$. Since $\partial_v$ is parallel, the Jacobi fields
spread linearly and the shear vanishes. Yet in the frame with
$\Lb=2\partial_u$ and $e_i=\partial_{x_i}$ we have
$\ab_{ij}=4A_{ij}(u)$. Thus $D_\alpha$ vanishes even when the
extreme incoming curvature is nonzero.
\par
Now take a constant profile $A=\operatorname{diag}(k^2,-k^2)$
and consider the central ray tangent to $L=\partial_u$.
For $W=2\partial_v$ the full Hessian $\nabla_z^2\ln\Delta(W,W)$
vanishes. Nevertheless, for $k=2$ on the segment $0\leq u\leq1$,
a null rotation fixing $L$ can make $D_\alpha$ arbitrarily large.
The remaining terms cancel it exactly. Thus the shear coupling
describes how $\ab$ enters the calculation in a given frame,
while only the sum of the contributions gives the intrinsic
variation of the amplitude.
\par
Table~\ref{tab:frame-change} illustrates the redistribution of the
terms for a fixed direction with nonzero Hessian.
Appendix~\ref{app:examples} gives the calculations and checks the
coefficient in \eqref{eq:extreme-source} independently by expanding
the van Vleck determinant near the vertex.

\begin{remark}[Sharpness of the shear-weighted estimates]\label{rem:shear-sharp}
The same plane waves, now with the rotation fixed and $k$ tending
to zero, show that the constant $4$ in the first estimate of
Corollary~\ref{cor:shear} and the constant $1/15$ in the subsequent
small-shear bound are optimal for the stated norms and transport
factor. Appendix~\ref{app:sharp-shear} proves both assertions for
the contribution $D_\alpha$ in the chosen frame.
\end{remark}

\section{Weak vacuum fields}\label{sec:weak}

In Section~\ref{sec:vanvleck} we moved the endpoints while keeping
the metric fixed. We now perturb the Minkowski metric. For a
Minkowski Killing field or the scaling field, we show that under
the assumptions below the displacement of the light cone accounts
for the entire first-order weighted response.

\subsection{The first-order response in vacuum}\label{sec:weak-response}

Let $g=\eta+\varepsilon h_1$, where $h_1$ is a fixed smooth symmetric
two-tensor, and write $h=\varepsilon h_1$. For the pairs $(z,z')$
under consideration, suppose that the causal diamonds
$J_g^+(z')\cap J_g^-(z)$ lie in a fixed causally convex normal region
common to all sufficiently small $\varepsilon$, as in
Section~\ref{sec:curved}. All remainders are local and are understood
in the sense of distributions or after pairing with a fixed test
source. The implicit constants may depend on the region and the source.
\par
We first isolate the cancellation common to this section and
Section~\ref{sec:vacuum}.

\begin{vacuumlemma}
Let $\ell$ be a smooth metric variation at $\eta$ satisfying
$\delta\Ric[\ell]=0$ on a neighbourhood of the relevant causal
diamonds, including their interiors. Assume the smooth dependence
of the Hadamard coefficients described in Section~\ref{sec:curved}.
Then $U_*^\eta[\ell]=0$ for all nearby pairs whose connecting
segment lies in this neighbourhood, including pairs off the cone.
Moreover $V_*^\eta[\ell]=0$ in the interior of the forward cone
up to its boundary in the region under consideration.
\end{vacuumlemma}

\begin{proof}
\emph{The direct amplitude.}
Put $w=z-z'$ and $q=\eta(w,w)$. By Remark~\ref{rem:flat},
\[
 U_*^\eta[\ell](z,z')
 =\tfrac12\int_0^1s(1-s)\,\delta\Ric[\ell]_{z'+sw}(w,w)\,ds=0 .
\]
This identity holds for timelike and spacelike separations as well
as for null separations, wherever the segment lies in the vacuum
region.
\par
\emph{Vanishing of the first variation of the tail.}
Corollary~\ref{cor:tail-trace} removes the explicit contribution of
$\ab$ to the characteristic forcing in vacuum. At the flat metric
we can say more. The entire forcing has zero first variation, as
we see by using the vanishing of $U_*^\eta[\ell]$ off the cone. Since
$U^\eta=1$, we have
\[
 (\Pc U)_*^\eta[\ell]
 =\Box_\eta U_*^\eta[\ell]+(\Box_*^\eta[\ell])1-\tfrac16\delta R[\ell]=0 .
\]
Indeed, the wave operator of every metric annihilates constants,
and $\delta R[\ell]=0$ follows by tracing the linearised vacuum equation.
\par
To determine the characteristic data for $V_*^\eta[\ell]$, we
differentiate the first transport equation in the proof of the
local regularity lemma in Section~\ref{sec:curved}. At the flat
metric $v_0=0$ and $\Box_\eta q=8$. Thus along an affinely
parametrised generator $\gamma(s)=z'+sw$ we obtain
\[
 4\left(s\frac{d}{ds}+1\right)(v_0)_*^\eta[\ell](\gamma(s),z')=0 .
\]
It follows that $s(v_0)_*^\eta[\ell](\gamma(s),z')$ is constant,
and regularity at the vertex forces this constant to vanish.
On the cone $V$ agrees with $v_0$. Since both vanish identically
in Minkowski spacetime, the motion of the cone contributes nothing
when we differentiate this identity. Hence $V_*^\eta[\ell]$ has zero
characteristic data. Differentiating the interior equation gives
$\Box_\eta V_*^\eta[\ell]=0$.
Uniqueness for the characteristic problem
now gives $V_*^\eta[\ell]=0$.
\end{proof}

We now specialise to the commutator. On a neighbourhood of the causal diamonds,
we assume that $h_1$ satisfies the linearised vacuum equations
in transverse-traceless (TT) gauge. In Cartesian coordinates the
gauge conditions are
\[
 \partial^a(h_1)_{ab}=0,\qquad \eta^{ab}(h_1)_{ab}=0,
\]
where indices are raised with $\eta$. In this gauge
$\delta\Ric[h_1]=0$ reduces to $\Box_\eta(h_1)_{ab}=0$.
\par
Let $v$ be a Minkowski Killing field or the scaling field
$S=z^a\partial_a$. Then $\Lie_v\eta=2\lambda_0\eta$, where
$\lambda_0=0$ in the first case and $\lambda_0=1$ in the second.
The tensor
\[
 k=\Lie_vh-2\lambda_0h=\Lie_vg-2\lambda_0g
\]
measures the failure of the perturbed metric to transform with
the same conformal factor as the Minkowski metric. For instance,
$(\Lie_Sh)_{ab}=S(h_{ab})+2h_{ab}$, so for the scaling field
$k_{ab}=S(h_{ab})$.

\begin{proposition}[First-order displacement of the light cone]\label{prop:weak}
Write $w=z-z'$ and $q=\eta(w,w)$. Then
\[
 C_v f(z)=\frac1{2\pi}\int_{t'<t}
 \disp_k(z,z')\,\delta'(q)\,f(z')\,dz'+O(\varepsilon^2),
 \qquad
 \disp_k(z,z')=\int_0^1 k_{z'+sw}(w,w)\,ds .
\]
\end{proposition}

Chu and Starkman \cite{ChuStarkman} express the first variation of
the world function as a line integral of the metric perturbation
$h$ along the unperturbed geodesic. In the weighted commutator
the corresponding integral involves $k$, which measures how $h$
changes under the background symmetry.
\par
As in Section~\ref{sec:flat}, the straight-segment formula fixes the
extension of $\disp_k$ off the cone required by $\delta'(q)$.

\begin{proof}
\emph{Reduction to a flat metric variation.}
Since $\Lie_v\eta=2\lambda_0\eta$, we have $\Lie_vg=2\lambda_0g+k$.
Taking the Lie derivative of the contraction $\eta^{ab}h_{ab}$ yields
\[
 v(\tr_\eta h)=-2\lambda_0\tr_\eta h+\tr_\eta(\Lie_vh)=\tr_\eta k .
\]
The left side vanishes in TT gauge. Since $g^{-1}-\eta^{-1}=O(\varepsilon)$
and $k=O(\varepsilon)$, it follows that $\tr_g k=O(\varepsilon^2)$.
Tracing the equation for $\Lie_vg$ now gives
\[
 \lambda=\lambda_0+\tfrac18\tr_g k,\qquad
 \pih=k-\tfrac14(\tr_g k)g .
\]
By Theorem~\ref{thm:commutator} and smooth local dependence, the
response is therefore $G_*^\eta[k]+O(\varepsilon^2)$.
\par
\emph{Application of the vacuum cancellation lemma.}
We first check that $k$ also satisfies the linearised vacuum equations.
For a Killing field, invariance under Minkowski isometries gives
$\delta\Ric[\Lie_v h]=\Lie_v(\delta\Ric[h])=0$. For the scaling
field, each term in the flat linearised Ricci tensor contains
exactly two Cartesian derivatives with constant coefficients.
Since $[\partial_a,S]=\partial_a$, we obtain
$\delta\Ric[Sh]=(S+2)\delta\Ric[h]=0$.
The vacuum cancellation lemma now gives
$U_*^\eta[k]=V_*^\eta[k]=0$ on their respective domains. Finally, the variation of the volume
element vanishes since $\tr_\eta k=0$. Thus only the displacement
term in Proposition~\ref{prop:kernel} remains.
\end{proof}

\emph{The role of the gauge conditions.}
The lemma requires only the linearised vacuum equation.
We use $\tr_\eta h=0$
to deduce $\tr_\eta k=0$, which allows us to replace $\pih$ by
$k$ to first order and eliminates the variation of the volume
element in the direction $k$. Once the linearised vacuum equation
is assumed, the proof does not require the divergence condition.
\par
The Raychaudhuri equation explains the cancellation for $U$ on
the cone, as discussed in the introduction. The Jacobi calculation
extends it off the cone, where it is needed for the tail.

\subsection{A pointwise estimate}

We estimate the displacement term by the Kirchhoff calculation of
Section~\ref{sec:flat}. There is no trapezoidal error in
Proposition~\ref{prop:weak}. In Corollary~\ref{cor:flatbound} we
assumed that the transverse derivative of the deformation tensor
decays like $(1+t')^{-2}$. Here we allow the transverse derivative
of $k$ to decay at the same rate $(1+t')^{-1}$ as $k$ itself.
Integrating this slower decay along a generator gives the factor
$\ln((1+t)/(1+t-\rho))$ in the bound for $\rho|\bar n_k|$.
This accounts for the additional logarithm multiplying $G_0|f|$.
\par
Let $G_0$ denote the Minkowski propagator. As in
Corollary~\ref{cor:flatbound}, we evaluate $\Lb f$ separately on
each generator in the Kirchhoff integral $G_0|\Lb f|$.

\begin{corollary}[A pointwise estimate for weak vacuum fields]\label{cor:weak}
Under the assumptions of Proposition~\ref{prop:weak}, take $\varepsilon>0$
and let $z=(t,x)$
with $t\ge0$ and let $\supp f\subseteq\{t'\ge0\}$. On the truncated
past cone $z'=z-\rho L$, $0\le\rho\le t$, suppose that, with
$t'=t-\rho$,
\[
 |k(L,L)|,\quad |k(L,\Lb)|,\quad |(\partial_{\Lb}k)(L,L)|
 \leq\varepsilon(1+t')^{-1}.
\]
Then
\[
 |C_v f(z)|\le\varepsilon\left[\left(1+\tfrac14\ln(1+t)\right)G_0|f|+\tfrac14\ln(1+t)G_0|\Lb f|\right](z)+O(\varepsilon^2).
\]
This first-order estimate holds on a fixed common normal region.
The constant in $O(\varepsilon^2)$ may depend on the region and the test
source. No uniform remainder as $t\to\infty$ is asserted.
\end{corollary}
\begin{proof}
In the $\delta'$ calculation of Proposition~\ref{prop:kirchhoff}
replace $\pih$ by $k$ and denote the corresponding averages by
$\bar p_k$, $\bar m_k$ and $\bar n_k$. With $r=(1-s)\rho$,
\begin{align*}
 |\bar p_k-\bar m_k|&\le2\varepsilon,\qquad
 \rho|\bar p_k|\le\varepsilon\ln(1+t),\\
 \rho^2|\bar n_k|&\le\varepsilon\int_0^\rho
 \frac{r\,dr}{1+t-r}
 \le\varepsilon\rho\ln(1+t).
\end{align*}
Substituting these bounds in \eqref{eq:kirchhoff} with $\bar d=0$
and comparing with the Kirchhoff measure
$\rho\,d\rho\,d\omega/(4\pi)$ gives the estimate.
\end{proof}

\begin{remark}[Sufficient decay assumptions on the metric perturbation]
For fixed $v$ the decay hypotheses hold up to a constant if
$|(\mathcal Z^I h)(t',x')|\le\varepsilon(1+t')^{-1}$ for $|I|\le2$
throughout the truncated cone.
Here $\mathcal Z^I$ denotes products acting on Cartesian components,
including the identity for $|I|=0$, from the family
\[
 \mathcal Z=\{\partial_\mu,\ x_i\partial_j-x_j\partial_i,\
 t\partial_i+x_i\partial_t,\ S=t\partial_t+x\cdot\nabla_x\}.
\]
The translations, rotations and boosts commute with $\Box_\eta$.
Scaling satisfies $[\Box_\eta,S]=2\Box_\eta$.
Since the coefficients of $v$ are affine and the translations belong
to $\mathcal Z$, the components of $k$ and their first Cartesian
derivatives are constant linear combinations of components of
$\mathcal Z^Ih$ with $|I|\le2$.
\end{remark}

\section{An exact decomposition in normal coordinates}\label{sec:vacuum}
In Section~\ref{sec:weak} we considered vacuum perturbations of
Minkowski spacetime and vector fields generating isometries or
dilations of the background. We now consider a general smooth
metric and an arbitrary smooth vector field. Our aim is to
determine how the Kirchhoff representation of
Section~\ref{sec:flat} changes in this setting.
\par
The calculation in Minkowski spacetime relied on the quadratic
form of the squared interval. We recover this feature by introducing
normal coordinates centred at the observation event. In these
coordinates we obtain an exact formula consisting of a weighted
Kirchhoff integral and three additional terms. For a smooth family
of vacuum metrics through Minkowski spacetime, the weight has zero
first variation and all three additional terms vanish to first order.

\subsection{The Kirchhoff representation in normal coordinates}

Fix the observation event $z$ and let $f\in C_c^\infty(M)$.
Assume that there is a causally
convex open set $\mathcal U$ containing $J^-(z)\cap J^+(\supp f)$
such that $\exp_z$ maps a star-shaped open subset of $T_zM$
diffeomorphically onto $\mathcal U$. In particular, the past cone
of $z$ has no conjugate points or cut points in $\mathcal U$.
The distinction matters even in flat spacetime. On $\R\times T^3$
there are no conjugate points, yet distinct generators of a long
past cone meet and the propagator kernel is a sum over images.
\par
We assume that \eqref{eq:hadamard} holds on an open neighbourhood
in $M\times M$ of the pairs $(z,z')$ with
$z'\in J^-(z)\cap J^+(\supp f)$. This allows us to apply
$X_v=v\oplus v'$ to the two endpoints before fixing $z$ and
changing coordinates. For a family of metrics we require a common
such neighbourhood and choose the orthonormal frame at $z$ to
depend smoothly on the parameter.
\par
Choose the time axis of the frame to be future-directed and write
$z'=\exp_zY$. The geodesic $\gamma(s)=\exp_z(sY)$ joining $z$
to $z'$ has constant squared speed. Hence
\[
 \Gamma(z,\exp_zY)
 =\int_0^1 g_{\gamma(s)}(\dot\gamma(s),\dot\gamma(s))\,ds
 =g_z(Y,Y)=\eta(Y,Y).
\]
Thus the past light cone of $z$ is represented exactly by the past
Minkowski cone $Y=-\rho L$ in $T_zM$, where $L=(1,\omega)$,
$\omega\in S^2$ and $\rho\geq0$.
\par
In these coordinates the volume density and direct amplitude give
\[
 d\mu_g=\Delta^{-1}d^4Y,\qquad U=\Delta^{1/2},\qquad
 F:=U\Delta^{-1}=\Delta^{-1/2}.
\]
The first integral in Theorem~\ref{thm:vacuum} is the Kirchhoff
formula \eqref{eq:kirchhoff} with weight $F$ and with the deformation
tensor expressed in normal coordinates. The second arises when
the derivative of the delta distribution falls on $F$. The third
accounts for the change in the direct amplitude and the displacement
of the boundary of the tail. The last integral describes the change
in the tail in the interior of the cone.
\par
In the cone integrals below we evaluate the source at
$z'=\exp_z(-\rho L)$ and integrate over the part of the cone in the
chart. We compute $\bar p,\bar m,\bar n$ as in Section~\ref{sec:flat}
using the normal-coordinate components of $\pih$ along the radial
segment $Y(s)=-(1-s)\rho L$ from $z'$ to $z$. For each $\omega$ we use the constant
coordinate vectors $L=(1,\omega)$ and $\Lb=(1,-\omega)$.
The vector $L$ is tangent to the radial generator and hence
null with respect to $g$ along it. The vector $\Lb$ need not be
null away from the vertex. With $z$ fixed, $\Lb$ differentiates
in the source coordinates. In particular, in $\bar n$ it
differentiates the coordinate components of $\pih$. Finally, put
\[
 \bar d=\int_0^1s(1-s)(\nabla^2\lambda)(L,L)\,ds
\]
along the same segment.

\begin{theorem}[An exact Kirchhoff representation of the weighted commutator]\label{thm:vacuum}
Under the preceding hypotheses, for any smooth vector field $v$,
\begin{equation}\label{eq:normal-kirchhoff}
\begin{aligned}
 C_v f(z)
 &=\frac1{8\pi}\iint F\Big[\rho(\bar p-\bar m)f+
 \frac{\rho^2}2\big(\bar nf+\bar p\,\Lb f\big)+2\rho^3\bar df\Big]\,d\rho\,d\omega\\
 &\quad+\frac1{16\pi}\iint\rho^2\,\bar p\,(\Lb F)f\,d\rho\,d\omega\\
 &\quad+\frac1{4\pi}\iint F^2(X_v U+V\disp)f\,\rho\,d\rho\,d\omega\\
 &\quad+\frac1{2\pi}\int_{J^-(z)}\big(X_v V+(\lambda(z)+\lambda(z'))V\big)
 \theta(\Gamma)f\,d\mu_g .
\end{aligned}
\end{equation}
Suppose in addition that $g_\varepsilon$ is a smooth family of
vacuum metrics with $g_0=\eta$. Assume that the Hadamard coefficients
depend smoothly on the parameter and both endpoints on the common
region, with $V$ smooth up to the cone from its interior in the
varying normal coordinates. The local regularity lemma in
Section~\ref{sec:curved} gives this dependence on sufficiently
small common normal regions. For fixed $v$, on compact subsets
of the common region we have
\[
 \begin{aligned}
 F-1&=O(\varepsilon^2),\\
 \Lb F&=O(\varepsilon^2),\\
 X_vU+V\disp&=O(\varepsilon^2),\\
 X_vV+\big(\lambda(z)+\lambda(z')\big)V&=O(\varepsilon^2).
 \end{aligned}
\]
The first three estimates hold on the cone and the fourth in its
interior up to the cone.
\end{theorem}

The first two integrals in \eqref{eq:normal-kirchhoff} combine
by the product rule
\[
 F\Lb f+(\Lb F)f=\Lb(Ff).
\]
Together they give the Kirchhoff expression in
Proposition~\ref{prop:kirchhoff} applied to the weighted source
$Ff$, with the geometric coefficients computed in normal coordinates.
We separate them to distinguish the bound required for $F$ from
that required for its transverse derivative.

\begin{proof}
\emph{Reduction to the flat distributional calculation.}
Put $q=\eta(Y,Y)$. By Proposition~\ref{prop:kernel}, on the branch
$Y^0<0$ the part of the kernel supported on the cone, including
the volume density, is
\[
 \frac1{2\pi}\Big[F\disp\,\delta'(q)+
 F^2\big(X_v U-2\defect U+V\disp\big)\delta(q)\Big]\,d^4Y .
\]
Along the radial
geodesic from $z'$ to $z$ we have
$(\lambda\circ\gamma)''=\nabla^2\lambda(\dot\gamma,\dot\gamma)$,
so $\defect=-\tfrac{\rho^2}2\bar d$ on the cone. Since radial
geodesics are straight segments in the chart even off the cone,
the same segment formula as in Proposition~\ref{prop:flat}
determines $\disp$ and its transverse derivative.
\par
Put $Y=-aL-b\Lb$. For fixed $a>0$ we have
$\delta'(q)=(4a)^{-2}\delta'(b)$ and the polar factor is $2(a-b)^2$.
With the observation point fixed,
\[
 \partial_b(F\disp f)|_{b=0}
 = F\,\partial_b(\disp f)|_{b=0}-(\Lb F)\disp f|_{b=0}.
\]
The first term, together with differentiation of the polar factor,
gives the $\delta'$ part of \eqref{eq:kirchhoff} multiplied by $F$.
The negative sign in the action of $\delta'(b)$ cancels the minus sign
in the second term. Since $\disp|_{b=0}=a^2\bar p$, the latter contributes
\[
 \frac{1}{16\pi}\iint \rho^2\bar p\,(\Lb F)f\,d\rho\,d\omega .
\]
The term $-2\defect U$ in the delta coefficient supplies the weighted
trapezoidal error term in the first integral, since $\Delta^{-1}U=F$.
The remaining cone coefficient is integrated against the Kirchhoff
measure $\rho\,d\rho\,d\omega/(4\pi)$ with density $\Delta^{-1}$.
Finally, the interior term follows from the formula for $V_*[\pih]$
in Proposition~\ref{prop:kernel}. Lemma~\ref{lem:vertex} allows us to remove the
vertex cut-off as in the proof of that proposition.
\par
\emph{First variation about Minkowski space.}
The tangent to the vacuum family satisfies the linearised vacuum
equation. By the vacuum cancellation lemma of Section~\ref{sec:weak-response}, the
first variations of $U$ and $V$ vanish, and hence so does that of
$F=U^{-1}$. These identities hold for nearby pairs, so we can
differentiate them in the endpoints. The variation of the normal
coordinates contributes nothing since the background coefficients
$U=1$ and $V=0$ are constant. In particular, $\Lb F$, $X_vU$ and
$X_vV$ have zero first variation.
By smooth local dependence, Taylor's theorem gives the stated
quadratic bounds on fixed compact subsets. In particular, since
$\disp$ remains bounded there, $X_v U$ and $V\disp$ are each
$O(\varepsilon^2)$ separately.
\end{proof}

Thus, to first order in a vacuum perturbation, we can use the
Kirchhoff formula of Section~\ref{sec:flat} with the deformation
tensor and $\lambda$ computed for the perturbed metric in normal
coordinates. The commutator may still change at first order, since
both the tensor and its coordinate representation depend on the
metric. Here $v$ need not generate a conformal symmetry of the
background, and we impose no gauge condition on the perturbation.

To estimate the second and third integrals in
\eqref{eq:normal-kirchhoff}, we write
\[
 \Lb F=-\tfrac12F\,\Lb\ln\Delta,\qquad
 X_vU=\tfrac12U\,X_v\ln\Delta .
\]
Both derivatives on the right reduce to the endpoint derivatives
studied in Section~\ref{sec:vanvleck}. Indeed, by symmetry of
$\Delta$ we may interchange the endpoints when differentiating
in the source variable. In a convex normal neighbourhood,
Theorem~\ref{thm:A1} then expresses each endpoint derivative in
terms of curvature along the generator and first covariant
derivatives of curvature in directions tangent to the corresponding
null cone.

\subsection{A conditional pointwise estimate}

To transfer the estimate of Corollary~\ref{cor:flatbound} to a
curved spacetime we need bounds for the weight and the three
additional terms in Theorem~\ref{thm:vacuum}. The vacuum calculation motivates the following quadratic bounds.\par
Shift the normal time coordinate so that the observation event has
time $t\ge0$ and suppose that $f$ is supported at nonnegative
normal times. Define
\[
 \mathcal K_z(h)=\frac1{4\pi}\iint h(\exp_z(-\rho L))\,\rho\,d\rho\,d\omega
\]
on the part of the truncated cone $0\le\rho\le t$ in the chart.
The positivity of $\mathcal K_z$ follows from the flat Kirchhoff
measure. We require no sign condition on the tail.

\begin{corollary}[A conditional pointwise estimate in normal coordinates]\label{cor:vacuum}
Let $\varepsilon>0$. In the setting of the exact identity
\eqref{eq:normal-kirchhoff}, suppose that the bounds
of Corollary~\ref{cor:flatbound} hold in normal coordinates on the
truncated cone, with $\partial_L^2\lambda$ replaced by
$(\nabla^2\lambda)(L,L)$. Suppose also that on this cone
\[
 \begin{aligned}
 |F-1|&\le\varepsilon^2,\\
 |\Lb F|&\le\varepsilon^2,\\
 |X_v U|+|V\disp|&\le\varepsilon^2,
 \end{aligned}
\]
and that for a prescribed nonnegative weight $\psi$ on
$J^-(z)\cap J^+(\supp f)$,
\[
 |X_v V+(\lambda(z)+\lambda(z'))V|\le\varepsilon^2\psi .
\]
Then, with $C_\varepsilon=1+\varepsilon^2$,
\begin{align*}
|C_vf(z)|
&\le C_\varepsilon\varepsilon\left(\tfrac94 \mathcal K_z(|f|)+\tfrac14\ln(1+t)\mathcal K_z(|\Lb f|)\right)\\
&\quad+\varepsilon^2\left(C_\varepsilon^2+\tfrac{\varepsilon}{4}\ln(1+t)\right)\mathcal K_z(|f|)\\
&\quad+\frac{\varepsilon^2}{2\pi}\int_{J^-(z)}\psi|f|\,d\mu_g .
\end{align*}
\end{corollary}
\begin{proof}
The assumption on $F-1$ gives $|F|\le C_\varepsilon$. Applying the estimates of
Corollary~\ref{cor:flatbound} before integration, with the radial
Hessian of $\lambda$ in $\bar d$, bounds the first integral by
\[
 C_\varepsilon\varepsilon\left(\tfrac94 \mathcal K_z(|f|)
       +\tfrac14\ln(1+t)\mathcal K_z(|\Lb f|)\right).
\]
In the second integral, comparison with the Kirchhoff measure leaves
the factor $\rho|\bar p|/4$. The bound
$\rho|\bar p|\le\varepsilon\ln(1+t)$ together with
$|\Lb F|\le\varepsilon^2$ gives
$\varepsilon^3\ln(1+t)\mathcal K_z(|f|)/4$.
For the third integral the bound $\Delta^{-1}=F^2\le C_\varepsilon^2$ gives
$C_\varepsilon^2\varepsilon^2 \mathcal K_z(|f|)$. Applying the interior hypothesis and
$|\theta(\Gamma)|\le1$ to the last integral completes the estimate.
\end{proof}

For the interior term, a uniform quadratic estimate requires independent
control of the weighted integral of $|f|$. For instance, in common
coordinates one may take $\psi$ independent of $\varepsilon$ and bound
$\int_{J^-(z)}\psi|f|\,d\mu_g$ uniformly in $\varepsilon$.

\section{Estimates on long null cones and open problems}\label{sec:decay}

\subsection{From the local formula to a long-cone estimate}

The estimates on fixed compact sets in Theorem~\ref{thm:vacuum}
leave open how the bounds in Corollary~\ref{cor:vacuum} depend on the
length of the past cone. Even in Minkowski spacetime the coefficient
of the transverse source derivative can grow like
$\varepsilon\ln(1+t)$ (Remark~\ref{rem:flat-sharp}). Can we obtain
a uniform estimate on curved spacetimes with the same logarithmic loss?
\par
A bound for the focusing along each generator controls
$F=\Delta^{-1/2}$ but gives no immediate control of its transverse
derivative. For $\Lb F$ and $X_vU$, Proposition~\ref{prop:first-bound}
reduces the problem to bounding the curvature source terms in
Theorem~\ref{thm:main-amplitude} and the transport factor $E$.
By Proposition~\ref{prop:transport-factor}, it suffices for the latter
that a weighted curvature integral be small. The tail requires a separate estimate over the
causal diamond.
\par
We begin with the focusing itself. In a linearised vacuum model on
straight rays, a single weighted curvature integral controls both
the quadratic change in $\ln\Delta$ due to shear and the linear
change in the screen Jacobi map.

\subsection{A model for curvature decay along a generator}

\emph{Decay in a radial null frame.}
Our model for Corollary~\ref{cor:vacuum} is motivated by the null
asymptotics of Christodoulou and Klainerman
\cite[Ch.~17, Conclusions~17.0.1--17.0.4]{CK}.
For strong and weak peeling under different assumptions on the initial
data see Klainerman and Nicol\`o \cite[Thms.~1.1 and~1.2]{KN}.
In the Christodoulou--Klainerman regime, as summarised in
\cite[Sec.~2.3]{Toala}, $r\ab$ and $r^2\bb$ have
limits decaying like $(1+|u|)^{-5/2}$ and $(1+|u|)^{-3/2}$, $r^3\rho$ and $r^3\sigma$ have limits, and
$|\alpha|,|\beta|=O(r^{-7/2})$. We use the envelopes
\[
\begin{aligned}
 |\alpha|,|\beta|&\lesssim\varepsilon\tau_+^{-7/2},&
 |\rho|,|\sigma|&\lesssim\varepsilon\tau_+^{-3},\\
 |\bb|&\lesssim\varepsilon\tau_+^{-2}\tau_-^{-3/2},&
 |\ab|&\lesssim\varepsilon\tau_+^{-1}\tau_-^{-5/2},
\end{aligned}
\]
where $\tau_\pm=1+|t\pm r|$. We impose these bounds throughout
the region traversed by the rays. In particular, the powers of
$\tau_+$ prescribe decay in the interior which does not follow
from the stated asymptotics at null infinity alone.
\par
\emph{Dependence on the direction of the ray.}
The component $\ab$ has the slowest decay in $r$ at fixed retarded
time. Its contribution to the shear depends on the angle between
the generator and the radial direction. Let $L=(1,\omega)$ be the
future-directed tangent to a generator of the past cone and let
$\theta$ be the angle between $\omega$ and the outward radial
direction. The curvature component entering the shear equation
satisfies
\[
|\alpha_L|\lesssim c_+^2|\alpha|+c_+\sin\theta|\beta|+(c_+c_-+\sin^2\theta)(|\rho|+|\sigma|)+c_-\sin\theta|\bb|+c_-^2|\ab|,
\]
where $c_+=(1+\cos\theta)/2$, $c_-=(1-\cos\theta)/2$ and $\sin^2\theta=4c_+c_-$. For $\omega=\cos\theta\,e_r+\sin\theta\,e_1$, choose the rotated screen vector $e_\theta=\cos\theta\,e_1-\sin\theta\,e_r$. In the radial frame the $\Lb\wedge e_1$ coefficient of $L\wedge e_\theta$ is $c_-\cos\theta-\sin^2\theta/2=-c_-$, and that of $\Lb\wedge e_2$ in $L\wedge e_2$ is $c_-$. Thus the coefficient of $\ab$ is bounded by a constant
times $c_-^2=\sin^4(\theta/2)$. It vanishes to fourth order as
the direction of the ray approaches the outgoing radial direction.
For an incoming radial ray this angular factor equals one.
\par
\emph{Focusing and distortion of a bundle of rays.}
We compare the change in the cross-sectional area of a bundle of
rays with the change in its screen Jacobi map. Write $\vartheta=2/s-\tr\chi$ along an affinely
parametrised vacuum generator. The exact equations give
\[
 \vartheta'+2\vartheta/s=|\chih|^2+\vartheta^2/2,\qquad (\ln\Delta)'=\vartheta .
\]
At the flat metric $\vartheta$ has zero first variation. Denote by
$\alpha_{L,1}$ and $\chih_1$ the terms of order $\varepsilon$
in the tidal curvature and shear, respectively, and by $\ell_2$
the term of order $\varepsilon^2$ in $\ln\Delta$. We include the
factors $\varepsilon$ and $\varepsilon^2$ in these terms.
Integration from the vertex gives
\[
 \ell_2(\ell)=\int_0^\ell \xi^2|\chih_1(\xi)|^2
 (\xi^{-1}-\ell^{-1})\,d\xi,\qquad
 |\chih_1(s)|\le s^{-2}\int_0^s\xi^2|\alpha_{L,1}(\xi)|\,d\xi .
\]
Thus the leading change in $\ln\Delta$ is quadratic in the
perturbation. To see the distortion already present at first order,
we measure the deviation from the identity of
the normalised Jacobi map on the screen $L^\perp/\operatorname{span}(L)$.
In a parallel screen basis let $J_e''=-\alpha_L J_e$,
$J_e(0)=0$, $J_e'(0)=I$ and put $B_e(s)=J_e(s)/s$.
The full normalised Jacobi map preserves the null flag, since
$R_L L=0$ and $R_L$ has image in $L^\perp$. Its diagonal blocks
are $1,B_e,1$, so its determinant is $\det B_e$. The screen equation
alone need not control the off-diagonal blocks.
\par
At the flat metric $J_e(s)=sI$. Integrating the linearised equation
twice with zero initial data gives
\[
 (B_e-I)_{\rm lin}(\ell)=-\int_0^\ell
 \frac{(\ell-\xi)\xi}{\ell}\,\alpha_{L,1}(\xi)\,d\xi .
\]
Taking norms under the integral gives the model bound. Its weight
is small near the distant endpoint even when the curvature there is
appreciable.
\par

\subsection{Uniform estimates in the linearised model}

The weight in the Jacobi integral also controls the quadratic
change in focusing. To see this, fix an observation event
$(T,R_p\hat z)$, where $T>0$, $R_p\geq0$ and $\hat z\in S^2$,
and consider the straight rays
\[
 (t,x)=(T-s,R_p\hat z-s\omega),\qquad 0\le s\le T,\quad \omega\in S^2.
\]
Here $s$ increases towards the past. The tangent is $-L$, and
$R(-L,e_a,-L,e_b)=R(L,e_a,L,e_b)$, so this choice of orientation
leaves the tidal curvature unchanged. Along each ray put
\[
 w_T(s)=\frac{s(T-s)}{T},\qquad
 A(s)=|\alpha_{L,1}(s)|,\qquad
 \mathcal M(T)=\int_0^T w_T(s)A(s)\,ds .
\]

\begin{proposition}[Uniform estimates along straight null rays]\label{prop:straight-rays}
For the linearised screen Jacobi map and the quadratic focusing
term we have
\[
 \|(B_e-I)_{\rm lin}(T)\|\leq\mathcal M(T),\qquad
 0\leq\ell_2(T)\leq\tfrac12\mathcal M(T)^2 .
\]
If the radial components of the linearised curvature satisfy
the decay bounds of the preceding subsection, then
$\mathcal M(T)\lesssim\varepsilon$ uniformly in $T$, $R_p$
and $\omega$. In particular,
\[
 \|(B_e-I)_{\rm lin}(T)\|\lesssim\varepsilon,\qquad
 \ell_2(T)\lesssim\varepsilon^2 .
\]
\end{proposition}

\begin{proof}
The estimate for the Jacobi map follows by taking norms in its
integral representation. Substituting the bound for the shear
into the expression for $\ell_2$ gives
\[
 0\leq\ell_2(T)\leq
 \int_0^T\frac{1-s/T}{s^3}
 \left(\int_0^s \xi^2 A(\xi)\,d\xi\right)^2 ds .
\]
Expanding the square and interchanging the order of integration,
we obtain a double integral of $A(\xi)A(\eta)$ over $[0,T]^2$
with symmetric kernel
\[
 K_T(\xi,\eta)=\xi^2\eta^2
 \int_{\max(\xi,\eta)}^T\frac{1-s/T}{s^3}\,ds .
\]
For $0<\xi\leq\eta\leq T$ we have
\[
 K_T(\xi,\eta)=\tfrac12\xi^2(1-\eta/T)^2
 \leq\tfrac12 w_T(\xi)w_T(\eta),
\]
since $\xi(1-\eta/T)\leq\eta(1-\xi/T)$. Symmetry gives the
same bound on the other half of the square. This proves the
estimate for $\ell_2$.
\par
It remains to bound $\mathcal M(T)$. Put $r=|x|$ and $u=t-r$.
Since $w_T(s)\leq t$ and $\tau_+\geq1+t$, the contribution
of the radial components $\alpha,\beta,\rho,\sigma$ to the
integral is bounded by a constant times
\[
 \varepsilon\int_0^T\frac{t}{(1+t)^3}\,dt\lesssim\varepsilon .
\]
For the two incoming components we use the angular factors in
the estimate for $\alpha_L$. Along the ray, wherever $r>0$,
\[
 \frac{dr}{ds}=-\cos\theta,\qquad
 \frac{du}{ds}=-1+\cos\theta=-2c_- .
\]
Thus the factor $c_-$ supplies the change of variables from
affine parameter to retarded time. In fact, $u$ is absolutely
continuous and nonincreasing, so for $p>1$,
\[
 \int_0^T c_-(s)(1+|u(s)|)^{-p}\,ds
 =\tfrac12\int_{u(T)}^{u(0)}(1+|u|)^{-p}\,du
 \leq\frac1{p-1}.
\]
This identity also covers radial rays on which $u$ is constant
over part of the interval. Since $w_T\leq\tau_+$, the contributions
of $\bb$ and $\ab$ are bounded, respectively, by constant multiples of
\[
 \varepsilon\int_0^T c_-\tau_-^{-3/2}\,ds,\qquad
 \varepsilon\int_0^T c_-^2\tau_-^{-5/2}\,ds .
\]
Both are $O(\varepsilon)$, since $0\leq c_-\leq1$.
\end{proof}

\emph{Numerical comparison.}
For Table~\ref{tab:survey} we set the implicit constants in the
radial decay and angular estimates equal to one. The entries illustrate
the dependence of the resulting scalar model on observation time.
Since the angular estimate holds only up to a multiplicative constant,
they give no numerical upper bounds for general vacuum curvature.
Appendix~\ref{app:survey} describes the quadrature checks.

\begin{table}[htbp]
\centering
\caption{Sampled maxima of the scalar model integrals for focusing and Jacobi distortion, divided by $\varepsilon^2$ and $\varepsilon$, respectively, with step $1/32$.}\label{tab:survey}
\begin{tabular}{rcccc}
\toprule
$T$ & $R_p=0$ & $R_p=T/2$ & $R_p=0.9T$ & $R_p=T-1$\\
\midrule
10 & 0.0076 / 0.142 & 0.0191 / 0.245 & 0.0262 / 0.301 & 0.0262 / 0.301\\
100 & 0.0129 / 0.165 & 0.0282 / 0.248 & 0.0437 / 0.340 & 0.0331 / 0.336\\
1000 & 0.0138 / 0.167 & 0.0309 / 0.250 & 0.0481 / 0.316 & 0.0335 / 0.340\\
10000 & 0.0139 / 0.167 & 0.0313 / 0.250 & 0.0500 / 0.317 & 0.0340 / 0.341\\
\bottomrule
\end{tabular}
\end{table}

The sampled maxima remain of comparable size as $T$ increases. For curved generators
one could retain the same weight in the Volterra equation for the
normalised Jacobi map. By Proposition~\ref{prop:transport-factor},
smallness of the weighted integral of the full curvature endomorphism
also controls $E$. Excluding cut points requires separate control
\cite{HarteDrivas}.

\subsection{Open problems}

\begin{enumerate}
\item \emph{The full commutator on long cones.}
Under what geometric and decay assumptions does the estimate of
Corollary~\ref{cor:vacuum} hold with constants independent of the
observation time and with the logarithmic loss of
Corollary~\ref{cor:flatbound}? For the interior term, one concrete
target is to find $p>0$ and a weight $\psi$ satisfying the hypothesis
of Corollary~\ref{cor:vacuum} for which
\[
 \int_{J^-(z)}\psi(z,z')\,|f(z')|\,d\mu_g(z')
 \le C\sup_{z'\in J^-(z)\cap\supp f}(1+t')^p|f(z')|,
\]
where $t'$ is the normal time of the source event and $C$ is
independent of the observation time and the perturbation parameter.
Here we allow the weight to depend on the observation event.
\par
To extend the straight-ray argument
to curved generators, one must control the relation between affine
parameter and retarded time. A further difficulty arises when $v$
grows along the cone. Bounds for the individual endpoint derivatives
of $U$ must then be strong enough to control their contraction
with $v$ at both endpoints in $X_vU$, unless one can exploit
cancellation between the two terms. One also needs estimates for
the deformation tensor in normal coordinates.

\item \emph{The tail.}
Find conditions on the curvature and its derivatives which
control $V\disp$ on the cone and give a bound for the integral
of $X_vV+(\lambda(z)+\lambda(z'))V$ against the source throughout
the causal diamond. The vacuum cancellation lemma of
Section~\ref{sec:weak-response} leaves open how the quadratic
contribution accumulates as the diamond grows.

\item \emph{Losses in harmonic gauge.}
Determine how the factor $(1+t)^{C\varepsilon}$ appearing in
harmonic gauge estimates \cite{LR} affects the coefficients of
$f$ and $\Lb f$ in \eqref{eq:normal-kirchhoff}. In particular,
can the integration along the generators reduce this loss?

\item \emph{Lower regularity.}
Determine which endpoint estimates in Section~\ref{sec:vanvleck}
can be obtained from curvature flux bounds. The bounded $L^2$
curvature theorem \cite{KRS}, estimates for null geometry in terms
of flux \cite{KRflux} and null injectivity estimates \cite{KRinj}
provide different geometric inputs. The issue for
Theorem~\ref{thm:A1} is how to control the tangential derivatives
of curvature that remain in the transport equations.

\item \emph{Null generators in Kerr spacetime.}
Evaluate the second endpoint variation on generic Kerr generators
before the first conjugate point. Compare the contribution of
$\ab$ in a fixed parallel frame with the shear-weighted bound
of Corollary~\ref{cor:shear}.
\end{enumerate}

\par\medskip\noindent\textbf{Use of AI tools.}
During the preparation of this article, the author used Claude
Opus 5.5 (Anthropic) and GPT-6.2 Astra (OpenAI, accessed through ChatGPT)
to assist with drafting and revising the text, developing and testing the numerical and symbolic calculations, restructuring and writing
out proofs, preparing the TikZ figures,
and checking bibliographic details and citations against the sources.
All AI-assisted material was reviewed and edited by the author, who
takes full responsibility for the content of the article.

\appendix

\section{An estimate for the first endpoint derivative}\label{app:transport}

Theorem~\ref{thm:A1} identifies the curvature data which determine
the first endpoint derivative of $\ln\Delta$. We now separate the
size of the projected curvature source from the growth of the
transport equation. We then give a sufficient condition on the
curvature along the ray for the transport factor to remain bounded.

\subsection{A bound from the reduced curvature source}\label{app:bound}

Under the hypotheses of Theorem~\ref{thm:A1}, use the parallel
frame normalised by $L=\dot\gamma$ on $[0,1]$ as in
Corollary~\ref{cor:shear}. Let $\Pi$ retain the upward entries,
put $B=H-I$ and use the Euclidean Frobenius norm in this frame.
Recall that
\[
 E=\exp\left(2\int_0^1\|B(t)\|\,\frac{dt}{t}\right)
\]
is finite since $B=O(t^2)$ at the vertex.

Let $R_+$ be the array of curvature components of nonnegative
curvature-slot signature in this frame, and let
$(\nabla_{\rm tan}R)_+$ denote the corresponding components of
$\nabla R$ with
derivative slot tangent to the cone. These are the terms of orders
zero and one in $\mathcal R_+$ of Theorem~\ref{thm:A2}.

\begin{proposition}[An estimate for the first endpoint derivative]\label{prop:first-bound}
With $S_1$, $\Wt$ and $\Yv=H\Wt$ as in the proof of Theorem~\ref{thm:A1},
we have
\begin{equation}\label{eq:first-bound}
 |W\ln\Delta|\leq 2E\int_0^1(s^{-1}-1)\,\|\Pi S_1(s)\|\,ds .
\end{equation}
The projected source satisfies
\[
 \|\Pi S_1\|\lesssim |X|^2|\Wt|\,|(\nabla_{\rm tan}R)_+|
      +|X|\bigl(|\Yv|+\|H\|\,|\Wt|\bigr)|R_+|.
\]
All norms refer to the same frame and the implicit constant is dimensional.
\end{proposition}

\begin{proof}
By the transport lemma of Section~\ref{sec:jacobi-determinant},
$\|Q_1(t)\|\le E\int_0^t\|\Pi S_1(s)\|\,ds$.
Since $\Pi$ retains the diagonal, $|\tr K_1|\leq2\|\Pi K_1\|$.
Integrating the trace and changing the
order of integration gives
\[
 |W\ln\Delta|\leq 2E\int_0^1\frac{dt}{t^2}
 \int_0^t\|\Pi S_1(s)\|\,ds
 =2E\int_0^1(s^{-1}-1)\|\Pi S_1(s)\|\,ds .
\]
For the source estimate, the two terms in $S_1$ containing $\Yv$
each contain one copy of $X$, and $\Pi[\mathcal Q,H]$ depends
only on $\Pi\mathcal Q$ and $H$. The differentiated curvature
term contains two copies of $X$. Applying the Bianchi reduction
of Theorem~\ref{thm:A1} to its screen block and taking norms gives
the second estimate.
\end{proof}

The weight in \eqref{eq:first-bound} comes from integrating
$t^{-2}$ over $[s,1]$. It vanishes linearly at the far endpoint.
At the vertex, $X=t\dot\gamma$, $\Wt(0)=0$ and $H=I+O(t^2)$, so
$X,\Wt,\Yv$ are all $O(t)$. Hence $\|\Pi S_1(t)\|=O(t^2)$,
which compensates for the singularity of the weight.

\subsection{The Jacobi weight and the transport factor}

The weight in Proposition~\ref{prop:straight-rays} also occurs in
a sufficient condition for bounding $E$. Here we need the full
curvature endomorphism $\mathcal R(t)Y=R(Y,\dot\gamma)\dot\gamma$,
since the screen equation alone does not control the off-diagonal
blocks of the Jacobi map. In the same parallel frame put
\[
 \mu(t)=\int_0^t \frac{s(t-s)}{t}\|\mathcal R(s)\|\,ds
 \quad(0<t\leq1),\qquad \mu(0)=0 .
\]

\begin{proposition}[A sufficient curvature bound for the transport factor]\label{prop:transport-factor}
If $\mu(1)<1$, then
\[
 E\leq \frac{1}{(1-\mu(1))^2}.
\]
\end{proposition}

\begin{proof}
Let $J''=-\mathcal R J$, $J(0)=0$ and $J'(0)=I$. Put
$N(t)=J(t)/t$ and $N(0)=I$. The absence of conjugate points
ensures that $N(t)$ is invertible. Since
$(t^2N')'=-t^2\mathcal R N$, we have
\[
 N'(r)=-\frac1{r^2}\int_0^r s^2\mathcal R(s)N(s)\,ds,\qquad
 \mu'(r)=\frac1{r^2}\int_0^r s^2\|\mathcal R(s)\|\,ds .
\]
In particular $\mu$ is nondecreasing.
\par
To estimate $B(t)=tN'(t)N(t)^{-1}$ we keep the two Jacobi
factors together. For fixed $t>0$ put
\[
 D_t=\sup_{0\leq s\leq t}\|N(s)N(t)^{-1}\|_{\rm op}.
\]
Using the Frobenius norm on the left and the Euclidean operator
norm in $D_t$ gives, for $0<r\leq t$,
\[
 \|N'(r)N(t)^{-1}\|\leq \mu'(r)D_t .
\]
Integrating from $s$ to $t$ and using that the operator norm is
bounded by the Frobenius norm, we obtain
\[
 \|N(s)N(t)^{-1}-I\|_{\rm op}
 \leq \big(\mu(t)-\mu(s)\big)D_t .
\]
Thus $D_t\leq1+\mu(t)D_t$, whence $D_t\leq(1-\mu(t))^{-1}$.
Taking $r=t$ in the derivative estimate and integrating yields
\[
 \int_0^1\|B(t)\|\,\frac{dt}{t}
 \leq\int_0^1\frac{\mu'(t)}{1-\mu(t)}\,dt
 =-\ln(1-\mu(1)).
\]
The definition of $E$ gives the result.
\end{proof}

The weight vanishes at both endpoints. In particular, curvature
near the far endpoint contributes less than it would to the
integral of $s\|\mathcal R(s)\|$ alone. Uniform smallness of
$\mu(1)$ on a family of rays remains an additional hypothesis.

\section{Local expansions and plane-wave examples}\label{app:examples}

We check the coefficient of $\ab$ in Theorem~\ref{thm:A2}
by comparing the transport equation with a local expansion of
$\ln\Delta$. We then compute the two examples in
Section~\ref{sec:examples} and use the second to prove sharpness
of the two constants in Corollary~\ref{cor:shear}.

\subsection{The quartic expansion of the van Vleck determinant in vacuum}\label{sec:boost}
Let $X$ be the radial tangent at the endpoint and put
$\mathcal E(X)_{\mu\nu}=R_{\mu\alpha\nu\beta}X^\alpha X^\beta$,
raising one index to take the trace of its square. In vacuum,
\[
 \ln\Delta=\frac1{180}\tr\big(\mathcal E(X)^2\big)+O(|X|^5),
\]
where $|X|$ is measured in a fixed smooth frame. To see why the
expansion begins at fourth order, set $R_0=R_{\dot\gamma(0)}$
in a parallel frame along a radial geodesic. The Jacobi equation gives
$J(t)/t=I-t^2R_0/6+O(t^3)$. Substituting this expression back into
$J''=-R_{\dot\gamma}J$ gives the quadratic curvature term
$t^4R_0^2/120$ in $J(t)/t$. All terms linear in curvature and its
derivatives have zero trace since $\Ric=0$. Thus expansion of
$-\ln\det(J(t)/t)$ gives
\[
 \ln\Delta(\gamma(t),z')
 =t^4\left(\frac1{72}-\frac1{120}\right)\tr(R_0^2)+O(t^5).
\]
Here $1/72$ comes from the quadratic term in the logarithm.
Evaluating the curvature at the endpoint instead of the vertex
changes the quartic term by $O(t^5)$.
\par
To identify the curvature components entering successive transverse
derivatives, we evaluate the quartic polynomial at $X=L+\tau\Lb$.
Here $\tau$ varies the direction at a fixed point. Write
$E_{AB}=R(b_A,X,b_B,X)$ in the null frame, with $+$ denoting
$L$ and $-$ denoting $\Lb$. Put $d=E_{--}$, $p_a=E_{-a}$ and
$C_{ab}=E_{ab}$ for screen indices $a,b$.
Since $E_{+A}=-\tau E_{-A}$, raising indices with
$g^{+-}=1/2$ and $g^{ab}=-\delta^{ab}$ gives
\[
 \tr(\mathcal E(X)^2)=\tr(C^2)+2\tau|p|^2+\tau^2d^2 .
\]
By Table~\ref{tab:null-frame},
\[
 d=4\rho,\qquad p=-2\beta+2\tau\bb,\qquad
 C=\alpha+\tau M+\tau^2\ab .
\]
The mixed coefficient satisfies
\[
 M_{ab}=R_{a+b-}+R_{a-b+}
       =-(R_{a-+b}+R_{b-+a})=-2\sum_cR_{cabc}.
\]
The last equality follows from $\Ric_{ab}=0$ as in the proof of
\eqref{eq:mixed-screen}. Thus $M$ is scalar on the two-dimensional
screen. Since $\mathcal E(X)$ has zero trace in vacuum,
$\tr C=E_{+-}=-\tau d$, and hence $M=-2\rho I$.
Substitution gives
\begin{equation}\label{eq:quartic-components}
\begin{aligned}
 \tr(\mathcal E(L+\tau\Lb)^2)
 &=|\alpha|^2+8\tau|\beta|^2\\
 &\quad+\tau^2\big(2\langle\alpha,\ab\rangle
              -16\beta\cdot\bb+24\rho^2\big)\\
 &\quad+8\tau^3|\bb|^2+\tau^4|\ab|^2 .
\end{aligned}
\end{equation}
In this polynomial the first transverse derivative contains no
incoming curvature component. The first occurrence of $\ab$ is
at second order, paired with $\alpha$, while $|\ab|^2$ appears
only at fourth order. The cubic term comes entirely from
$2\tau|p|^2$, since $\tr(M\ab)=0$.

\begin{remark}[Total signature]
The absence of incoming components at first order and the mixed
product at second order suggest asking how much negative signature
can occur as the order of differentiation increases.
Theorem~\ref{thm:A2} controls the number of incoming factors in the
second variation. A bound on their total signature at higher orders
would be a different assertion. For example, the cubic term
$|\bb|^2$ has total signature $-2$, so a lower bound of
$-\lfloor j/2\rfloor$ at order $j$ already fails for this polynomial
when $j=3$. This calculation leaves open what other representations
of higher endpoint derivatives might achieve.
\end{remark}

\subsection{The extreme incoming contribution on a short ray}\label{app:short}
We compare the coefficient in \eqref{eq:extreme-source} with the
mixed product in \eqref{eq:quartic-components}. To shorten the
ray while keeping the endpoint direction fixed, we distinguish
a reference frame from the frame normalised by $L=\dot\gamma$.
The latter changes with the length parameter $\ell$.
Fix a reference frame $(L_0,e_1,e_2,N_0)$ at $z'$ with
$g(L_0,N_0)=2$ and put $\gamma(t)=\exp_{z'}(t\ell L_0)$ for
$0\le t\le1$ and small $\ell>0$. Let $W$ be the parallel translate
of $N_0$. In the normalised frame $L=\ell L_0$, $\Lb=N_0/\ell$
we have $W^-=\ell$. Denoting the reference components by
$\alpha_0,\ab_0$, we obtain $(W^-)^2\ab=\ab_0$ and $\alpha=\ell^2\alpha_0$.
In the parallel frame the screen block of $R(\cdot,L)L$ is $\alpha$.
The Jacobi expansion and the equation for the part $Q$ driven by
$F_\alpha$ in Corollary~\ref{cor:shear} give
\[
 \chih(t)=-\tfrac13\ell^2t\,\alpha_0(0)+O(\ell^3t^2),\qquad
 Q_{ee}(t)=-\tfrac23 t^3\ab_0(0)+O(\ell t^4).
\]
Indeed, $B_{ee}=H_{ee}-I=O(\ell^2t^2)$ and the leading term of $Q_{ee}$ is
the integral of $-2s^2\ab_0(0)$ from $0$ to $t$.
The scalar equation for $h=\tr Q$ then gives
\[
 h(t)=-\tfrac4{45}\ell^2t^5\langle\alpha_0(0),\ab_0(0)\rangle
       +O(\ell^3t^6).
\]
Integrating the trace gives
\begin{equation}\label{eq:short-extreme}
 D_\alpha=-\int_0^1 h(t)\,\frac{dt}{t^2}
 =\frac{\ell^2}{45}\langle\alpha_0(0),\ab_0(0)\rangle+O(\ell^3).
\end{equation}
The same coefficient follows by differentiating the quartic polynomial
$\tr(\mathcal E(\ell L_0+\tau N_0)^2)/180$ twice at $\tau=0$.
Indeed the mixed screen product in the square has coefficient
$2\ell^2\langle\alpha_0,\ab_0\rangle$ at order $\tau^2$.
This checks both the sign and the factor in the extreme contribution.

\subsection{A shear-free generator}\label{app:shearfree}
Consider the plane wave \eqref{eq:plane-metric}. There are two distinguished
null directions on $x_1=x_2=0$. Along the ray tangent to $\partial_u$,
the preceding expansion gives
\[
 \ln\Delta=\frac{(u-u')^4}{180}\tr(A(u')^2)+O(|u-u'|^5).
\]
Along the ray tangent to $L=\partial_v$, the situation is different.
Since $\partial_v$ is parallel, $R(\cdot,L)L=0$. Hence $J(t)=tI$
and $\chi=t^{-1}I$ on the screen. The shear vanishes identically.
Yet with $\Lb=2\partial_u$ and $e_i=\partial_{x_i}$ on this ray,
$\ab_{ij}=4A_{ij}(u)$ can be nonzero. Thus $D_\alpha=0$ even in
the presence of extreme incoming curvature. The coupling to the
shear in Corollary~\ref{cor:shear} is essential.

\subsection{A plane wave in two parallel frames}\label{sec:frame-wave}

We return to the generator tangent to $\partial_u$, now with a
constant nonzero profile. We shall compute the full Hessian and
the term $D_\alpha$ separately. The first is unchanged by a null
rotation fixing $L$. The second can be made arbitrarily large
even for a fixed endpoint direction. We use $a$ to vary the frame
and $b$ to choose the endpoint direction independently.
\par
Take $A=\operatorname{diag}(k^2,-k^2)$ with $0<k<\pi$ and let
$\gamma(t)=(t,0,0,0)$ in the coordinates $(u,v,x_1,x_2)$,
$0\le t\le1$. The restriction on $k$ keeps the segment before the
first conjugate point. We work on this local branch of the exponential map.
Along the ray a parallel frame is
\[
 L=\partial_u,\qquad e_i=\partial_{x_i},\qquad N=2\partial_v .
\]
Here $N$ denotes the original $\Lb$. For $a\in\R$ a second parallel
frame is obtained by the null rotation
\[
 L'=L,\qquad e'_1=e_1+aL,\qquad e'_2=e_2,\qquad
 N'=N+2ae_1+a^2L .
\]
To vary the frame independently of the endpoint direction, fix
$b\in\R$ and put
\[
 W=N+2be_1+b^2L\qquad\text{at }z=\gamma(1).
\]
Thus $W^-=\tfrac12g(W,L)=1$ in both frames and $du(W)=b^2$.
Only the parameter $a$ varies when we rotate the frame.
\par
\emph{The full Hessian.}
Put $r=u-u'$ with the source fixed at $\gamma(0)$. Near the endpoint,
$\ln\Delta$ depends only on $r$. Indeed, in the exponential map with
initial velocity $(r,\nu,\xi_1,\xi_2)$ the $u$ coordinate increases by $r$
and the transverse coordinates at time one are
\[
 x_1=\xi_1\frac{\sin(kr)}{kr},\qquad
 x_2=\xi_2\frac{\sinh(kr)}{kr}.
\]
The $v$ coordinate has derivative one with respect to $\nu$ and the
volume density is constant. Ordering the coordinates as $u,x_1,x_2,v$
therefore gives a triangular Jacobian. Hence
\[
 \ln\Delta=\varphi_k(r)
 =-\ln\!\left(\frac{\sin(kr)\sinh(kr)}{(kr)^2}\right).
\]
Equivalently, the two transverse Jacobi equations with $u$ as
parameter have coefficients $k^2$ and $-k^2$ and initial data
$(0,1)$. The longitudinal directions contribute the flat factors.
Expanding the exact formula at $r=0$ gives
\[
 \varphi_k(r)=\frac{k^4r^4}{90}+O(r^8).
\]
Since $\tr(A^2)=2k^4$, this agrees with the quartic coefficient
in Appendix~\ref{sec:boost}. In particular the first two derivatives
at the vertex vanish even when $A\ne0$.
\par
Since $du$ is parallel, $\nabla^2r=0$. The full response is
\begin{equation}\label{eq:wave-full}
 \nabla_z^2\ln\Delta(W,W)
 =b^4\varphi_k''(1)
 =b^4\left(\frac{k^2}{\sin^2 k}+\frac{k^2}{\sinh^2 k}-2\right).
\end{equation}

\emph{The extreme incoming contribution.}
In the original frame the only independent nonzero curvature entries
are $R(L,e_i,L,e_j)=A_{ij}$, so $\ab=0$ and $D_\alpha=0$.
In the rotated frame $R(L',e'_i,L',e'_j)=A_{ij}$ still holds, whereas
\[
 \ab'_{ij}=R(N',e'_i,N',e'_j)=a^4 A_{ij}.
\]
Indeed, the coefficients of $L\wedge e_1$ and $L\wedge e_2$ in
$N'\wedge e'_1$ and $N'\wedge e'_2$ are respectively $-a^2$ and
$a^2$, and $A$ is diagonal.
\par
To compute the response to $2t^2a^4 A$ alone, consider the screen
Riccati equation for $H_{ee}$,
\[
 tH_{ee}'+H_{ee}^2-H_{ee}+t^2 A=0,\qquad H_{ee}(0)=I .
\]
The two frames induce the same basis on $L^\perp/\operatorname{span}(L)$.
In this equation replace $k$ by $k(1+\varepsilon a^4)$ and
differentiate at zero. The derivative of $t^2A$ is precisely
$2t^2a^4 A$. By uniqueness of the regular linearised equation, the
resulting variation of $H_{ee}$ is the block driven by
\eqref{eq:extreme-source} in the rotated frame. The two null diagonal
entries of $H$ remain one. Integrating the trace as in
\eqref{eq:riccati} gives
\begin{equation}\label{eq:wave-extreme}
 D_\alpha^{\rm rot}
 =a^4 k\,\partial_k\varphi_k(1)
 =a^4\big(2-k\cot k-k\coth k\big).
\end{equation}
This auxiliary change of profile computes one term of the transport
equation. The comparison of the two frames is on the original metric.
Comparing \eqref{eq:wave-full} and \eqref{eq:wave-extreme}, we see
that the full Hessian depends on $b$, whereas the contribution
assigned to $\ab$ depends on $a$. For example, take $k=2$ and fix
$b=1.2$. The two formulas give the following values to six decimal
places.
\begin{table}[htbp]
\centering
\caption{Contributions to the endpoint Hessian for $k=2$ and
$b=1.2$ in two parallel frames. The endpoint direction is fixed.}
\label{tab:frame-change}
\begin{tabular}{lrrr}
\toprule
Frame & $D_\alpha$ & Remaining terms & Full Hessian\\
\midrule
Original ($a=0$) & $0.000000$ & $6.515021$ & $6.515021$\\
Rotated ($a=1.2$) & $1.743246$ & $4.771775$ & $6.515021$\\
\bottomrule
\end{tabular}
\end{table}
The cancellation is particularly transparent when $b=0$. Then
$W=N$ and the full Hessian vanishes. Since $W^-=1$ still holds,
\eqref{eq:wave-extreme} is unchanged. For $k=2$ this term grows
like $a^4$ and the remaining terms cancel it exactly. Thus the
size of $D_\alpha$ alone cannot provide a lower bound for the
magnitude of the Hessian independent of the choice of frame.

\subsection{Sharpness of the shear-weighted estimates}\label{app:sharp-shear}

The same plane waves asymptotically attain both bounds in
Corollary~\ref{cor:shear}. To prove Remark~\ref{rem:shear-sharp},
we keep the null rotation fixed and take the constant profiles
of Appendix~\ref{sec:frame-wave} with $k\downarrow0$. Fix $a\ne0$
independently of $k$ and take $W=N$, so that $W^-=1$. All quantities
below refer to the rotated frame. In particular,
\[
 A_*=\sup_{0\leq t\leq1}|\ab'(t)|=\sqrt{2}\,a^4k^2,\qquad
 D_\alpha^{\rm rot}
 =a^4(2-k\cot k-k\coth k)
 =\frac{2a^4}{45}k^4+O(k^8)
\]
by \eqref{eq:wave-extreme}. Although the full Hessian vanishes
for this choice of $W$, the quantity estimated in the first part
of Corollary~\ref{cor:shear} is $D_\alpha^{\rm rot}$.

The two frames induce the same basis on the screen. Taking the
logarithmic derivatives of the two transverse Jacobi fields gives
\[
 \chi(t)=\operatorname{diag}\big(k\cot(kt),k\coth(kt)\big).
\]
In the original parallel frame $H$ has diagonal blocks $1,t\chi,1$
and all off-diagonal blocks vanish, since $R(\cdot,L)L$ acts only
on the screen. Thus $B=H-I=O(k^2t^2)$ uniformly on $[0,1]$.
The change of frame is constant for fixed $a$, so the same bound
holds in the rotated frame and $E=1+O(k^2)$.
\par
Taking the Frobenius norm of the trace-free part gives, uniformly
for $0<t\leq1$,
\[
 |\chih(t)|=\frac{k}{\sqrt{2}}\big(\coth(kt)-\cot(kt)\big)
 =\frac{\sqrt{2}}{3}k^2t+O(k^6t^5).
\]
Write $I_k$ for the integral in the first estimate of
Corollary~\ref{cor:shear}. Since $|\ab'(s)|=A_*$ along the ray,
\[
\begin{aligned}
 I_k&=\int_0^1(t^{-1}-1)|\chih(t)|
           \left(\int_0^t s^2|\ab'(s)|\,ds\right)dt\\
    &=\frac{2a^4 k^4}{9}\int_0^1(1-t)t^3\,dt+O(k^8)
      =\frac{a^4 k^4}{90}+O(k^8).
\end{aligned}
\]
For the small-shear estimate take the least admissible constant
$\delta_k=\sup_{0<t\leq1}|\chih(t)|/t
=\sqrt{2}\,k^2/3+O(k^6)$. It follows that
\[
 \lim_{k\downarrow0}\frac{|D_\alpha^{\rm rot}|}{E|W^-|^2 I_k}=4,
 \qquad
 \lim_{k\downarrow0}
 \frac{|D_\alpha^{\rm rot}|}{E|W^-|^2\delta_k A_*}=\frac1{15}.
\]
Hence neither numerical constant can be decreased uniformly over
the class of rays and parallel frames in the corollary.

\section{Analytic and numerical checks}\label{app:checks}

\subsection{Flat kernel normalisation}
An exact radial check fixes the relative normalisation of the source and
zeroth-order terms in \eqref{eq:kirchhoff}. Take $v=t^3\partial_t$, $z=0$, and $f=e^{t'}$.
Since $\lambda=3t^2/4$ has nonzero second derivative, this
choice tests the trapezoidal correction as well as the displacement term.
Smooth compact cut-offs tending to one give the same limit by exponential decay on the past cone.
Here $Z$ and $\lambda$ vanish at $z$. Direct evaluation of $-G((Z+3\lambda)f)(0)$ gives
$4!-\tfrac94\,3!=21/2$. On the right of \eqref{eq:kirchhoff},
$(\bar p,\bar m,\bar n,\bar d)=(2\rho^2,\rho^2,-4\rho,1/4)$, giving
$\tfrac12\int_0^\infty(\rho^4-\rho^3/2)e^{-\rho}\,d\rho=21/2$.

\subsection{Jacobi fields anchored at the observation event}
In Minkowski space let \(v(w)=v_0+B(w-z)\), with \(B=\Omega+cI\) and
    \(\Omega\) skew-adjoint for \(\eta\). For \(w=z+Y\) the anchored Jacobi
    construction gives \(J(s)=v_0+sBY\). It follows that
    \(X_v\Gamma=2\eta(Y,BY)=2c\Gamma\). Also \(\Delta=1\) and
    \(d(z)=d(w)=4c\), so \(X_v\ln\Delta=d(z)-d(w)=0\).
    The divergence-weighted response in Proposition~\ref{prop:anchored} then vanishes, because
    the flat forward kernel has only a direct term.
The construction recovers a translation, an infinitesimal Lorentz
transformation and a dilation. Since $\lambda=c$ is constant,
$\lambda(w)-\lambda(z)=0$, so this example gives the same response
for both choices of weights in Proposition~\ref{prop:anchored}.

\subsection{Numerical verification of transport in two frames}
The supplementary program \texttt{frame\_check.py} evaluates
    \eqref{eq:wave-full} and \eqref{eq:wave-extreme} independently of
    the numerical integration. It uses the exact background Jacobi fields,
    integrates the first variation and chooses the initial value of $A/t$
    for the endpoint acceleration in Theorem~\ref{thm:A2} so that $A(1)=0$.
    It then integrates the projected second variation and trace for the
    full source, the extreme source and their difference. In the notation of Appendix~\ref{sec:frame-wave}, we take
$(k,b)=(1.1,0.7)$ and $(2,1.2)$. For each pair we keep
$W=N+2be_1+b^2L$ fixed and compare $a=b$ with $a=0$.
The program uses the classical
    fourth-order Runge--Kutta method with $100$, $400$ and $1600$ equal
    steps in the rotated frame and $1600$ in the original frame.
    At $1600$ steps the absolute errors in the full Hessian and the
    extreme contribution were below $1.3\times10^{-11}$ and
    $4\times10^{-12}$, respectively. Curvature is parallel in this
    example, so the test concerns the transport and the frame dependence.
    The Schwarzschild calculation below tests the derivative identities.

\subsection{A variable plane-wave profile}
On the central ray of Appendix~\ref{sec:frame-wave}, the program
    \texttt{variable.py} uses the profile
    $A(u)=k^2(1+u)^{-2}\operatorname{diag}(1,-1)$ with $k=2$.
    The screen equations are Euler equations
    in $1+t$. Their solutions with initial value zero and initial derivative one are
    \[
      y_i(t)=\sqrt{1+t}\,\frac{\sinh(d_i\ln(1+t))}{d_i},
      \qquad d_1^2=\tfrac14-k^2,\quad d_2^2=\tfrac14+k^2 .
    \]
    The first quotient is real by continuation to imaginary $d_1$.
    Put $\varphi_k(t)=-\ln(y_1(t)y_2(t)/t^2)$ and choose
    $W=N+2be_1+b^2L$ independently of the frame parameter $a$.
    Since $du(W)=b^2$ and $W^-=1$, the argument of
    Appendix~\ref{sec:frame-wave} gives $b^4\varphi_k''(1)$ for the full
    Hessian and $a^4 k\partial_k\varphi_k(1)$ for the extreme contribution.
    In this case the curvature varies along the ray, so the test
    also involves derivatives of curvature. We use
    $(a,b)=(1.2,0.7),(1.2,0),(0,0.7),(2,0.7)$ and take
    $200$, $800$ and $1600$ steps for each pair.
    The program differentiates the curvature profile directly before
    any Bianchi reduction. For $(a,b)=(1.2,0)$ the extreme contribution
    is approximately $0.344577$ while the full Hessian vanishes.
    Across the four tests at $1600$ steps the respective absolute errors
    in the full and extreme terms were below $8\times10^{-13}$ and
    $1.4\times10^{-11}$.

\subsection{The Schwarzschild calculation}
The program \texttt{audit\_schwarzschild.py} evaluates \eqref{eq:projected-hessian}
at $r=8$ for Schwarzschild mass $3$ in two nonradial null frames.
With these parameters $\sqrt{1-2M/r}=1/2$. This choice and the
rational frame coefficients below allow us to carry out the entire
calculation in rational arithmetic.
In the static orthonormal tetrad ordered by time, outward radius
and the two angular directions, take
\[
 (c,d)\in\{(3/5,4/5),(5/13,12/13)\},\qquad (x,y)=(8/17,15/17).
\]
For each pair $(c,d)$ put
\[
\begin{aligned}
 L&=(1,c,d,0),& N&=(1,-c,-d,0),\\
 E_1&=(0,-dx,cx,y),& E_2&=(0,dy,-cy,x).
\end{aligned}
\]
The null frame used in the calculation is
\[
 (L,\ E_1+\tfrac13 L,\ E_2,\ N+\tfrac23 E_1+\tfrac19 L).
\]
The program computes the covariant Hessian directly in an orthonormal tetrad,
including the connection on the first derivative index, and transforms
the result to each null frame. All eight screen residuals vanish
in exact rational arithmetic. A separate algebraic check inserts
each pair of basis elements of the two trace-free screen matrices
$\alpha,\ab$ into the curvature commutator in
\eqref{eq:projected-hessian}. Each of the four mixed products has
zero symmetric trace-free projection. These are pointwise checks
of the reduction. In the supplementary comparison with the unprojected
formula, $C_{-+;a-+b}$ vanishes in both frames, so that comparison
does not test its sign. This commutator is absent from
\eqref{eq:projected-hessian}.

\subsection{Sampling and quadrature for the straight-ray model}\label{app:survey}

The supplementary program \texttt{table1.py} generates the
values in Table~\ref{tab:survey}. We set $\varepsilon=1$ and use unit
constants in the radial envelopes and the angular bound for
$|\alpha_L|$. In particular, $|\rho|$ and $|\sigma|$ each
contribute $\tau_+^{-3}$ before multiplication by the angular
factor. We sample $\omega\cdot\hat z=j/16$ for $-16\leq j\leq16$
and $1-2^{-k}$ for $5\leq k\leq40$. At $r=0$ we use the limit
from larger $s$, giving $\cos\theta=-1$.
\par
We substitute this scalar profile for $A$ in the integrals
$\int_0^T(1-s/T)s^{-3}(\int_0^s\xi^2 A(\xi)\,d\xi)^2\,ds$
and $\mathcal M(T)$ of Proposition~\ref{prop:straight-rays} and its proof. Halving the composite trapezoidal step from $1/16$
to $1/32$ changes the sampled maxima for focusing and for the
Jacobi map by less than $0.0004$ and $0.0012$, respectively.
\par
At step $1/32$ we also subdivide each interval of the uniform
angular grid in $\omega\cdot\hat z$ into six and sample the
exponent $k$ from $4$ to $40$ in increments of $1/6$. Across
the sixteen configurations the two maxima change by less than
$0.000362$ and $0.001190$, respectively. These comparisons
measure sensitivity to sampling and give no error bound for
the continuum supremum.

\setlength{\bibsep}{5pt plus 1pt minus 1pt}
\ifdefined\UseExternalBibTeX
\bibliographystyle{unsrtnat}
\bibliography{wavecommutators1}
\else

\fi
\end{document}